\documentclass[aps,prx,reprint,superscriptaddress,amsmath,amssymb, nofootinbib,longbibliography,floatfix]{revtex4-2}
\usepackage[T1]{fontenc}
\usepackage{lmodern}
\usepackage{bm,braket,mathtools,booktabs}
\usepackage{amsthm,microtype}
\usepackage{xcolor}
\usepackage{tikz}
\usetikzlibrary{arrows.meta,positioning,calc,decorations.pathreplacing,patterns,plotmarks}
\usepackage[colorlinks=true,linkcolor=blue!45!black, citecolor=blue!45!black,urlcolor=blue!45!black]{hyperref}
\definecolor{ilbdblue}{RGB}{25,87,137}
\definecolor{ilbdorange}{RGB}{186,92,28}
\newtheorem{theorem}{Theorem}
\newtheorem{proposition}[theorem]{Proposition}
\newtheorem{lemma}[theorem]{Lemma}
\newtheorem{corollary}[theorem]{Corollary}
\theoremstyle{definition}
\newtheorem{definition}[theorem]{Definition}

\newcommand{\Cliff}{\mathrm{Cliff}}
\newcommand{\Kset}{\mathcal K}
\newcommand{\Fset}{\mathcal F}
\newcommand{\Tr}{\operatorname{Tr}}
\newcommand{\rank}{\operatorname{rank}}
\newcommand{\id}{\operatorname{id}}
\newcommand{\bd}{\operatorname{bd}}
\newcommand{\supp}{\operatorname{supp}}
\newcommand{\Wbar}{\overline{\mathsf W}}
\newcommand{\chiCAMPS}[1][\epsilon]{\chi_{#1}^{\rm CAMPS}}

\newcommand{\tabletext}[1]{{\raggedright #1\par}}

\makeatletter
\newif\ifshowappendixcontents

\newcommand{\appendixtableofcontents}{%
  \begingroup
    \renewcommand{\tocname}{Appendix contents}%
    \hypersetup{linktoc=all}%
    \showappendixcontentsfalse
    \let\appendix@contentsline\contentsline
    \def\appendix@toc{\showappendixcontentstrue}%
    \def\contentsline##1##2##3##4{%
      \ifshowappendixcontents
        \appendix@contentsline{##1}{##2}{##3}{##4}%
      \fi
    }%
    \let\l@subsubsection\@gobbletwo
    \tableofcontents
  \endgroup
}
\makeatother

\begin{document}
\title{Stabilizer tensor networks: advantages and limitations}
\author{Yuguo Shao}
\thanks{These authors contributed equally to this work.}
\affiliation{Yau Mathematical Sciences Center, Tsinghua University, Beijing 100084, China}
\affiliation{Beijing Institute of Mathematical Sciences and Applications, Beijing 101408, China}
\author{Zhenyu Chen}
\thanks{These authors contributed equally to this work.}
\affiliation{Department of Computer Science and Technology, Tsinghua University, Beijing 100084, China}
\author{Yimin Lu}
\affiliation{Yau Mathematical Sciences Center, Tsinghua University, Beijing 100084, China}
\author{Song Cheng}
\email{chengsong@bimsa.cn}
\affiliation{Beijing Institute of Mathematical Sciences and Applications, Beijing 101408, China}
\author{Zi-Wen Liu}
\email{zwliu0@tsinghua.edu.cn}
\affiliation{Yau Mathematical Sciences Center, Tsinghua University, Beijing 100084, China}
\date{\today}
\begin{abstract}
Stabilizer tensor networks (STNs), such as the widely studied Clifford-augmented matrix product states (CAMPS), combine Clifford optimization with tensor network compression to efficiently represent many-body quantum states. Here, we introduce the nonstabilizer entanglement width (NsEW), based on which we develop a systematic theory for characterizing the optimal bond dimension of STN representations on a rigorous resource-theoretic footing, establishing tractable lower and upper bounds in terms of stabilizer R\'enyi entropies and nullity. Through applications to a range of models of interest in quantum computation and many-body physics, we demonstrate how NsEW provides a versatile framework for rigorously characterizing the power and limitations of STNs. We prove that CAMPS achieve polynomial bond dimension, exponentially outperforming conventional MPS, for quantum low-density parity-check codes under coherent noise and the two-dimensional critical Wen-plaquette ground state. Conversely, we prove that random Clifford+$T$ circuits above a linear $T$-gate threshold, randomly driven Ising chains, and explicit hypergraph states require exponential bond dimensions, establishing fundamental limitations of STNs in quantum circuit and many-body simulation. 
\end{abstract}
\maketitle

\section{Introduction}
\label{sec:introduction}

Tensor network methods are widely used for simulating quantum many-body systems~\cite{schollwock_dmrg_mps_2011,verstraete_mps_approximation_2006,orus_tensor_networks_2014}, yet their efficiency depends strongly on the spatial geometry and entanglement structure of the system.
For example, matrix product states (MPSs) faithfully capture one-dimensional gapped ground states, but generally require prohibitively large bond dimensions in higher dimensions or volume-law entangled regimes~\cite{stoudenmire_dmrg_2d_2012}.
The stabilizer formalism offers a complementary route, simulating Clifford evolution from stabilizer states with polynomial cost even when it generates extensive entanglement across arbitrary geometries~\cite{gottesman_heisenberg_1999,aaronson_stabilizer_simulation_2004}, whereas extensions to non-Clifford dynamics incur an overhead controlled by nonstabilizerness~\cite{bravyi_clifford_simulation_2016,howard_magic_resource_2017,bravyi_stabilizer_decompositions_2019,seddon_channel_magic_2019,seddon_magic_monotones_2021,liu_many_body_magic_2022}.

\begin{figure}[!t]
\centering
\setlength{\abovecaptionskip}{4pt}
\scalebox{1}{\input{fig/main-resource-projections.tikz}}
\caption{Nonstabilizer entanglement width.
(a)~The layers $\Kset_{n,\chi}$ are convex hulls of CAMPS with bond dimension $\le\chi$, at purified distance $P_\chi$ from $\rho$.
The width $\Wbar=\sum_\chi w_\chi P_\chi^2$ [Eq.~\eqref{fnd:eq:ilbd}] sets a characteristic bond scale $\chi \sim 2^{\Wbar}$.
(b)~$\Wbar$ versus entanglement $E$, defined analogously as the characteristic logarithmic bond dimension for conventional MPS approximation (without Clifford optimization).
The gap $E-\Wbar\ge0$ quantifies the Clifford compression advantage; stabilizer states lie at $\Wbar=0$ regardless of $E$.
(c)~$\Wbar$ versus nonstabilizerness, showing the schematic lower bound from SRE [Eq.~\eqref{wit:sre-bounds}, solid orange] and upper bound from stabilizer nullity [Eq.~\eqref{wit:eq-nullity}, dashed orange].
Product magic states $|T\rangle^{\otimes n}\in\Kset_{n,1}$ have $\Wbar=0$.
Markers indicate the state families analyzed in Sec.~\ref{app:main}.
}
\label{fig:resource-projections}
\end{figure}

By combining these approaches, stabilizer tensor networks (STNs) offer a compelling framework for the classical simulation of quantum many-body systems.
Specifically, STNs express a quantum state in a Clifford-rotated basis and encode the corresponding amplitudes as a tensor network~\cite{masotllima_stabilizer_tn_2024}.
A prominent example is the Clifford-augmented matrix product state (CAMPS) ansatz, where a global Clifford transformation absorbs stabilizer entanglement to reduce the MPS bond dimension~\cite{qian_camps_2024}.
Recent numerical studies of CAMPS and related hybrid ans\"atze demonstrate substantial gains over conventional MPS methods in ground state calculations~\cite{qian_camps_2024}, real-time dynamics~\cite{mello_clifford_tdvp_2025,qian_clifford_tdvp_2025}, and quantum circuit simulations~\cite{mello_hybrid_stabilizer_mpo_2024,nakhl_stn_magic_injection_2025,liu_clifford_t_camps_2026}.

Despite these promising demonstrations, a systematic understanding of the capabilities of STNs is still lacking: when can Clifford transformations compress a quantum state into an efficient tensor network?
Numerical studies search for disentangling Cliffords heuristically~\cite{qian_camps_2024,mello_clifford_tdvp_2025,qian_clifford_tdvp_2025,liu_clifford_t_camps_2026,masotllima_clifford_limits_2026} and thus cannot distinguish algorithmic bottlenecks from intrinsic representational limits.
Meanwhile, theoretical progress has largely focused on specific circuit models~\cite{fux_clifford_disentangling_2025,liu_clifford_t_camps_2026,zhang_clifford_designs_2026,masotllima_clifford_limits_2026}. 
Recent work studied entanglement entropy minimized over the Clifford group~\cite{huang_nonstabilizerness_entropy_2025}, but this optimization is intractable and entanglement entropy does not directly govern the bond dimension required for state approximation~\cite{schuch_entropy_simulability_2008}.
Moreover, despite active interest in how nonstabilizerness affects Clifford disentangling~\cite{masotllima_stabilizer_tn_2024,nakhl_stn_magic_injection_2025,fux_clifford_disentangling_2025,masotllima_clifford_limits_2026}, a general criterion determining how nonstabilizerness constrains STN bond dimensions remains elusive.

In this paper, we bridge this gap by introducing the nonstabilizer entanglement width (NsEW), which provides a rigorous and versatile framework to characterize the compressibility of STNs.
Capturing the residual logarithmic bond cost after optimal Clifford disentangling, NsEW constitutes a well-behaved resource measure that tightly governs CAMPS bond dimensions and yields lower bounds for general STN geometries via graph cutwidth.
Although NsEW is distinct from entanglement and nonstabilizerness alone, we show that it is bounded from above by stabilizer nullity~\cite{beverland_stabilizer_nullity_2020} and from below by the stabilizer R\'enyi entropy (SRE)~\cite{leone_stabilizer_renyi_2022}.
Beyond providing tractable estimates without Clifford optimization, these bounds establish a quantitative link between nonstabilizerness and STN bond dimensions: low nullity guarantees compact representations even for highly entangled states, whereas large SRE obstructs Clifford disentangling and forces large bond dimensions.
Moreover, the same analysis directly links nonstabilizerness to entanglement, yielding an SRE-based lower bound on entanglement entropy and a criterion for volume-law entanglement.

We apply this framework to systematically characterize the advantages and limitations of STNs across various important quantum circuits and many-body systems, as illustrated in Fig.~\ref{fig:resource-projections}.
As key examples of exponential advantages, for quantum low-density parity-check (qLDPC) codes with superlogarithmic distance, we prove that pure stabilizer code states admit polynomial CAMPS bond dimensions with high probability under weak local coherent errors, whereas conventional MPSs require bond dimensions exponential in the code distance.
We establish a similar separation for the critical two-dimensional transverse Wen-plaquette ground state, which admits a polynomial CAMPS bond dimension while requiring an exponential MPS bond dimension.
Conversely, our lower bounds show that randomly driven Ising chains and random Clifford+$T$ circuits with sufficiently many $T$ gates generate states requiring exponential CAMPS bond dimensions with high probability, and we construct an explicit family of hypergraph states attaining nearly maximal NsEW.

\section{Nonstabilizer entanglement width}
\label{fnd:sec:theory}

An $n$-qubit pure state $|\phi\rangle$ admits an exact open-boundary MPS representation with minimum bond dimension
\begin{equation}
 \bd(\phi)=\max_{1\le j<n}\rank\rho_{[1:j]}^\phi,
 \label{fnd:eq:bond}
\end{equation}
where $\rho_{[1:j]}^\phi=\Tr_{j+1,\ldots,n}(|\phi\rangle\langle\phi|)$ is the reduced state of the first $j$ qubits.
A CAMPS has the form $|\varphi\rangle=C^\dagger|\phi\rangle$, where $C\in\Cliff_n$ and $\Cliff_n$ denotes the $n$-qubit Clifford group modulo global phases.
Organizing states by their CAMPS bond dimension, we define for each $\chi\ge1$ the pure state layer and its convex hull:
\begin{align}
 \Fset_{n,\chi}
 &=\{C^\dagger|\phi\rangle:C\in\Cliff_n,\ \bd(\phi)\le\chi\},
 \label{fnd:eq:pure-layer}\\
 \Kset_{n,\chi}
 &=\operatorname{conv}\{|\varphi\rangle\langle\varphi|:
                       \varphi\in\Fset_{n,\chi}\}.
 \label{fnd:eq:convex-layer}
\end{align}
Namely, a quantum state belongs to $\Kset_{n,\chi}$ if it admits a convex decomposition into CAMPS of bond dimension at most $\chi$, with a potentially different Clifford transformation for each component.
Each $\Kset_{n,\chi}$ is compact and convex, and increasing $\chi$ enlarges the set: $\Kset_{n,\chi}\subseteq\Kset_{n,\chi+1}$.
Since every $n$-qubit pure state has an exact MPS representation with bond dimension at most $2^{\lfloor n/2\rfloor}$, $\Kset_{n,2^{\lfloor n/2\rfloor}}$ becomes the full $n$-qubit state space.
The bottom layer $\Kset_{n,1}$ is the convex hull of Clifford images of arbitrary product states and thus contains both entangled stabilizer states and product $|T\rangle$ states.
Since qubit permutations are Clifford unitaries, optimization over $\Cliff_n$ already includes all qubit orderings.

To quantify the representation cost after Clifford disentangling, we evaluate the minimum approximation error of a state $\rho$ at bond dimension $\chi$ as $P_\chi(\rho)=\min_{\sigma\in\Kset_{n,\chi}}P(\rho,\sigma)$, where $P(\rho,\sigma)=\sqrt{1-F(\rho,\sigma)}$ is the purified distance~\cite{tomamichel_purified_distance_2010} and $F(\rho,\sigma)=\|\sqrt\rho\sqrt\sigma\|_1^2$ is the squared Uhlmann fidelity~\cite{uhlmann_transition_probability_1976}.
The decay of $P_\chi(\rho)$ with $\chi$ reflects the compressibility of $\rho$, motivating the following measure that aggregates these errors across $\{\Kset_{n,\chi}\}$:

\begin{definition}[Nonstabilizer entanglement width]
\label{fnd:def:ilbd}
For an $n$-qubit quantum state $\rho$, the \emph{nonstabilizer entanglement width} is defined as
\begin{equation}
\Wbar(\rho)=\sum_{\chi=1}^{2^{\lfloor n/2\rfloor}-1}w_\chi P_\chi(\rho)^2,
 \label{fnd:eq:ilbd}
\end{equation}
where the weights $w_\chi=\log_2[(\chi+1)/\chi]$ are chosen so that $\sum_{\chi=1}^{K-1}w_\chi=\log_2K$ for every integer $K\ge2$.
\end{definition}

{Defining the minimum bond dimension at error tolerance $\epsilon\in[0,1]$ as $\chiCAMPS(\rho)=\min\{\chi:P_\chi(\rho)\le\epsilon\}$, Eq.~\eqref{fnd:eq:ilbd} admits the exact integral representation $\Wbar(\rho)=2\int_0^1\epsilon\log_2\chiCAMPS(\rho)\,d\epsilon$ (Appendix~\ref{fnd:app:proofs}), directly interpreting $\Wbar$ as the error-averaged logarithmic bond cost.}

$\Wbar$ satisfies standard resource-theoretic properties, including faithfulness, Clifford invariance, monotonicity under hierarchy-preserving free operations, convexity, continuity, and subadditivity under tensor products; details are provided in Appendix~\ref{fnd:app:proofs}.
It vanishes on both entangled stabilizer states and nonstabilizer product states, distinguishing it from measures of entanglement or nonstabilizerness alone.
Compared with the nonstabilizerness entanglement entropy (NsEE)~\cite{huang_nonstabilizerness_entropy_2025}, defined as the Clifford-minimized sum of entanglement entropies across the MPS cuts, $\Wbar$ is governed by the maximum across cuts rather than their sum and satisfies $\Wbar(\psi)\le\operatorname{NsEE}(\psi)$ for any pure state $|\psi\rangle$.

For a given CAMPS of bond dimension $\chi$, the MPS tensors contain $O(n\chi^2)$ complex entries, and the Clifford frame can be represented by an $O(n^2)$-bit tableau.
A Pauli expectation value can be evaluated by first conjugating the observable using the tableau in $O(n^2)$ time~\cite{aaronson_stabilizer_simulation_2004} and then contracting the resulting Pauli string with the MPS in $O(n\chi^3)$ time~\cite{schollwock_dmrg_mps_2011}.
Thus, a polynomial bond dimension ensures efficient storage and Pauli contraction.
The following theorem shows that $\Wbar$ directly characterizes the minimum bond dimension $\chiCAMPS$ needed for state approximation.

\begin{theorem}[NsEW characterizes bond dimension]
\label{fnd:thm:fixed-error}
For any $n$-qubit pure state $|\psi\rangle$ and error tolerance $0<\epsilon<1$,
\begin{equation}
 \max\!\left\{0,
 \frac{\Wbar(\psi)-\epsilon^2b_{\max}}{1-\epsilon^2}\right\}
 \le\log_2\chiCAMPS(\psi)\le\frac{\Wbar(\psi)}{\epsilon^2},
 \label{fnd:eq:fixed-error}
\end{equation}
where $b_{\max}=\lfloor n/2\rfloor$.
\end{theorem}

Consequently, for any error tolerance $0<\epsilon<1$, $\Wbar(\psi)=O(\log n)$ guarantees a polynomial-bond CAMPS approximation, whereas linear $\Wbar(\psi)\ge c\lfloor n/2\rfloor$ forces an exponential bond dimension $\chiCAMPS(\psi)=2^{\Omega(n)}$ whenever $\epsilon<\sqrt c$ (see Appendix~\ref{fnd:app:proofs}).
In this sense, NsEW plays a role in CAMPS analogous to that of entanglement entropies in MPS approximability~\cite{schuch_entropy_simulability_2008}, directly controlling the required bond dimension.

These bounds also constrain STNs with general network geometries.
Consider an STN $C^\dagger|\phi_G\rangle$, $C\in\Cliff_n$, whose normalized tensor network is defined on graph $G$, maximum bond dimension $\chi$, and at most one qubit index per vertex.
The cutwidth $\operatorname{cw}(G)$ is the minimum over vertex orderings of the largest number of edges crossing a cut between consecutive vertices.
Any STN approximation to $|\psi\rangle$ within error $\epsilon$ ($0\le\epsilon<1$) satisfies
\begin{equation}
 \operatorname{cw}(G)\log_2\chi
 \ge\log_2\chiCAMPS(\psi).
 \label{catn:cutwidth-tradeoff}
\end{equation}
In particular, projected entangled-pair states (PEPS) on an open $d$-dimensional cubic lattice have $\operatorname{cw}(G)=O(n^{1-1/d})$, while bounded-degree tree tensor networks (TTNs) with $O(n)$ tensors have $\operatorname{cw}(G)=O(\log n)$.
Thus, whenever $\chiCAMPS(\psi)=2^{\Omega(n)}$, Eq.~\eqref{catn:cutwidth-tradeoff} forces superpolynomial STN bond dimensions $\chi=2^{\Omega(n^{1/d})}$ for $d$-dimensional PEPS and $2^{\Omega(n/\log n)}$ for bounded-degree TTNs.
Proof details and extensions to other network geometries are provided in Appendix~\ref{app:catn-general}.

\section{Nonstabilizerness bounds for NsEW}
\label{wit:main}

Directly evaluating $\Wbar$ is challenging because it requires optimizing over global Clifford frames and MPS tensors at every layer $\Kset_{n,\chi}$.
We circumvent this optimization by bounding $\Wbar$ and the CAMPS bond dimension directly in terms of two standard measures of nonstabilizerness: stabilizer nullity and SRE.
For a $n$-qubit pure state $|\psi\rangle$, the stabilizer nullity~\cite{beverland_stabilizer_nullity_2020} is $\nu(\psi)=n-\log_2|\operatorname{Stab}(\psi)|$, where $\operatorname{Stab}(\psi)$ is its stabilizer group, and the SRE~\cite{leone_stabilizer_renyi_2022} of order $\alpha>1$ is $S_\alpha^{\rm stab}(\psi)=[n-\log_2(1+M_\alpha^\star(\psi))]/(\alpha-1)$, where
\begin{equation}
 M_\alpha^\star(\psi)
 =\sum_{v\ne0}|\langle\psi|P_v|\psi\rangle|^{2\alpha}
 \label{wit:moment}
\end{equation}
is the Pauli spectrum moment over all $n$-qubit Pauli strings $P_v$ except the identity $P_0=I$.
\begin{proposition}[Bounds from nonstabilizerness]
\label{wit:prop-nullity}
\label{wit:cor-sre-scaling}
Let $|\psi\rangle$ be a $n$-qubit pure state.\par\nobreak
\textup{(i) Upper bounds from stabilizer nullity.} We have
\begin{equation}
 \Wbar(\psi)\le\left\lfloor\frac{\nu(\psi)}{2}\right\rfloor,
 \qquad
 \chiCAMPS[0](\psi)\le2^{\lfloor\nu(\psi)/2\rfloor}.
 \label{wit:eq-nullity}
\end{equation}

\textup{(ii) Lower bounds from SRE.} For $\alpha>2$, define
\begin{equation}
 R_\alpha(\psi)=\min\!\left\{\frac n2,\,
 -\frac{\log_2\!\left(2^{n-(\alpha-1)S_\alpha^{\rm stab}(\psi)}-1\right)}{2(\alpha-1)}
 \right\}.
 \label{wit:sre-rate}
\end{equation}
Then, for every $0\le\epsilon<1$,
\begin{equation}
 \begin{aligned}
  \Wbar(\psi)&\ge
  [R_\alpha(\psi)-C_0]_+,\\
  \chiCAMPS(\psi)&\ge
  \left\lceil(1-\epsilon^2)^2\,2^{R_\alpha(\psi)-2}\right\rceil,
 \end{aligned}
 \label{wit:sre-bounds}
\end{equation}
where $C_0=2+2/\ln2$ and $[x]_+=\max\{x,0\}$.
\end{proposition}

The nullity bound guarantees an exact polynomial-bond CAMPS whenever $\nu(\psi)=O(\log n)$, even for highly entangled states.
Conversely, the SRE bound in Eq.~\eqref{wit:sre-bounds} is nondecreasing in $S_\alpha^{\rm stab}(\psi)$ and becomes nontrivial once $R_\alpha(\psi)>C_0$, as illustrated in Fig.~\ref{fig:resource-projections}(c).
Since $R_\alpha(\psi)=\min\{n/2,-\log_2 M_\alpha^\star(\psi)/[2(\alpha-1)]\}$, upper bounds on $M_\alpha^\star(\psi)$ that are analytically or experimentally accessible~\cite{turkeshi_pauli_spectrum_2025,haug_efficient_stabilizer_entropies_2024} provide a direct route to bound $\Wbar$ and $\chiCAMPS$ without Clifford optimization.

The same analysis underlying Proposition~\ref{wit:cor-sre-scaling}(ii) also directly links nonstabilizerness to entanglement: for any bipartition $A|A^c$ with $m=\min\{|A|,|A^c|\}\ge1$ and $\alpha>2$, the entanglement entropy $S(\rho_A)=-\Tr(\rho_A\log_2\rho_A)$ of $\rho_A=\Tr_{A^c}|\psi\rangle\langle\psi|$ satisfies
\begin{equation}
 S(\rho_A)\ge
 \left[m-\log_2\!\left(1+\left(\frac{4^m-1}{4^{R_\alpha(\psi)}}\right)^{1-1/\alpha}\right)\right]_+.
 \label{wit:sre-entanglement-bound}
\end{equation}
In particular, if $R_\alpha(\psi)-\frac{\alpha-2}{4(\alpha-1)}n=\Omega(n)$, then $|\psi\rangle$ exhibits volume-law entanglement, $S(\rho_A)=\Omega(n)$, across all balanced bipartitions ($m=\lfloor n/2\rfloor$).
Details are provided in Appendix~\ref{wit:appendix}.

Finally, because $R_\alpha(\psi)>0$ requires $S_\alpha^{\rm stab}(\psi)>(n-1)/(\alpha-1)$ (equivalently, $M_\alpha^\star(\psi)<1$), extensive SRE alone is insufficient to force either entanglement or a nonzero $\Wbar$.
For example, $|T\rangle^{\otimes n}$ exhibits linear SRE by additivity~\cite{leone_stabilizer_renyi_2022} alongside maximal nullity $\nu=n$, yet remains unentangled with $\Wbar=0$ and $\chiCAMPS[0]=1$.
Moreover, by Clifford invariance, applying a Clifford transformation can entangle this state while preserving $\Wbar=0$ and a bond-1 CAMPS representation, showing that extensive nonstabilizerness and large entanglement can still coexist with vanishing NsEW.

\section{Applications to quantum circuits and many-body systems}
\label{app:main}

We now apply our framework to representative quantum circuits and many-body systems (Table~\ref{app:table}).

\begin{table*}[t]
\caption{Bounds on NsEW and bond dimensions for $n$-qubit pure states.
The symbol $\ast$ marks models whose $\Wbar$ and $\chiCAMPS$ bounds hold with high probability.
For noisy qLDPC memories, $d$ is the code distance and $\Delta$ bounds the maximum degree of the qubit connectivity graph.}
\label{app:table}
\renewcommand{\arraystretch}{1.15}
\begin{ruledtabular}
\begin{tabular}{@{}p{0.21\textwidth}p{0.43\textwidth}ll@{}}
Model & Setting and assumptions & $\Wbar$ bound & $\chiCAMPS$ (vs.\ $\chi_\epsilon^{\rm MPS}$) \\
\hline
\tabletext{Random Clifford+$T$\newline circuits$^\ast$} & \tabletext{$n$ qubits with $t$ $T$ gates:\\(i) $t\le n-\omega(1)$; (ii) $t=\lceil cn\rceil$ for $c>1$} & \begin{tabular}[t]{@{}l@{}}(i) $\Wbar=0$\\(ii) $\Wbar=\Omega(n)$\end{tabular} & \begin{tabular}[t]{@{}l@{}}(i) $1$~\cite{fux_clifford_disentangling_2025}\\(ii) $2^{\Omega(n)}$\end{tabular} \\
\addlinespace[3pt]
\tabletext{Noisy qLDPC memories$^\ast$} & \tabletext{Independent local coherent errors at rate $0<p<(e\Delta)^{-1}$; $d/\log n\to\infty$} & $\Wbar=O(\log n)$ & $\mathrm{poly}(n)$ vs.\ $2^{\Omega(d)}$ \\
\addlinespace[3pt]
\tabletext{Transverse Wen-plaquette model} & \tabletext{Critical ground state on an open $L\times L$ square, $n=L^2$} & $\Wbar=O(\log n)$ & $\mathrm{poly}(n)$ vs.\ $2^{\Theta(\sqrt n)}$ \\
\addlinespace[3pt]
\tabletext{Randomly driven Ising chain$^\ast$} & \tabletext{Discrete nearest-neighbor Ising and local-field pulses for time $T=\Omega(n)$} & $\Wbar=\Omega(n)$ & $2^{\Omega(n)}$ \\
\addlinespace[3pt]
\tabletext{Finite-field hypergraph states} & \tabletext{Explicit phase $(-1)^{\operatorname{tr}(x^7)}$ for $x\in\mathbb F_{2^n}$} & $\Wbar\ge n/2-O(1)$ & $2^{\Omega(n)}$ \\
\end{tabular}
\end{ruledtabular}
\end{table*}

\paragraph{Random Clifford+\texorpdfstring{$T$}{T} circuits.}
Consider the random Clifford+$T$ circuit studied in Refs.~\cite{fux_clifford_disentangling_2025,nakhl_stn_magic_injection_2025,liu_clifford_t_camps_2026}, initialized in $|0^n\rangle$ and evolved through $t$ layers,
\begin{equation}
 |\psi_t\rangle=T_1C_t\cdots T_1C_1|0^n\rangle,
 \label{app:tdoped-state}
\end{equation}
where the $C_j$ are independent, uniformly random $n$-qubit Cliffords and $T_1$ is a $T$ gate on the first qubit.
These circuits exhibit a sharp disentangling transition at $t/n=1$.
For $t\le n-\omega(1)$, the output can typically be fully disentangled by a Clifford transformation~\cite{fux_clifford_disentangling_2025}, yielding $\chiCAMPS[0](\psi_t)=1$ and $\Wbar(\psi_t)=0$.
Above the threshold ($t>n$), numerical results indicate exponential growth of the CAMPS bond dimension~\cite{nakhl_stn_magic_injection_2025}.
Here we complement this observation by establishing rigorous lower bounds on $\Wbar$ and the CAMPS bond dimension in this regime.
\begin{proposition}[Informal: exponential CAMPS bond for $t/n>1$]
\label{app:prop-tdoped}
For $t=\lceil cn\rceil$ with any $c>1$ and any error tolerance $0\le\epsilon<1$, the output state $|\psi_t\rangle$ satisfies
\begin{equation}
 \Wbar(\psi_t)=\Omega(n),
 \qquad
 \chiCAMPS(\psi_t)=2^{\Omega(n)}
 \label{app:tdoped-informal-bound}
\end{equation}
with probability $1-2^{-\Omega(n)}$.
\end{proposition}
Absorbing the Clifford layers into the frame maps each $T$ gate to a $\pi/4$ rotation about a random nonidentity Pauli.
Averaging each step over the random Pauli yields a recurrence for the Pauli moments across layers, which gives
\begin{equation}
 \mathbb E M_\alpha^\star(\psi_t)
 =O\!\left(2^{-(\alpha-2)n}+2^n(1/2+2^{-\alpha})^t\right)
 \label{app:tdoped-moment-bound}
\end{equation}
for every fixed integer $\alpha\ge3$.
For $t=\lceil cn\rceil$ with any $c>1$, choosing $\alpha\ge3$ large enough that $2(1/2+2^{-\alpha})^c<1$ makes $\mathbb E M_\alpha^\star(\psi_t)$ exponentially small in $n$; Markov's inequality and Proposition~\ref{wit:cor-sre-scaling}(ii) then yield Proposition~\ref{app:prop-tdoped}.
The formal statement and proof are given in Appendix~\ref{wit:app-tdoped}.
Together with the sub-threshold bond-1 regime, Proposition~\ref{app:prop-tdoped} rigorously establishes the transition at $t/n=1$.

\paragraph{Noisy qLDPC memories.}
Consider an $[[n,k,d]]$ stabilizer qLDPC code with check weight at most $w\ge2$ and $O(1)$ checks per qubit.
Its qubit connectivity graph $\Gamma$, which connects any two qubits sharing a check, therefore has maximum degree bounded by a constant $\Delta\ge1$.
We initialize the memory in a pure stabilizer state $|\Omega_n\rangle$ in the code space.
Under independent local coherent noise~\cite{lee_moon_coherent_noise_2025}, each qubit $j$ undergoes an arbitrary unitary $U_j$ with probability $p$, yielding
\begin{equation}
 |\psi_{\mathcal E}\rangle=U_{\mathcal E}|\Omega_n\rangle,
 \qquad U_{\mathcal E}=\bigotimes_{j=1}^n U_j^{\mathbf1_{\{j\in \mathcal E\}}},
 \label{app:qldpc-noise-state}
\end{equation}
where $\mathcal E$ denotes the set of affected qubits.
We first show that, below a threshold error rate, $|\psi_{\mathcal E}\rangle$ admits a polynomial-bond CAMPS approximation.
\begin{proposition}[CAMPS upper bound]
\label{app:prop-qldpc-catn-upper}
For any error rate $0<p<(e\Delta)^{-1}$ and any constant $c>1/\log_2[1/(e\Delta p)]$, if $d>c\log_2 n$, then
\begin{equation}
 \Wbar(\psi_{\mathcal E})\le c\log_2 n,
 \qquad
 \chiCAMPS(\psi_{\mathcal E})\le n^{c/\epsilon^2}
 \label{app:qldpc-noise-upper}
\end{equation}
hold simultaneously for all $0<\epsilon<1$ with probability at least $1-n^{-a}$, where $a=c\log_2[1/(e\Delta p)]-1>0$.
\end{proposition}

By contrast, conventional MPS approximations require exponentially large bond dimensions: if $k\ge1$ and $d\ge2$, then for every $\mathcal E$ and $0\le\epsilon<1$,
\begin{equation}
 \chi_{\epsilon}^{\rm MPS}(\psi_{\mathcal E})
 \ge\left\lceil(1-\epsilon^2)
 2^{(d-1)/[2(w-1)]}\right\rceil,
 \label{app:distance-mps-lower}
\end{equation}
where $\chi_\epsilon^{\rm MPS}$ is the minimum MPS bond dimension over all qubit orderings within error $\epsilon$ (cf.\ Refs.~\cite{bravyi_raussendorf_toric_mqc_2007,bravyi_code_entanglement_2025} for related tensor network and entanglement bounds on stabilizer codes).

Together, Proposition~\ref{app:prop-qldpc-catn-upper} and the $2^{\Omega(d)}$ bound in Eq.~\eqref{app:distance-mps-lower} establish a superpolynomial separation between CAMPS and MPS with high probability for any qLDPC family with $k\ge1$ and $d/\log n\to\infty$.
Specifically, while polynomial bond dimension suffices for CAMPS, MPSs require $2^{\Omega(\sqrt n)}$ for toric~\cite{kitaev_anyons_2003} and planar surface codes~\cite{dennis_topological_memory_2002}, and $2^{\Omega(n)}$ for asymptotically good qLDPC codes~\cite{panteleev_good_qldpc_2022}.
This separation highlights the advantage of STNs for simulating quantum memories under non-Clifford coherent noise, with potential applications to fault-tolerant quantum computation.
Further details are provided in Appendix~\ref{app:qldpc-proof}.

\paragraph{Transverse Wen-plaquette model.}
Consider the transverse Wen-plaquette model~\cite{yu_transverse_wen_2008} on an open $L\times L$ square lattice with $n=L^2$ qubits, governed by the Hamiltonian
\begin{equation}
 \begin{aligned}
 H_W(g,h)&=-g\sum_{x,y=1}^{L-1}F_{x,y}
           -h\sum_{x,y=1}^{L}Z_{x,y},\\
 F_{x,y}&=Z_{x,y}X_{x+1,y}Z_{x+1,y+1}X_{x,y+1}.
 \end{aligned}
 \label{app:wen-hamiltonian}
\end{equation}
Let $|\Omega_L\rangle$ denote its unique ground state at the critical point $g=h=1$.
\begin{proposition}[Informal: critical ground-state separation]
\label{app:thm-wen}
For any error tolerance $0<\epsilon<1$, the critical ground state $|\Omega_L\rangle$ satisfies
\begin{equation}
 \Wbar(\Omega_L)=O(\log n),
 \qquad
 \chiCAMPS(\Omega_L)=\mathrm{poly}(n).
 \label{app:wen-width-bounds}
\end{equation}
By contrast, its optimal MPS bond dimension is $\chi_\epsilon^{\rm MPS}(\Omega_L)=2^{\Theta(\sqrt n)}$.
\end{proposition}

To obtain the NsEW upper bound, we apply an explicit Clifford unitary that maps $H_W(1,1)$ to decoupled one-dimensional Ising chains along the lattice diagonals, transforming $|\Omega_L\rangle$ into a tensor product of critical Ising ground states.
Grouping qubits by chain eliminates entanglement between blocks while leaving $O(\log L)$ R\'enyi entanglement entropy within each chain, which implies $\Wbar(\Omega_L)=O(\log n)$ and hence a polynomial CAMPS bond dimension via Theorem~\ref{fnd:thm:fixed-error}.
For the MPS lower bound, any balanced bipartition is crossed by $\Omega(L)$ disjoint pairs of adjacent plaquettes, each defining a Bell test.
Ground-state correlations make these tests succeed at a rate above $1/2$, forcing any MPS approximation to have bond dimension $2^{\Omega(L)}$.
Conversely, ordering the qubits along successive diagonals yields an exact MPS of bond dimension at most $2^{L-1}$, establishing $\chi_\epsilon^{\rm MPS}(\Omega_L)=2^{\Theta(\sqrt n)}$; further details and quantitative bounds are provided in Appendix~\ref{app:wen-proof}.

\paragraph{Randomly driven Ising chain.}

Local random Hamiltonian dynamics can also rapidly obstruct Clifford compression.
Consider an open chain of even length $n$, initialized in $|0^n\rangle$, with step-dependent Hamiltonian
\begin{equation}
 H_s=\sum_{j=1}^{n-1}J_j(s)Z_jZ_{j+1}
 +\sum_{j=1}^n\bigl[h_j^x(s)X_j+h_j^z(s)Z_j\bigr],
 \label{app:ising-drive-hamiltonian}
\end{equation}
where $J_j(s)\in\{0,\pm\pi/4\}$ and $h_j^x(s),h_j^z(s)\in\{0,\pm\pi/8\}$ are random Ising couplings and local fields sampled jointly at each step $s$ as specified in Appendix~\ref{app:ising-drive-proof}.
Evolving under $T$ unit-duration pulses yields $|\Psi_T\rangle=e^{-iH_T}\cdots e^{-iH_1}|0^n\rangle$.
\begin{proposition}[Informal: exponential CAMPS bond at linear time]
\label{app:thm-ising-drive}
There exists a constant $c>0$ such that, after $T=\lceil cn\rceil$ pulse steps on an even-$n$ chain, for any error tolerance $0\le\epsilon<1$,
\begin{equation}
 \Wbar(\Psi_T)=\Omega(n),
 \qquad
 \chiCAMPS(\Psi_T)=2^{\Omega(n)}
 \label{app:ising-drive-bounds}
\end{equation}
hold with probability $1-2^{-\Omega(n)}$.
\end{proposition}
By the finite-gate local design theorem~\cite{brandao_local_designs_2016}, the pulse protocol reaches an approximate unitary $6$-design at linear time $T=\lceil cn\rceil$, giving $\mathbb E M_3^\star(\Psi_T)=O(2^{-n})$.
Markov's inequality and Proposition~\ref{wit:cor-sre-scaling}(ii) then yield Proposition~\ref{app:thm-ising-drive}; further details and quantitative bounds are provided in Appendix~\ref{app:ising-drive-proof}.

\paragraph{Explicit hypergraph states.}
In contrast to the random models above, we construct an explicit deterministic family of $n$-qubit hypergraph states with nearly maximal NsEW.
Specifically, we define
\begin{equation}
 |\Psi_n^{\rm tr}\rangle
 =2^{-n/2}\sum_{x\in\mathbb F_{2^n}}
       (-1)^{\operatorname{tr}(x^7)}|x\rangle,
 \label{app:trace-state}
\end{equation}
where $\operatorname{tr}(x)=\sum_{j=0}^{n-1}x^{2^j}$ is the absolute field trace from $\mathbb F_{2^n}$ to $\mathbb F_2$.
Since $\operatorname{tr}(x^7)$ has Boolean degree at most three, $|\Psi_n^{\rm tr}\rangle$ can be prepared from $|+\rangle^{\otimes n}$ using $Z$, controlled-$Z$ (CZ), and controlled-controlled-$Z$ (CCZ) gates.
Analyzing the ranks of the quadratic Boolean derivatives of $\operatorname{tr}(x^7)$ bounds its Pauli spectrum moments by
\begin{equation}
 M_\alpha^\star(\Psi_n^{\rm tr})\le(2^n-1)2^{-(\alpha-1)(n-4)},\qquad \alpha>1.
 \label{app:trace-moment}
\end{equation}
Combining Eq.~\eqref{app:trace-moment} with Proposition~\ref{wit:cor-sre-scaling}(ii) and taking $\alpha\to\infty$ yields
\begin{equation}
 \begin{aligned}
  \Wbar(\Psi_n^{\rm tr})&\ge[n/2-4-2/\ln2]_+,\\
  \chiCAMPS(\Psi_n^{\rm tr})&\ge\left\lceil(1-\epsilon^2)^2\,2^{n/2-4}\right\rceil.
 \end{aligned}
 \label{app:trace-strong}
\end{equation}
Since $\Wbar\le\lfloor n/2\rfloor$ for any $n$-qubit state, these states attain the maximum $\Wbar$ up to an additive $O(1)$ of the maximum; further details are provided in Appendix~\ref{app:hypergraph-proof}.

\section{Discussion}
\label{sec:discussion}

By introducing NsEW, we have established a resource-theoretic framework linking Clifford-assisted tensor network compression, entanglement, and nonstabilizerness.
Physically, our results delineate two contrasting regimes of classical simulability.
When nonstabilizerness is sparse or structured---as in our noisy qLDPC and critical Wen-plaquette examples---Clifford frames absorb long-range entanglement and yield superpolynomial savings over conventional MPSs.
Conversely, once non-Clifford dynamics or multi-qubit phase gates flatten the Pauli spectrum so that $R_\alpha(\psi)=\Omega(n)$, nonstabilizerness and entanglement become irreducibly intertwined, forcing exponential bond dimensions for CAMPS and superpolynomial ones for higher-dimensional PEPS and tree-based STNs.

Because our lower bounds rely directly on Pauli spectrum moments, they can be experimentally probed via randomized or Bell-basis measurements~\cite{haug_efficient_stabilizer_entropies_2024}.
Looking forward, while NsEW is already well-defined for mixed states, extending our tractable bounds to the mixed-state regime would help clarify the power of STNs for open-system dynamics and noisy or finite-temperature systems.
Another important direction is to identify and rigorously establish STN advantages for ground states of conventional many-body Hamiltonians, and to explore how Pauli-moment diagnostics can guide variational Clifford disentangling algorithms.

\begin{acknowledgments}
YS is supported by startup funding from YMSC, Tsinghua Shuimu Scholar Program, and China Postdoctoral Science Foundation (Grant No.~2026M793709).
SC is supported by National Natural Science Foundation of China (Grants No.~12004205 and No.~12574253).
ZWL is supported in part by National Natural Science Foundation of China Grant No.~12475023, Dushi Program, and a startup funding from the YMSC.
\end{acknowledgments}

\bibliography{main}


\clearpage
\onecolumngrid
\appendixtableofcontents
\clearpage
\twocolumngrid
\appendix

\section{Mathematical foundations of the nonstabilizer entanglement width}
\label{fnd:app:proofs}

\subsection{Bond hierarchy}
\label{fnd:app:hierarchy}

We establish compactness, nesting, and saturation of the bond hierarchy introduced in Sec.~\ref{fnd:sec:theory}.
For a certain $n$ and qubit ordering, the set of normalized $n$-qubit open-boundary MPSs with bond dimension at most $\chi$,
\begin{equation}
 \mathcal M_{n,\chi}=\{\,|\phi\rangle:\langle\phi|\phi\rangle=1,\ \bd(\phi)\le\chi\,\},
\end{equation}
is compact~\cite[Proposition~1]{barthel_closedness_tns_2022}.
Since $\Cliff_n$ is finite, $\Fset_{n,\chi}$ is a finite union of compact unitary images of $\mathcal M_{n,\chi}$.
Taking pure-state projectors and their convex hull preserves compactness in finite dimensions, so $\Kset_{n,\chi}$ is compact.
Continuity of $P(\rho,\sigma)$ therefore ensures that, for every $\rho$, there exists $\sigma_\chi^\star\in\Kset_{n,\chi}$ satisfying
\begin{equation}
 P(\rho,\sigma_\chi^\star)
 =\min_{\sigma\in\Kset_{n,\chi}}P(\rho,\sigma)
 =P_\chi(\rho).
\end{equation}
Thus $P_\chi(\rho)$ in Sec.~\ref{fnd:sec:theory} is well-defined.

Increasing $\chi$ relaxes the bond dimension constraint, giving $\Kset_{n,\chi}\subseteq\Kset_{n,\chi+1}$.
Every $n$-qubit pure state admits an MPS representation with bond dimension at most $\chi_{\max}(n)=2^{\lfloor n/2\rfloor}$.
Thus $\Fset_{n,\chi_{\max}(n)}$ contains every pure state, and its convex hull of projectors is the full state space.
Consequently,
\begin{equation}
 1\ge P_1(\rho)\ge\cdots\ge P_{\chi_{\max}(n)}(\rho)=0.
\end{equation}

\subsection{Resource properties}
\label{fnd:app:resource}

We first define the free operations and then prove the resource properties of $\Wbar$.
Free operations can be defined either as those generated by a specified set of elementary operations or channels that do not generate the resource~\cite{chitambar_resource_theories_2019}.
Let $n$ and $m$ denote the numbers of input and output qubits, respectively.
In our framework, we call a channel $\Lambda:\mathcal L(\mathbb C^{2^n})\to\mathcal L(\mathbb C^{2^m})$ completely hierarchy preserving (CHP) if
\begin{equation}
 (\Lambda\otimes\id_r)(\Kset_{n+r,\chi})
 \subseteq\Kset_{m+r,\chi}
 \quad\text{for every }r,\chi.
 \label{fnd:eq:chp}
\end{equation}
Here $\mathcal L(\mathcal H)$ denotes the space of linear operators on $\mathcal H$, and $\id_r$ is the identity channel on auxiliary qubits.

Examples of CHP channels include Clifford unitaries and their probabilistic mixtures.
The composition of two CHP channels is also CHP.
If two CHP channels act on separate system blocks, their tensor product is also CHP.
Appending a free auxiliary state $\omega\in\Kset_{k,1}$ via $\rho\mapsto\rho\otimes\omega$ is also CHP.
CHP channels also include operations outside the stabilizer framework, such as appending a nonstabilizer single-qubit pure state.

The following proposition summarizes the resource properties of $\Wbar$.
\begin{proposition}[Resource measure criteria]
\label{fnd:thm:resource}
The width $\Wbar$ has the following properties:
\begin{enumerate}
\renewcommand{\labelenumi}{\arabic{enumi}.}
\item \textbf{Convexity.} For $n$-qubit states $\rho_i$ and probabilities $p_i\ge0$ with $\sum_i p_i=1$,
\begin{equation}
 \Wbar\!\left(\sum_i p_i\rho_i\right)
 \le\sum_i p_i\Wbar(\rho_i).
 \label{fnd:eq:convexity}
\end{equation}
\item \textbf{Clifford invariance.} For every $n$-qubit state $\rho$ and $C\in\Cliff_n$,
\begin{equation}
 \Wbar(C\rho C^\dagger)=\Wbar(\rho).
 \label{fnd:eq:clifford-invariance}
\end{equation}
\item \textbf{Faithfulness and bounds.} For every $n$-qubit state $\rho$,
\begin{equation}
 \begin{aligned}
  &0\le\Wbar(\rho)\le\log_2\chi_{\max}(n),\\
  &\Wbar(\rho)=0\iff\rho\in\Kset_{n,1}.
 \end{aligned}
 \label{fnd:eq:faithfulness-bounds}
\end{equation}
\item \textbf{Continuity.} For $n$-qubit states $\rho$ and $\tau$,
\begin{equation}
 |\Wbar(\rho)-\Wbar(\tau)|
 \le2\log_2\chi_{\max}(n)\,P(\rho,\tau).
 \label{fnd:eq:continuity}
\end{equation}
\item \textbf{Monotonicity.} For every CHP channel $\Lambda$,
\begin{equation}
 \Wbar(\Lambda(\rho))\le\Wbar(\rho).
 \label{fnd:eq:monotonicity}
\end{equation}
\item \textbf{Subadditivity.} For an $n$-qubit state $\rho$ and an $m$-qubit state $\tau$,
\begin{equation}
 \Wbar(\rho\otimes\tau)\le\Wbar(\rho)+\Wbar(\tau).
 \label{fnd:eq:subadditivity}
\end{equation}
\end{enumerate}
\end{proposition}

\begin{proof}
\emph{(1) Convexity.}
Fix $n$ and $\chi$, and write
\begin{equation}
 \begin{aligned}
  f_\chi(\psi)&=\max_{\phi\in\Fset_{n,\chi}}|\langle\psi|\phi\rangle|^2,\\
  F_\chi(\rho)&=\max_{\sigma\in\Kset_{n,\chi}}F(\rho,\sigma)
              =1-P_\chi(\rho)^2.
 \end{aligned}
 \label{fnd:eq:roof-definitions}
\end{equation}
We first establish the following identity~\cite{streltsov_geometric_convex_roof_2010}:
\begin{equation}
 F_\chi(\rho)=
 \max_{\rho=\sum_i p_i|\psi_i\rangle\langle\psi_i|}
 \sum_i p_i f_\chi(\psi_i).
 \label{fnd:eq:concave-roof}
\end{equation}
To bound $F_\chi(\rho)$ from above, choose $\sigma\in\Kset_{n,\chi}$ such that $F(\rho,\sigma)=F_\chi(\rho)$, and write $\sigma=\sum_iq_i|\phi_i\rangle\langle\phi_i|$ with $\phi_i\in\Fset_{n,\chi}$.
Consider its purification $|S\rangle=\sum_i\sqrt{q_i}|\phi_i\rangle|i\rangle$.
Uhlmann's theorem~\cite{uhlmann_transition_probability_1976} then gives a purification $|R\rangle=\sum_i\sqrt{p_i}|\psi_i\rangle|i\rangle$ of $\rho$ on the same space such that $|\langle R|S\rangle|^2=F_\chi(\rho)$.
This expansion defines a pure-state decomposition $\rho=\sum_i p_i|\psi_i\rangle\langle\psi_i|$.
Using Cauchy--Schwarz and $\sum_iq_i=1$, we obtain
\begin{equation}
 \begin{aligned}
  F_\chi(\rho)
  &=\left|\sum_i\sqrt{p_iq_i}
                  \langle\psi_i|\phi_i\rangle\right|^2\\
  &\le\sum_i p_i|\langle\psi_i|\phi_i\rangle|^2
  \le\sum_i p_i f_\chi(\psi_i).
 \end{aligned}
 \label{fnd:eq:roof-upper}
\end{equation}
The last expression is bounded by the maximum over all decompositions of $\rho$, proving the upper bound in Eq.~\eqref{fnd:eq:concave-roof}.

Conversely, fix any pure-state decomposition $\rho=\sum_i p_i|\psi_i\rangle\langle\psi_i|$.
For each $i$, define $f_i:=f_\chi(\psi_i)$ and choose $\phi_i\in\Fset_{n,\chi}$ such that $|\langle\psi_i|\phi_i\rangle|^2=f_i$.
Adjust the phase of $|\phi_i\rangle$ so that $\langle\psi_i|\phi_i\rangle=\sqrt{f_i}$.
Set $A=\sum_i p_i f_i$.
If $A>0$, the probabilities $q_i=p_i f_i/A$ sum to one and define a state $\sigma=\sum_iq_i|\phi_i\rangle\langle\phi_i|\in\Kset_{n,\chi}$.
The states
\begin{equation}
 \begin{aligned}
  |R\rangle&=\sum_i\sqrt{p_i}|\psi_i\rangle|i\rangle,\\
  |S\rangle&=\sum_i\sqrt{q_i}|\phi_i\rangle|i\rangle
 \end{aligned}
\end{equation}
purify $\rho$ and $\sigma$, respectively.
Uhlmann's theorem then gives
\begin{equation}
 \begin{aligned}
  F_\chi(\rho)&\ge F(\rho,\sigma)\ge|\langle R|S\rangle|^2\\
  &=\left(\sum_i\sqrt{p_iq_i f_i}\right)^2=A.
 \end{aligned}
 \label{fnd:eq:roof-lower}
\end{equation}
The same lower bound holds trivially when $A=0$.
Since the initial decomposition was arbitrary, maximizing $A$ over all pure-state decompositions and combining with the upper bound proves Eq.~\eqref{fnd:eq:concave-roof}.

Using $P_\chi(\rho)^2=1-F_\chi(\rho)$ gives
\begin{equation}
 P_\chi(\rho)^2=
 \min_{\rho=\sum_i p_i|\psi_i\rangle\langle\psi_i|}
 \sum_i p_i[1-f_\chi(\psi_i)].
 \label{fnd:eq:convex-roof}
\end{equation}
For each $\rho_i$, choose a pure-state decomposition $\rho_i=\sum_j q_{j|i}|\psi_{j|i}\rangle\langle\psi_{j|i}|$ attaining the minimum in Eq.~\eqref{fnd:eq:convex-roof}.
For probabilities $p_i\ge0$ with $\sum_i p_i=1$, their mixture $\rho$ has the pure-state decomposition
\begin{equation}
 \rho=\sum_i p_i\rho_i
 =\sum_{i,j}p_iq_{j|i}|\psi_{j|i}\rangle\langle\psi_{j|i}|.
\end{equation}
The decomposition above gives an upper bound on the minimum in Eq.~\eqref{fnd:eq:convex-roof}:
\begin{equation}
 \begin{aligned}
  P_\chi\!\left(\sum_i p_i\rho_i\right)^2
  &\le\sum_{i,j}p_iq_{j|i}[1-f_\chi(\psi_{j|i})]\\
  &=\sum_i p_iP_\chi(\rho_i)^2.
 \end{aligned}
\end{equation}
Thus $P_\chi^2$ is convex. Summing this inequality over $\chi$ with the positive weights $w_\chi$ yields
\begin{equation}
 \Wbar\!\left(\sum_i p_i\rho_i\right)
 \le\sum_i p_i\Wbar(\rho_i).
 \label{fnd:eq:convexity-proof}
\end{equation}

\emph{(2) Clifford invariance.}
By definition, Clifford unitaries map $\Fset_{n,\chi}$ onto itself, so $C\Kset_{n,\chi}C^\dagger=\Kset_{n,\chi}$ for every $C\in\Cliff_n$.
Using this invariance and the unitary invariance of purified distance, we obtain
\begin{equation}
 \begin{aligned}
  P_\chi(C\rho C^\dagger)
  &=\min_{\sigma\in\Kset_{n,\chi}}P(C\rho C^\dagger,C\sigma C^\dagger)\\
  &=\min_{\sigma\in\Kset_{n,\chi}}P(\rho,\sigma)=P_\chi(\rho).
 \end{aligned}
\end{equation}
Squaring both sides and summing over $\chi$ with weights $w_\chi$ gives $\Wbar(C\rho C^\dagger)=\Wbar(\rho)$.

\emph{(3) Faithfulness and bounds.}
Since $0\le P_\chi(\rho)^2\le1$ and $w_\chi>0$, we have
\begin{equation}
 0\le\Wbar(\rho)
 \le\sum_{\chi=1}^{\chi_{\max}(n)-1}w_\chi
 =\log_2\chi_{\max}(n).
\end{equation}
The positive weights and $P_{\chi_{\max}(n)}(\rho)=0$ imply that $\Wbar(\rho)=0$ precisely when all $P_\chi(\rho)$ vanish.
Since $\Kset_{n,1}\subseteq\Kset_{n,\chi}$, we have $0\le P_\chi(\rho)\le P_1(\rho)$ for every $\chi$.
Thus all $P_\chi(\rho)$ vanish if and only if $P_1(\rho)=0$.
Compactness of $\Kset_{n,1}$ ensures that $P_1(\rho)$ is attained.
Since $P(\rho,\sigma)=0$ if and only if $\rho=\sigma$, we obtain
\begin{equation}
 \Wbar(\rho)=0\iff P_1(\rho)=0\iff\rho\in\Kset_{n,1}.
 \label{fnd:eq:faithfulness-invariance-proof}
\end{equation}

\emph{(4) Continuity.}
Fix $\chi$ and choose $\sigma_\tau\in\Kset_{n,\chi}$ such that $P(\tau,\sigma_\tau)=P_\chi(\tau)$.
By the definition of $P_\chi$ and the triangle inequality,
\begin{equation}
 \begin{aligned}
  P_\chi(\rho)&\le P(\rho,\sigma_\tau)\\
  &\le P(\rho,\tau)+P(\tau,\sigma_\tau)\\
  &=P(\rho,\tau)+P_\chi(\tau).
 \end{aligned}
\end{equation}
Interchanging $\rho$ and $\tau$ gives the reverse bound, so $|P_\chi(\rho)-P_\chi(\tau)|\le P(\rho,\tau)$.
Since $P_\chi(\rho),P_\chi(\tau)\in[0,1]$, we obtain
\begin{equation}
 \begin{aligned}
  |P_\chi(\rho)^2-P_\chi(\tau)^2|
  &\le2|P_\chi(\rho)-P_\chi(\tau)|\\
  &\le2P(\rho,\tau).
 \end{aligned}
 \label{fnd:eq:profile-continuity}
\end{equation}
Summing with weights $w_\chi$ and using $\sum_{\chi<\chi_{\max}(n)}w_\chi=\log_2\chi_{\max}(n)$ gives
\begin{equation}
 |\Wbar(\rho)-\Wbar(\tau)|
 \le2\log_2\chi_{\max}(n)\,P(\rho,\tau).
 \label{fnd:eq:continuity-proof}
\end{equation}

\emph{(5) Monotonicity.}
Let $\Lambda$ be a CHP channel from $n$ input qubits to $m$ output qubits.
For each $\chi$, choose $\sigma_\chi\in\Kset_{n,\chi}$ such that $F(\rho,\sigma_\chi)=F_\chi(\rho)$.
Equation~\eqref{fnd:eq:chp} with $r=0$ ensures that $\Lambda(\sigma_\chi)\in\Kset_{m,\chi}$.
Since fidelity cannot decrease under a quantum channel, we obtain
\begin{equation}
 \begin{aligned}
  F_\chi(\Lambda(\rho))
  &\ge F(\Lambda(\rho),\Lambda(\sigma_\chi))\\
  &\ge F(\rho,\sigma_\chi)=F_\chi(\rho).
 \end{aligned}
 \label{fnd:eq:deterministic-proof}
\end{equation}
Using $P_\chi^2=1-F_\chi$, this gives
\begin{equation}
 P_\chi(\Lambda(\rho))\le P_\chi(\rho)
 \qquad\text{for every }\chi.
\end{equation}
Since $P_\chi=0$ for $\chi\ge\chi_{\max}$, squaring and summing over all $\chi\ge1$ with weights $w_\chi$ yields
\begin{equation}
 \begin{aligned}
  \Wbar(\Lambda(\rho))
  &=\sum_{\chi=1}^{\infty}w_\chi P_\chi(\Lambda(\rho))^2\\
  &\le\sum_{\chi=1}^{\infty}w_\chi P_\chi(\rho)^2
  =\Wbar(\rho).
 \end{aligned}
 \label{fnd:eq:deterministic-ilbd-proof}
\end{equation}

\emph{(6) Subadditivity.}
Since the tensor product of two MPSs of bond dimension at most $\chi$ retains this bound and the tensor product of Clifford unitaries is Clifford, $\Fset_{n,\chi}\otimes\Fset_{m,\chi}\subseteq\Fset_{n+m,\chi}$.
Taking tensor products of convex decompositions therefore gives
\begin{equation}
 \Kset_{n,\chi}\otimes\Kset_{m,\chi}
 \subseteq\Kset_{n+m,\chi}.
 \label{fnd:eq:same-layer-product}
\end{equation}
Choose $\sigma\in\Kset_{n,\chi}$ and $\omega\in\Kset_{m,\chi}$ such that $F(\rho,\sigma)=F_\chi(\rho)$ and $F(\tau,\omega)=F_\chi(\tau)$.
By Eq.~\eqref{fnd:eq:same-layer-product} and multiplicativity of fidelity,
\begin{equation}
 \begin{aligned}
  F_\chi(\rho\otimes\tau)&\ge F(\rho\otimes\tau,\sigma\otimes\omega)\\
  &=F(\rho,\sigma)F(\tau,\omega)\\
  &=F_\chi(\rho)F_\chi(\tau).
 \end{aligned}
\end{equation}
Using $P_\chi^2=1-F_\chi$, we obtain
\begin{equation}
 \begin{aligned}
  P_\chi(\rho\otimes\tau)^2&\le1-F_\chi(\rho)F_\chi(\tau)\\
  &=P_\chi(\rho)^2+P_\chi(\tau)^2\\
  &\quad-P_\chi(\rho)^2P_\chi(\tau)^2\\
  &\le P_\chi(\rho)^2+P_\chi(\tau)^2.
 \end{aligned}
 \label{fnd:eq:product-profile}
\end{equation}
Summing with weights $w_\chi$ gives
\begin{equation}
 \Wbar(\rho\otimes\tau)\le\Wbar(\rho)+\Wbar(\tau).
 \label{fnd:eq:subadditivity-proof}
\end{equation}
\end{proof}

\subsection{Integral representation and bounds on bond dimension}
\label{fnd:app:width}

The width $\Wbar$ admits an integral representation in terms of the minimum bond dimension $\chiCAMPS(\rho)$.
Specifically, Eq.~\eqref{fnd:eq:ilbd} can be rewritten as
\begin{equation}
 \Wbar(\rho)=2\int_0^1\epsilon\log_2\chiCAMPS(\rho)\,d\epsilon.
 \label{fnd:eq:layer-cake}
\end{equation}
Thus $\Wbar$ is twice the weighted integral of the minimum logarithmic bond dimension over error tolerances $\epsilon\in[0,1]$.

To derive Eq.~\eqref{fnd:eq:layer-cake}, recall that, for $t\in[0,1]$, $\chiCAMPS[\sqrt t](\rho)$ is the smallest $\chi$ satisfying $P_\chi(\rho)\le\sqrt t$.
Since $P_\chi(\rho)$ is nonincreasing in $\chi$, we have $P_\chi(\rho)>\sqrt t$ if and only if $\chi<\chiCAMPS[\sqrt t](\rho)$.
Write $k=\chiCAMPS[\sqrt t](\rho)$.
The indicator function $\mathbf1\{P_\chi(\rho)>\sqrt t\}$ equals one for $\chi=1,\ldots,k-1$ and zero otherwise.
We obtain
\begin{equation}
 \begin{aligned}
  &\sum_{\chi=1}^{\chi_{\max}(n)-1}w_\chi\mathbf1\{P_\chi(\rho)>\sqrt t\}=\sum_{\chi=1}^{k-1}w_\chi\\
  &\quad=\log_2 k=\log_2\chiCAMPS[\sqrt t](\rho).
 \end{aligned}
 \label{fnd:eq:indicator}
\end{equation}
For each $\chi$,
\begin{equation}
 \int_0^1\mathbf1\{P_\chi(\rho)>\sqrt t\}\,dt
 =\int_0^{P_\chi(\rho)^2}dt
 =P_\chi(\rho)^2.
\end{equation}
Integrating Eq.~\eqref{fnd:eq:indicator} over $t\in[0,1]$ and then substituting $t=\epsilon^2$ yields
\begin{equation}
 \begin{aligned}
 \Wbar(\rho)&=\sum_{\chi=1}^{\chi_{\max}(n)-1}w_\chi P_\chi(\rho)^2\\
 &=\int_0^1\log_2\chiCAMPS[\sqrt t](\rho)\,dt\\
 &=2\int_0^1\epsilon\log_2\chiCAMPS(\rho)\,d\epsilon.
 \end{aligned}
 \label{fnd:eq:layer-cake-proof}
\end{equation}

To prove Theorem~\ref{fnd:thm:fixed-error}, fix an error tolerance $0<\epsilon<1$ and write $b(t)=\log_2\chiCAMPS[\sqrt t](\rho)$ for $t\in[0,1]$, with $b_\epsilon=b(\epsilon^2)=\log_2\chiCAMPS(\rho)$.
By definition, $b(t)$ is nonincreasing in $t$.
Moreover, $0\le b(t)\le b_{\max}$, where $b_{\max}=\log_2\chi_{\max}(n)=\lfloor n/2\rfloor$.
Thus $b_\epsilon\le b(t)\le b_{\max}$ on $[0,\epsilon^2]$, while $0\le b(t)\le b_\epsilon$ on $[\epsilon^2,1]$.
Integrating over these two intervals gives
\begin{equation}
 \epsilon^2b_\epsilon\le\int_0^1b(t)\,dt
 \le\epsilon^2b_{\max}+(1-\epsilon^2)b_\epsilon.
 \label{fnd:eq:integral-bracket}
\end{equation}
By Eq.~\eqref{fnd:eq:layer-cake-proof}, the integral equals $\Wbar(\rho)$.
Rearranging both inequalities and using $b_\epsilon\ge0$ yields
\begin{equation}
 \max\!\left\{0,
 \frac{\Wbar(\rho)-\epsilon^2b_{\max}}{1-\epsilon^2}\right\}
 \le\log_2\chiCAMPS(\rho)\le\frac{\Wbar(\rho)}{\epsilon^2}.
 \label{fnd:eq:fixed-error-proof}
\end{equation}
This completes the proof.

We now show that, for a pure target, the minimum distance to $\Kset_{n,\chi}$ is attained by a single CAMPS of bond dimension at most $\chi$.
Let $\rho=|\psi\rangle\langle\psi|$ and write any $\sigma\in\Kset_{n,\chi}$ as $\sigma=\sum_i p_i|\varphi_i\rangle\langle\varphi_i|$, with $\varphi_i\in\Fset_{n,\chi}$.
Then
\begin{equation}
 \begin{aligned}
  F(\rho,\sigma)&=\langle\psi|\sigma|\psi\rangle\\
  &=\sum_i p_i|\langle\psi|\varphi_i\rangle|^2\\
  &\le\max_{\varphi\in\Fset_{n,\chi}}|\langle\psi|\varphi\rangle|^2.
 \end{aligned}
\end{equation}
For a maximizing $\varphi\in\Fset_{n,\chi}$, the pure state $|\varphi\rangle\langle\varphi|$ belongs to $\Kset_{n,\chi}$ and attains this bound.
By Eq.~\eqref{fnd:eq:pure-layer}, the states in $\Fset_{n,\chi}$ are precisely those of the form $|\varphi\rangle=C^\dagger|\phi\rangle$, where $C\in\Cliff_n$ and $|\phi\rangle$ is a normalized MPS with $\bd(\phi)\le\chi$.
Substituting this form into the maximum gives
\begin{equation}
 F_\chi(\psi)=
 \max_{C\in\Cliff_n,\,\bd(\phi)\le\chi}
 |\langle\psi|C^\dagger|\phi\rangle|^2.
 \label{fnd:eq:pure-fidelity}
\end{equation}
The condition $P_\chi(\psi)\le\epsilon$ is therefore equivalent to the existence of $C\in\Cliff_n$ and a normalized MPS $|\phi\rangle$ with $\bd(\phi)\le\chi$ satisfying
\begin{equation}
 |\langle\psi|C^\dagger|\phi\rangle|^2\ge1-\epsilon^2.
\end{equation}

\subsection{Relation to entanglement entropy}
\label{fnd:app:entropy}

We show that the NsEW is bounded above by the nonstabilizerness entanglement entropy (NsEE), and hence by the sum of the original state's entanglement entropies across the MPS cuts.
NsEE was introduced in Ref.~\cite{huang_nonstabilizerness_entropy_2025} as the minimum sum of von Neumann entanglement entropies over a prescribed set of bipartitions after a global Clifford transformation.
For a $n$-qubit pure state $|\psi\rangle$ and the $n-1$ chain cuts $[1:j]\,|\,[j+1:n]$ in a chosen qubit ordering, their definition takes the form
\begin{equation}
 \operatorname{NsEE}(\psi)
 =\min_{C\in\Cliff_n}\sum_{j=1}^{n-1}S(\rho_j^{C\psi}),
 \label{fnd:eq:nsee}
\end{equation}
where $\rho_j^{C\psi}=\Tr_{j+1,\ldots,n}(C|\psi\rangle\langle\psi|C^\dagger)$ and $S(\rho)=-\Tr(\rho\log_2\rho)$.
The same Clifford transformation is used for every term in the sum.
Writing $\rho_j=\rho_j^\psi$ for the reduced states before any transformation, we obtain the following bound.

\begin{proposition}[Entanglement entropy upper bound]
\label{fnd:prop:entropy-upper}
For any normalized pure state $|\psi\rangle$ of $n\ge2$ qubits and the chain cuts defined above,
\begin{equation}
 \Wbar(\psi)\le\min_{C\in\Cliff_n}\sum_{j=1}^{n-1}S(\rho_j^{C\psi})\le\sum_{j=1}^{n-1}S(\rho_j).
 \label{fnd:eq:entropy-upper}
\end{equation}
\end{proposition}

\begin{proof}
Fix $C\in\Cliff_n$ and write $|u\rangle=C|\psi\rangle$.
Let $r_j=\rank(\rho_j^{C\psi})$ denote the Schmidt rank of $|u\rangle$ across cut $j$.
Let $\lambda_{j,1}\ge\cdots\ge\lambda_{j,r_j}>0$ be the nonzero eigenvalues of $\rho_j^{C\psi}$, with corresponding orthonormal eigenvectors $|L_{j,k}\rangle$, and define the discarded Schmidt weight $t_j(\chi)=\sum_{k>\chi}\lambda_{j,k}$.
For an integer $\chi\ge1$, define
\begin{equation}
 \begin{aligned}
 \Pi_j&=\left(\sum_{k=1}^{\min\{\chi,r_j\}}
 |L_{j,k}\rangle\langle L_{j,k}|\right)\otimes I_{[j+1:n]},\\
 |v\rangle&=\Pi_1\Pi_2\cdots\Pi_{n-1}|u\rangle.
 \end{aligned}
 \label{fnd:eq:entropy-truncated-mps}
\end{equation}
The projectors act in the order $n-1,\ldots,1$.
Each $\Pi_j$ restricts the Schmidt rank across cut $j$ to at most $\chi$, and all subsequent projectors act entirely on the left side of this cut, preserving that rank bound.
Thus $|v\rangle$ is an unnormalized MPS of bond dimension at most $\chi$.
This construction satisfies the standard MPS truncation bound~\cite{oseledets_tensor_train_2011}.
Indeed, set $|v_n\rangle=|u\rangle$ and $|v_j\rangle=\Pi_j|v_{j+1}\rangle$, so that $|v_1\rangle=|v\rangle$.
Orthogonality of $\Pi_j$ and $I-\Pi_j$ gives
\begin{equation}
 \begin{aligned}
 \|u-v_j\|_2^2
 &=\|(I-\Pi_j)u\|_2^2
   +\|\Pi_j(u-v_{j+1})\|_2^2\\
 &\le t_j(\chi)+\|u-v_{j+1}\|_2^2.
 \end{aligned}
 \label{fnd:eq:entropy-truncation-recursion}
\end{equation}
Iterating this inequality yields $\|u-v\|_2^2\le\sum_{j=1}^{n-1}t_j(\chi)$.

If $v\ne0$, let $|\widehat v\rangle=|v\rangle/\|v\|_2$ be the normalized MPS.
Since $C^\dagger|\widehat v\rangle\in\Fset_{n,\chi}$, we obtain
\begin{equation}
 \begin{aligned}
 P_\chi(\psi)^2
 &\le1-|\langle u|\widehat v\rangle|^2\\
 &=\min_{z\in\mathbb C}\|u-z\widehat v\|_2^2\\
 &\le\|u-v\|_2^2
 \le\sum_{j=1}^{n-1}t_j(\chi).
 \end{aligned}
 \label{fnd:eq:entropy-tail-bound}
\end{equation}
If $v=0$, the truncation bound gives $1=\|u-v\|_2^2\le\sum_{j=1}^{n-1}t_j(\chi)$, so the same bound follows from $P_\chi(\psi)^2\le1$.
Thus, for every integer $\chi\ge1$,
\begin{equation}
 P_\chi(\psi)^2\le\sum_{j=1}^{n-1}t_j(\chi).
 \label{fnd:eq:entropy-profile-bound}
\end{equation}
Using this bound, $w_\chi>0$, $r_j\le\chi_{\max}(n)$, and $\sum_{\chi=1}^{k-1}w_\chi=\log_2k$, with an empty sum for $k=1$, we obtain
\begin{equation}
 \begin{aligned}
 \Wbar(\psi)
 &=\sum_{\chi=1}^{\chi_{\max}(n)-1}w_\chi P_\chi(\psi)^2\\
 &\le\sum_{j=1}^{n-1}\sum_{\chi=1}^{\chi_{\max}(n)-1}
       w_\chi t_j(\chi)\\
 &=\sum_{j=1}^{n-1}\sum_{k=1}^{r_j}\lambda_{j,k}
       \sum_{\chi=1}^{k-1}w_\chi\\
 &=\sum_{j=1}^{n-1}\sum_{k=1}^{r_j}\lambda_{j,k}\log_2k.
 \end{aligned}
 \label{fnd:eq:entropy-upper-proof}
\end{equation}
Recall that $\lambda_{j,1}\ge\cdots\ge\lambda_{j,r_j}>0$ and $\sum_{k=1}^{r_j}\lambda_{j,k}=1$.
For every $1\le k\le r_j$, the ordering therefore gives
\begin{equation}
 k\lambda_{j,k}
 \le\sum_{\ell=1}^{k}\lambda_{j,\ell}
 \le\sum_{\ell=1}^{r_j}\lambda_{j,\ell}=1.
 \label{fnd:eq:ordered-eigenvalue-bound}
\end{equation}
Thus $\lambda_{j,k}\le1/k$, and consequently $\log_2k\le-\log_2\lambda_{j,k}$.
Multiplying by $\lambda_{j,k}$ and summing over $k$ yields
\begin{equation}
 \begin{aligned}
 \sum_{k=1}^{r_j}\lambda_{j,k}\log_2k
 &\le-\sum_{k=1}^{r_j}\lambda_{j,k}\log_2\lambda_{j,k}\\
 &=S(\rho_j^{C\psi}).
 \end{aligned}
 \label{fnd:eq:entropy-log-rank-bound}
\end{equation}
Summing over $j$ and combining with Eq.~\eqref{fnd:eq:entropy-upper-proof} gives $\Wbar(\psi)\le\sum_{j=1}^{n-1}S(\rho_j^{C\psi})$.
Minimizing over $C$ proves the first inequality in Eq.~\eqref{fnd:eq:entropy-upper}; choosing $C=I$ gives the second.
\end{proof}

\section{Relation to nonstabilizerness}
\label{wit:appendix}

\subsection{Upper bounds from stabilizer nullity}
\label{wit:app-nullity}

Throughout this subsection, we consider normalized pure states of $n$ qubits.
Let $\mathcal P_n=\{I,X,Y,Z\}^{\otimes n}$ and define the signed stabilizer group by
\begin{equation}
 \operatorname{Stab}(\psi)
 =\{P\in\{\pm Q:Q\in\mathcal P_n\}:P|\psi\rangle=|\psi\rangle\}.
 \label{wit:eq-stabilizer-group}
\end{equation}
Since all stabilizers share $|\psi\rangle$ as a $+1$ eigenvector, the group is abelian and does not contain $-I$.
If it has $s$ independent generators, then $|\operatorname{Stab}(\psi)|=2^s$, with $0\le s\le n$.
The stabilizer nullity is defined by $\nu(\psi)=n-\log_2|\operatorname{Stab}(\psi)|=n-s$~\cite{beverland_stabilizer_nullity_2020}.

To prove the upper bounds in Proposition~\ref{wit:prop-nullity}, we apply a Clifford transformation that maps $|\psi\rangle$ to a product of $n-\nu(\psi)$ qubits in $|0\rangle$ and a pure state on the remaining $\nu(\psi)$ qubits.

Fix a normalized pure state $|\psi\rangle$ on $n$ qubits, and choose $s=n-\nu(\psi)$ independent generators $g_1,\ldots,g_s$ of $\operatorname{Stab}(\psi)$.
These generators satisfy $g_j|\psi\rangle=|\psi\rangle$ and $[g_i,g_j]=0$ for all $i,j$.
A Clifford unitary maps these generators by conjugation to $\pm Z_1,\ldots,\pm Z_s$, and Pauli corrections fix their signs~\cite{aaronson_stabilizer_simulation_2004}.
The common $+1$ eigenspace of these operators has its first $s$ qubits fixed to $|0\rangle$, so for some Clifford $C$,
\begin{equation}
 C|\psi\rangle
 =|0\rangle^{\otimes(n-\nu)}\otimes|\phi_\nu\rangle,
 \qquad \nu=\nu(\psi),
 \label{wit:eq-nullity-normal-form}
\end{equation}
where $|\phi_\nu\rangle$ is a pure state on the remaining $\nu$ consecutive qubits.

Across a cut after the first $j$ qubits of $|\phi_\nu\rangle$, the Schmidt rank is at most $2^{\min\{j,\nu-j\}}$.
The fixed $|0\rangle$ factors do not increase this rank.
Successive Schmidt decompositions therefore give an exact MPS representation of $C|\psi\rangle$ with bond dimension at most $D_\nu=2^{\lfloor\nu/2\rfloor}$.
Applying $C^\dagger$ yields an exact CAMPS representation of $|\psi\rangle$, so $\chiCAMPS[0](\psi)\le D_\nu$.
In particular, $P_\chi(\psi)=0$ for $\chi\ge D_\nu$.
Using $P_\chi(\psi)^2\le1$ for $1\le\chi<D_\nu$ and the weights $w_\chi=\log_2[(\chi+1)/\chi]$, we obtain
\begin{equation}
 \begin{aligned}
 \Wbar(\psi)
 &\le\sum_{\chi=1}^{D_\nu-1}w_\chi
 =\log_2D_\nu
 =\left\lfloor\frac{\nu(\psi)}2\right\rfloor.
 \end{aligned}
\end{equation}
The sum is empty when $D_\nu=1$.
This proves Proposition~\ref{wit:prop-nullity}(i).

\subsection{Lower bounds from SRE}
\label{wit:app-tail}

We prove the lower bounds in Proposition~\ref{wit:cor-sre-scaling} using the following bounds in terms of Pauli spectrum moments.
\begin{theorem}[Lower bounds from Pauli spectrum moments]
\label{wit:thm-tail}
For a $n$-qubit pure  state $|\psi\rangle$, $\alpha>1$, and an integer $1\le m\le\lfloor n/2\rfloor$, set $K_m=4^m-1$ and
\begin{equation}
 \overline p_\alpha=\min\left\{
  1,\frac{1+K_m^{1-1/\alpha}(M_\alpha^\star)^{1/\alpha}}{2^m}
 \right\},
 \label{wit:purity-envelope}
\end{equation}
where $M_\alpha^\star=\sum_{v\ne0}|\langle\psi|P_v|\psi\rangle|^{2\alpha}$.
Then
\begin{equation}
 \Wbar(\psi)\ge\frac{-\ln\overline p_\alpha-2+2\sqrt{\overline p_\alpha}}{\ln2},
 \label{wit:tail-ilbd}
\end{equation}
and, for $0\le\epsilon<1$,
\begin{equation}
 \chiCAMPS(\psi)\ge
 \left\lceil\frac{(1-\epsilon^2)^2}{\overline p_\alpha}\right\rceil.
 \label{wit:tail-bond}
\end{equation}
\end{theorem}

\begin{proof}
To prove Theorem~\ref{wit:thm-tail}, we first use the Pauli spectrum moments to derive an upper bound on the purity of $m$-qubit reduced states.
We then use this bound to upper-bound the maximum fidelity with states in each layer $\Kset_{n,\chi}$, yielding a lower bound on $\Wbar$.

For an $m$-qubit density operator $\rho_A$, the Pauli expansion gives $\Tr\rho_A^2=2^{-m}\sum_{P_A}[\Tr(\rho_A P_A)]^2$, where $P_A$ ranges over $\{I,X,Y,Z\}^{\otimes m}$.
For any global Clifford $C$, the operators $C^\dagger(P_A\otimes I_{A^c})C$ are, up to signs, $4^m$ distinct $n$-qubit Pauli operators.
Let $W$ denote their labels, with $0\in W$ corresponding to the identity.
For the target state $|\psi\rangle$, let $\rho_A^{C\psi}=\Tr_{A^c}(C|\psi\rangle\langle\psi|C^\dagger)$ denote the reduced state of $C|\psi\rangle$ on $A$.
Write $x_v=|\langle\psi|P_v|\psi\rangle|^2$, where $P_v$ denotes the $n$-qubit Pauli operator with label $v$ and $P_0=I$.
Hence, we have
\begin{equation}
 \begin{aligned}
  \Tr[(\rho_A^{C\psi})^2]
  &=2^{-m}\sum_{P_A}[\Tr(\rho_A^{C\psi}P_A)]^2\\
  &=2^{-m}\left[1+\sum_{v\in W\setminus\{0\}}x_v\right]\\
  &\le2^{-m}\left[1+K_m^{1-1/\alpha}
        \left(\sum_{v\in W\setminus\{0\}}x_v^\alpha\right)^{1/\alpha}\right]
  \\
  &\le2^{-m}\left[1+K_m^{1-1/\alpha}(M_\alpha^\star)^{1/\alpha}\right].
 \end{aligned}
 \label{wit:holder-proof}
\end{equation}
Here $M_\alpha^\star=\sum_{v\ne0}x_v^\alpha$ for $\alpha>1$, with the sum taken over all nonidentity $n$-qubit Pauli labels.
The first inequality follows from H\"older's inequality applied to the $K_m=4^m-1$ nonidentity Pauli labels, while the second follows from the nonnegativity of $x_v$.
Since the purity of a density operator is at most one, we obtain
\begin{equation}
 \Tr[(\rho_A^{C\psi})^2]\le\overline p_\alpha,
 \label{wit:uniform-purity}
\end{equation}
for every global Clifford $C$ and every $m$-qubit subsystem $A$, where
\begin{equation}
 \overline p_\alpha=\min\left\{
  1,\frac{1+K_m^{1-1/\alpha}(M_\alpha^\star)^{1/\alpha}}{2^m}
 \right\}.
 \label{wit:purity-envelope-proof}
\end{equation}
This also implies $S_2(\rho_A^{C\psi})=-\log_2\Tr[(\rho_A^{C\psi})^2]\ge-\log_2\overline p_\alpha$ and $\rank(\rho_A^{C\psi})\ge1/\overline p_\alpha$, using $1\le\rank(\rho_A^{C\psi})\Tr[(\rho_A^{C\psi})^2]$.

Fix a bipartition of the target pure state, and let $\lambda_1\ge\lambda_2\ge\cdots$ be the eigenvalues of its reduced density operator on one side.
Suppose the purity satisfies $\sum_j\lambda_j^2\le\overline p$.
The maximum squared overlap with a normalized state of Schmidt rank at most $\chi$ across this cut is $\sum_{j=1}^\chi\lambda_j$.
The Cauchy--Schwarz inequality then gives
\begin{equation}
 \sum_{j=1}^\chi\lambda_j\le
 \sqrt{\chi\sum_j\lambda_j^2}\le\sqrt{\chi\overline p}.
 \label{wit:kyfan-proof}
\end{equation}
Every normalized bond-$\chi$ MPS $|\phi\rangle$ has Schmidt rank at most $\chi$ across each MPS cut.
Applying Eq.~\eqref{wit:kyfan-proof} to $C|\psi\rangle$ at an $m$-qubit MPS cut with $\overline p=\overline p_\alpha$ therefore gives $|\langle\psi|C^\dagger|\phi\rangle|^2\le\sqrt{\chi\overline p_\alpha}$.
For a pure target, the fidelity with a mixture is the weighted average of the fidelities with its components: $F(\psi,\sum_i p_i|\varphi_i\rangle\langle\varphi_i|)=\sum_i p_i|\langle\psi|\varphi_i\rangle|^2$.
Thus the maximum over $\Kset_{n,\chi}$ is attained by a pure state in $\Fset_{n,\chi}$:
\begin{equation}
  F_\chi(\psi)=\max_{\sigma\in\Kset_{n,\chi}}F(\psi,\sigma)=\max_{\varphi\in\Fset_{n,\chi}}|\langle\psi|\varphi\rangle|^2.
\end{equation}
Since this bound holds for every global Clifford $C$, we obtain, for $1\le\chi\le \chi_{\max}(n)$,
\begin{equation}
 F_\chi(\psi)\le\min\{1,\sqrt{\chi\overline p_\alpha}\}.
 \label{wit:tail-fidelity}
\end{equation}

We next derive the lower bound on $\Wbar$.
Using $P_\chi^2=1-F_\chi$ and Eq.~\eqref{wit:tail-fidelity}, we obtain a lower bound on $\Wbar$ by summing over the bond dimensions with weights $w_\chi$.
For $1/\chi_{\max}(n)\le\overline p\le1$, let $f(u)=[1-\sqrt{\overline p\,2^u}]_+$.
Since $f(u)$ is nonincreasing, on $[\log_2\chi,\log_2(\chi+1)]$ it is bounded above by $[1-\sqrt{\chi\overline p}]_+$.
Therefore
\begin{equation}
 \begin{aligned}
  \sum_{\chi=1}^{\chi_{\max}(n)-1}w_\chi[1-\sqrt{\chi\overline p}]_+
  &\ge\int_0^{\log_2 \chi_{\max}(n)}f(u)\,du\\
  &=\int_0^{-\log_2\overline p}
        (1-\sqrt{\overline p}\,2^{u/2})\,du\\
  &=\frac{-\ln\overline p-2+2\sqrt{\overline p}}{\ln2}.
 \end{aligned}
 \label{wit:integral-proof}
\end{equation}
The second equality follows from $-\log_2\overline p\le\log_2\chi_{\max}(n)$ and the fact that $f(u)=0$ for $u\ge-\log_2\overline p$.
Since $\overline p_\alpha\ge2^{-m}\ge1/\chi_{\max}(n)$, substituting $\overline p=\overline p_\alpha$ gives
\begin{equation}
 \begin{aligned}
 \Wbar(\psi)&\ge
 \sum_{\chi=1}^{\chi_{\max}(n)-1}w_\chi[1-\sqrt{\chi\overline p_\alpha}]_+\\
 &\ge\frac{-\ln\overline p_\alpha-2+2\sqrt{\overline p_\alpha}}{\ln2},
 \end{aligned}
 \label{wit:tail-ilbd-proof}
\end{equation}
which proves Eq.~\eqref{wit:tail-ilbd}.

Finally, fix $0\le\epsilon<1$ and set $\chi=\chiCAMPS(\psi)$.
By definition, $P_\chi(\psi)\le\epsilon$.
Using $F_\chi(\psi)=1-P_\chi(\psi)^2$ and Eq.~\eqref{wit:tail-fidelity} gives
\begin{equation*}
 1-\epsilon^2\le F_\chi(\psi)\le\sqrt{\chi\overline p_\alpha}.
\end{equation*}
Squaring and rearranging gives $\chi\ge(1-\epsilon^2)^2/\overline p_\alpha$.
Since $\chi$ is an integer, we obtain
\begin{equation}
 \chiCAMPS(\psi)\ge
 \left\lceil\frac{(1-\epsilon^2)^2}{\overline p_\alpha}\right\rceil.
 \label{wit:tail-bond-proof}
\end{equation}
This proves Eq.~\eqref{wit:tail-bond} and completes the proof of Theorem~\ref{wit:thm-tail}.
\end{proof}

Fix $\alpha>2$ and $0\le\epsilon<1$.
The definition of SRE gives
\begin{equation}
 M_\alpha^\star=2^{n-(\alpha-1)S_\alpha^{\rm stab}(\psi)}-1,
 \qquad \mu_\alpha:=-\log_2 M_\alpha^\star.
\end{equation}
Define
\begin{equation}
 \begin{aligned}
 R:=R_\alpha(\psi)
 &=\min\!\left\{\frac n2,\,
 -\frac{\log_2\!\left(2^{n-(\alpha-1)S_\alpha^{\rm stab}(\psi)}-1\right)}{2(\alpha-1)}\right\}\\
 &=\min\!\left\{\frac n2,\frac{\mu_\alpha}{2(\alpha-1)}\right\}.
 \end{aligned}
 \label{wit:sre-rate-proof}
\end{equation}
With $C_0=2+2/\ln2$, we will show that
\begin{equation}
 \begin{aligned}
 \Wbar(\psi)&\ge[R-C_0]_+,\\
 \chiCAMPS(\psi)&\ge
 \left\lceil(1-\epsilon^2)^2\,2^{R-2}\right\rceil,
 \end{aligned}
\end{equation}
where $[x]_+=\max\{x,0\}$.
If $R\le2$, the two right-hand sides are zero and one, respectively: $C_0>2$ and $0<(1-\epsilon^2)^2 2^{R-2}\le1$.
The bounds then follow from $\Wbar\ge0$ and $\chiCAMPS\ge1$.

For $R>2$, choose the cut size
\begin{equation}
 m=\lfloor R\rfloor
 =\min\!\left\{\left\lfloor\frac n2\right\rfloor,
 \left\lfloor\frac{\mu_\alpha}{2(\alpha-1)}\right\rfloor\right\}.
 \label{wit:sre-cut-proof}
\end{equation}
This choice satisfies $2\le m\le\lfloor n/2\rfloor$ and $2(\alpha-1)m\le\mu_\alpha$.
Since $K_m=4^m-1\le2^{2m}$ and $M_\alpha^\star=2^{-\mu_\alpha}$, the purity bound in Eq.~\eqref{wit:purity-envelope-proof} becomes
\begin{equation}
 \begin{aligned}
 \overline p_\alpha
 &\le2^{-m}\left[1+K_m^{1-1/\alpha}2^{-\mu_\alpha/\alpha}\right]\\
 &\le2^{-m}\left[1+
 2^{[2(\alpha-1)m-\mu_\alpha]/\alpha}\right]\\
 &\le2^{1-m}<1.
 \end{aligned}
 \label{wit:sre-balanced-purity}
\end{equation}
Applying Theorem~\ref{wit:thm-tail} and using $m\ge R-1$ gives
\begin{equation}
 \begin{aligned}
 \Wbar(\psi)
 &\ge-\log_2\overline p_\alpha-\frac2{\ln2}\\
 &\ge m-1-\frac2{\ln2}\ge R-C_0,\\
 \chiCAMPS(\psi)
 &\ge\left\lceil(1-\epsilon^2)^2\,2^{m-1}\right\rceil\\
 &\ge\left\lceil(1-\epsilon^2)^2\,2^{R-2}\right\rceil.
 \end{aligned}
 \label{wit:sre-explicit-proof}
\end{equation}
Combining the width estimate with $\Wbar(\psi)\ge0$ gives
$\Wbar(\psi)\ge[R-C_0]_+$.
This establishes the SRE lower bounds in Proposition~\ref{wit:cor-sre-scaling}(ii).

Other choices of $m$ in Theorem~\ref{wit:thm-tail} can give sharper bounds at finite $n$.
For any admissible $m$, the width estimate is strictly positive precisely when $\overline p_\alpha<1$, since $-\ln p-2+2\sqrt p$ is positive for $0<p<1$ and vanishes at $p=1$.
In terms of SRE, this condition is
\begin{equation}
 \overline p_\alpha<1
 \quad\Longleftrightarrow\quad
 S_\alpha^{\rm stab}(\psi)>
 \frac{n-\log_2\!\left[1+\frac{2^m-1}{(2^m+1)^{\alpha-1}}\right]}{\alpha-1}.
 \label{wit:sre-positivity-proof}
\end{equation}

\subsection{Entanglement lower bounds from nonstabilizerness}
\label{wit:app-sre-entanglement}

Prior studies have linked nonstabilizerness and entanglement via ensemble averages~\cite{tirrito_entanglement_flatness_2024,iannotti_entanglement_stabilizer_2025}, few-qubit and nonlocal magic tradeoffs~\cite{roman_magic_entanglement_frontiers_2026,cao_gravitational_magic_2025}, and bounds using local stabilizer data or spectral anti-flatness~\cite{gu_magic_entanglement_2025,jha_magic_su2_2026}.
In this subsection, we state and prove Corollary~\ref{wit:cor-sre-entanglement}, which yields the entanglement lower bound in Eq.~\eqref{wit:sre-entanglement-bound} and a uniform volume-law criterion directly from the SRE~\cite{turkeshi_pauli_spectrum_2025}, bypassing local data and averaging.

\begin{corollary}[Entanglement lower bounds from nonstabilizerness]
\label{wit:cor-sre-entanglement}
For any pure $n$-qubit state $|\psi\rangle$, bipartition $A|A^c$ with $m=\min\{|A|,|A^c|\}\ge1$, and $\alpha>2$, the entanglement entropy $S(\rho_A)=-\Tr(\rho_A\log_2\rho_A)$ of $\rho_A=\Tr_{A^c}|\psi\rangle\langle\psi|$ satisfies
\begin{equation}
 S(\rho_A)\ge
 \left[m-\log_2\!\left(1+\left(\frac{4^m-1}{4^{R_\alpha(\psi)}}\right)^{1-1/\alpha}\right)\right]_+.
 \label{wit:sre-entanglement-bound-formal}
\end{equation}
In particular, if $R_\alpha(\psi)\ge cn$ with $c>(\alpha-2)/[4(\alpha-1)]$ for a constant $\alpha>2$, then $|\psi\rangle$ exhibits volume-law entanglement, $S(\rho_A)=\Omega(n)$, across all balanced bipartitions ($m=\lfloor n/2\rfloor$).
\end{corollary}

\begin{proof}
The two reduced states of a bipartite pure state have the same nonzero spectrum, so we may assume $|A|=m\le n/2$.
Let $W_A$ be the $K_m=4^m-1$ nonidentity Pauli labels supported entirely on $A$, and put $x_v=|\langle\psi|P_v|\psi\rangle|^2$.
For any $\alpha>1$, the Pauli expansion and H\"older's inequality give
\begin{equation}
 \begin{aligned}
 \Tr\rho_A^2
 &=2^{-m}\left(1+\sum_{v\in W_A}x_v\right)\\
 &\le2^{-m}\left[1+K_m^{1-1/\alpha}
 \left(\sum_{v\in W_A}x_v^\alpha\right)^{1/\alpha}\right]\\
 &\le2^{-m}\left[1+K_m^{1-1/\alpha}(M_\alpha^\star)^{1/\alpha}\right].
 \end{aligned}
 \label{wit:sre-entanglement-purity-proof}
\end{equation}
Write $S_2(\rho_A)=-\log_2\Tr\rho_A^2$ for the second R\'enyi entropy~\cite{renyi_measures_entropy_1961}. By Eq.~\eqref{wit:sre-rate-proof}, $M_\alpha^\star=2^{n-(\alpha-1)S_\alpha^{\rm stab}(\psi)}-1\le 2^{-2(\alpha-1)R_\alpha(\psi)}$, so
\begin{equation}
 K_m^{1-1/\alpha}(M_\alpha^\star)^{1/\alpha}
 \le\left(\frac{4^m-1}{4^{R_\alpha(\psi)}}\right)^{1-1/\alpha}.
\end{equation}
Taking $-\log_2$ in Eq.~\eqref{wit:sre-entanglement-purity-proof} and using $S(\rho_A)\ge S_2(\rho_A)\ge0$ gives, for all $\alpha>1$,
\begin{equation}
 S(\rho_A)\ge
 \left[m-\log_2\!\left(1+\left(\frac{4^m-1}{4^{R_\alpha(\psi)}}\right)^{1-1/\alpha}\right)\right]_+.
 \label{wit:sre-entanglement-bound-proof}
\end{equation}
Its right-hand side is strictly positive exactly when $2^{-2(\alpha-1)R_\alpha(\psi)}<(2^m-1)/(2^m+1)^{\alpha-1}$.

We next establish the volume-law entanglement criterion.
Using $K_m\le2^{2m}$ and $M_\alpha^\star\le2^{-2(\alpha-1)R_\alpha(\psi)}$ in Eq.~\eqref{wit:sre-entanglement-purity-proof} yields
\begin{equation}
 \Tr\rho_A^2\le2^{-m}+2^{-[2(\alpha-1)R_\alpha(\psi)-(\alpha-2)m]/\alpha}.
 \label{wit:sre-entanglement-volume-purity}
\end{equation}
If $R_\alpha(\psi)\ge cn$, the inequality $2^{-a}+2^{-b}\le2^{1-\min\{a,b\}}$ together with $S(\rho_A)\ge S_2(\rho_A)$ gives
\begin{equation}
 S(\rho_A)\ge
 \min\!\left\{m,\frac{2(\alpha-1)cn-(\alpha-2)m}{\alpha}\right\}-1.
\end{equation}
For balanced bipartitions $m=\lfloor n/2\rfloor$, this scales as $\Omega(n)$ whenever $c>(\alpha-2)/[4(\alpha-1)]$.
All estimates depend only on $R_\alpha(\psi)$ and $m$, so they hold simultaneously for all such bipartitions.
\end{proof}

\section{Random Clifford+\texorpdfstring{$T$}{T} circuits}
\label{wit:app-tdoped}

We first revisit the Clifford disentangling protocol of Refs.~\cite{fux_clifford_disentangling_2025,liu_clifford_t_camps_2026} and show that it yields an exact bond-1 CAMPS representation with high probability when $t\le n-\omega(1)$.
We then state and prove a quantitative version of Proposition~\ref{app:prop-tdoped} (Proposition~\ref{app:prop-tdoped-formal}) by establishing upper bounds on the higher Pauli spectrum moments, which yield an exponential lower bound on the CAMPS bond dimension for every $c>1$.

\subsection{Bond-1 CAMPS for $t\le n-\omega(1)$}\label{wit:app-bond1}

We show that the random Clifford+$T$ circuit admits an exact bond-1 CAMPS representation with high probability when $t\le n-\omega(1)$, where $t$ is the number of $T$ gates.
More precisely, the sequential disentangling construction yields
\begin{equation}
 \Pr\{\chiCAMPS[0](\psi_t)>1\}
 \le\frac{2^t-1}{2^n},\qquad 0\le t\le n.
 \label{wit:tdoped-low-density}
\end{equation}
We use the controlled-Pauli implementation of the disentangling step given in Ref.~\cite{liu_clifford_t_camps_2026}.
Conjugating each $T$ gate by the adjacent random Clifford transforms its Pauli generator into a uniformly random nonidentity Pauli operator $P$.
Thus, up to Clifford transformations and a global phase, the $T$ gate becomes a rotation $e^{-i\pi P/8}$.
Its sign is immaterial to the bounds below.
If $P$ contains $X$ or $Y$ on one of the $|0\rangle$ qubits, write $P=A_k\otimes Q$ at that qubit.
The controlled Pauli
$\mathcal D=|0\rangle\langle0|_k\otimes I+|1\rangle\langle1|_k\otimes Q$
is Clifford and satisfies
\begin{equation}
 \begin{aligned}
 &\mathcal D e^{-i\pi(A_k\otimes Q)/8}
       (|0\rangle_k\otimes|\eta\rangle)\\
 &\qquad=(e^{-i\pi A_k/8}|0\rangle_k)\otimes|\eta\rangle .
 \end{aligned}
 \label{wit:tdoped-fresh-decoding}
\end{equation}
Thus, one $|0\rangle$ qubit is converted into a state Clifford-equivalent to $|T\rangle$, without increasing the bond dimension.

If the first $j$ disentangling steps succeed, a Clifford transformation brings the state into a form with $z_j$ qubits in $|0\rangle$ and the remaining qubits forming an MPS of bond dimension one.
These Clifford transformations can be combined into a single Clifford acting on the final state.
Initially $z_0=n$, and each step consumes at most one $|0\rangle$ qubit, so $z_j\ge n-j$.

The construction fails only if $P$ contains exclusively $I$ or $Z$ on the $z_j$ qubits, in which case the rotation acts entirely on the MPS block.
With $D_n=2^n$, the conditional probability of this event is
\begin{equation}
 p_j=\frac{2^{2n-z_j}-1}{D_n^2-1}
 \le\frac{D_n\,2^j-1}{D_n^2-1}<2^{j-n},\qquad j<n.
 \label{wit:tdoped-failure-probability}
\end{equation}
The numerator counts the nonidentity Pauli operators containing only $I$ or $Z$ on the $z_j$ qubits.

Let $F_t$ count the failure events in the first $t$ steps.
The union bound and Eq.~\eqref{wit:tdoped-failure-probability} give $\Pr\{F_t>0\}\le\sum_{j=0}^{t-1}2^{j-n}=(2^t-1)2^{-n}$ for $0\le t\le n$.
On the event $F_t=0$, a Clifford maps $|\psi_t\rangle$ to $|0\rangle^{\otimes(n-t)}\otimes|T\rangle^{\otimes t}$.
Thus $\chiCAMPS[0](\psi_t)=1$ and $\Wbar(\psi_t)=0$ on this event, yielding Eq.~\eqref{wit:tdoped-low-density} for the known bond-1 regime.
In particular, if $n-t\to\infty$ as $n\to\infty$, the disentangling construction yields an exact CAMPS representation with bond dimension one with probability approaching one.
The same event has $S_\alpha^{\rm stab}(\psi_t)=tS_\alpha^{\rm stab}(T)$, so SRE can be extensive while $\Wbar(\psi_t)=0$.

\subsection{Exponential CAMPS bond dimension for $t=\lceil cn\rceil$}

In this subsection, we establish an exponential lower bound on the CAMPS bond dimension for $t=\lceil cn\rceil$ with any $c>1$.
We first derive identities for Pauli expectation values and their transformations under Pauli rotations.
We then use these identities to establish a recurrence for higher Pauli spectrum moments, which yields the desired lower bounds on $\Wbar$ and the CAMPS bond dimension.

\begin{proposition}[Exponential CAMPS bond in random Clifford+$T$ circuits]
\label{app:prop-tdoped-formal}
For $t=\lceil cn\rceil$ with $c>1$, set $a_\alpha=\log_2[2/(1+2^{1-\alpha})]$.
Since $a_\alpha\uparrow1$, we can choose an integer $\alpha\ge3$ such that $ca_\alpha>1$.
Define $\beta_\alpha(c)=\min\{\alpha-2,ca_\alpha-1\}>0$ and the positive rate $\gamma_\alpha(c)=\beta_\alpha(c)/[4(\alpha-1)]$.
For every $n\ge1$, with probability at least $1-2^{-\beta_\alpha(c)n/2}$, the bounds
\begin{equation}
 \begin{aligned}
  \Wbar(\psi_t)&\ge\gamma_\alpha(c)n-O(1),\\
  \chiCAMPS(\psi_t)&\ge(1-\epsilon^2)^2\,2^{\gamma_\alpha(c)n-O(1)}
 \end{aligned}
 \label{wit:tdoped-width-obstruction}
\end{equation}
hold simultaneously for all $0\le\epsilon<1$, where the $O(1)$ constants depend only on $\alpha$.
\end{proposition}

\subsubsection{Pauli expectation identities and rotation rules}\label{wit:app-pauli}

We establish several identities for Pauli expectation values and their transformations under Pauli rotations.
We will use these identities below to derive the moment bounds needed for the exponential CAMPS bond dimension lower bound.

For a pure state $\rho=|\psi\rangle\langle\psi|$ on $n$ qubits, let $a_Q=\Tr(\rho Q)$, where $Q$ ranges over the $n$-qubit Pauli operators. 
For two Pauli operators $P$ and $Q$, we write $[P,Q]=0$ if they commute and $[P,Q]=1$ if they anticommute, so that $PQP=(-1)^{[P,Q]}Q$.

Since the Pauli operators form an orthogonal basis, we have
\begin{equation*}
 \rho=\frac{1}{D_n}\sum_Q a_Q Q,
 \qquad
 \sum_Q a_Q^2=D_n\Tr(\rho^2)=D_n,
\end{equation*}
where the last equality follows from the purity of $\rho$.
Conjugating the Pauli expansion by $P$ gives
\begin{equation*}
 P\rho P=\frac{1}{D_n}\sum_Q(-1)^{[P,Q]}a_Q Q.
\end{equation*}
Using the orthogonality of Pauli operators, we therefore obtain
\begin{equation*}
 D_n\Tr(\rho P\rho P)=\sum_Q(-1)^{[P,Q]}a_Q^2.
\end{equation*}
Moreover, since $\rho$ is pure, $\rho P\rho=a_P\rho$, which implies $\Tr(\rho P\rho P)=a_P^2$.
Combining these identities, and separating the commuting and anticommuting terms, yields
\begin{equation}
 \begin{aligned}
  \sum_Q(-1)^{[P,Q]}a_Q^2
     &=D_n\,\Tr(\rho P\rho P)=D_n\,a_P^2,\\
  \sum_{Q:\,[P,Q]=1}a_Q^2
     &=\frac{D_n}{2}(1-a_P^2).
 \end{aligned}
 \label{wit:tdoped-anticommuting-mass}
\end{equation}

Next, we consider the effect of the Pauli rotation $U_P=e^{-i\pi P/8}$ arising from conjugating a $T$ gate by a Clifford gate, as established in Appendix~\ref{wit:app-bond1}.
If $P$ and $Q$ commute, then $U_P^\dagger Q U_P=Q$, so the expectation value $a_Q$ remains unchanged.
If they anticommute, define $R=iPQ$, which is also a Pauli operator.
Using $P^2=I$ and $PQ=-QP$, we obtain
\begin{equation}
 \begin{aligned}
 U_P^\dagger Q U_P&=\frac{Q+R}{\sqrt2},\\
 U_P^\dagger R U_P&=\frac{R-Q}{\sqrt2}.
 \end{aligned}
 \label{wit:tdoped-pauli-rotation}
\end{equation}
Thus, for each anticommuting pair $Q,R$, the $T$ rotation transforms their expectation values $a_Q$ and $a_R$ into $(a_Q+a_R)/\sqrt2$ and $(a_R-a_Q)/\sqrt2$, respectively.

\subsubsection{Moment bounds and proof of the lower bounds}

We now use the Pauli rotation identities established in Appendix~\ref{wit:app-pauli} to bound the higher moments of the Pauli spectrum.
Our goal is to show that, for $t=\lceil cn\rceil$ with any $c>1$, a sufficiently high moment becomes exponentially small in $n$ with high probability.
By Proposition~\ref{wit:cor-sre-scaling}(ii), this implies a linear lower bound on $\Wbar$ and an exponential lower bound on the CAMPS bond dimension at fixed approximation error.

To bound the Pauli moments after $t$ random Clifford+$T$ layers, we first consider the effect of a single Pauli rotation $U_P=e^{-i\pi P/8}$ on a pure state $\rho$, particularly on its Pauli expectation values $a_Q=\Tr(\rho Q)$, where $Q$ ranges over all $n$-qubit Pauli operators.
As shown in Appendix~\ref{wit:app-pauli}, $U_P$ changes the Pauli expectation value $a_Q$ only when $Q$ anticommutes with $P$.
In this case, let $R=iPQ$ and denote the expectation values of $Q$ and $R$ by $a=a_Q$ and $b=a_R$, respectively.
We further define $u=a^2$ and $v=b^2$.
Thus, their contribution to the $\alpha$-th Pauli moment changes from $a^{2\alpha}+b^{2\alpha}$ to
\begin{equation*}
 \begin{aligned}
 &2^{-\alpha}\big[(a+b)^{2\alpha}+(a-b)^{2\alpha}\big]\\
 &\quad=2^{1-\alpha}\sum_{k=0}^{\alpha}
 \binom{2\alpha}{2k}u^kv^{\alpha-k},
 \end{aligned}
\end{equation*}
where we used Eq.~\eqref{wit:tdoped-pauli-rotation} and the cancellation of odd powers in the binomial expansion.
For integers $\alpha>2$ and $1\le k\le\alpha-1$, we bound each term using the weighted arithmetic-geometric mean inequality:
\begin{equation}
 u^kv^{\alpha-k}\le
 \frac{k-1}{\alpha-2}u^{\alpha-1}v+
 \frac{\alpha-k-1}{\alpha-2}uv^{\alpha-1}.
 \label{wit:tdoped-mixed-powers}
\end{equation}
Substituting this bound into the binomial expansion and collecting terms, we obtain
\begin{equation}
 \begin{aligned}
 &2^{-\alpha}\big[(a+b)^{2\alpha}+(a-b)^{2\alpha}\big]\\
 &\quad\le2^{1-\alpha}(u^\alpha+v^\alpha)\\
 &\qquad+(2^{\alpha-1}-2^{1-\alpha})(u^{\alpha-1}v+uv^{\alpha-1}).
 \end{aligned}
 \label{wit:tdoped-pair-bound}
\end{equation}
For $\alpha=2$, the same bound follows directly from the binomial expansion, and equality holds for $\alpha=2,3$.

We now extend this pairwise bound to the moment $M_\alpha^\star$ by summing over all Pauli operators.
Let $(M_\alpha^\star)'$ denote the moment after applying $U_P$.
The expectation values of Pauli operators commuting with $P$ remain unchanged, while those anticommuting with $P$ satisfy Eq.~\eqref{wit:tdoped-pair-bound}.
Summing over all Pauli operators, we obtain
\begin{equation}
 \begin{aligned}
 (M_\alpha^\star)'
 &\le M_\alpha^\star
 -(1-2^{1-\alpha})
 \sum_{Q:\,[P,Q]=1}a_Q^{2\alpha}\\
 &\quad +(2^{\alpha-1}-2^{1-\alpha})
 \sum_{Q:\,[P,Q]=1}a_Q^{2\alpha-2}a_{iPQ}^2.
 \end{aligned}
 \label{wit:tdoped-single-rotation-bound}
\end{equation}

We now average this inequality over a uniformly random nonidentity Pauli operator $P$.
For each fixed $Q\ne I$, exactly $D_n^2/2$ of the $D_n^2-1$ possible operators $P$ anticommute with $Q$.
Therefore,
\begin{equation*}
 \mathbb E_P
 \sum_{Q:\,[P,Q]=1}a_Q^{2\alpha}
 =
 \frac{D_n^2}{2(D_n^2-1)}M_\alpha^\star.
\end{equation*}
We next evaluate the average of $\sum_{Q:\,[P,Q]=1}a_Q^{2\alpha-2}a_{iPQ}^2$.
For each fixed $Q\ne I$, as $P$ ranges over the Pauli operators anticommuting with $Q$, so does $R=iPQ$, up to an overall sign.
Using Eq.~\eqref{wit:tdoped-anticommuting-mass}, we obtain
\begin{equation*}
 \begin{aligned}
 &\mathbb E_P
 \sum_{Q:\,[P,Q]=1}a_Q^{2\alpha-2}a_{iPQ}^2\\
 &\quad=
 \frac{1}{D_n^2-1}
 \sum_{Q\ne I}a_Q^{2\alpha-2}
 \sum_{R:\,[Q,R]=1}a_R^2\\
 &\quad=
 \frac{D_n}{2(D_n^2-1)}
 (M_{\alpha-1}^\star-M_\alpha^\star).
 \end{aligned}
\end{equation*}
Substituting these two identities into Eq.~\eqref{wit:tdoped-single-rotation-bound}, we obtain, for every integer $\alpha\ge2$,
\begin{equation}
 \begin{aligned}
  \mathbb E_P(M_\alpha^\star)'&\le\lambda_\alpha M_\alpha^\star+
       \kappa_\alpha M_{\alpha-1}^\star,\\
  \kappa_\alpha& :=\frac{(2^{\alpha-2}-2^{-\alpha})D_n}{D_n^2-1},\\
  \lambda_\alpha& :=1-\frac{(1-2^{1-\alpha})D_n^2}{2(D_n^2-1)}-\kappa_\alpha.
 \end{aligned}
 \label{wit:tdoped-higher-recurrence}
\end{equation}
Here $M_1^\star=D_n-1$ follows from purity, and the inequality holds with equality for $\alpha=2,3$.

We now extend this single-step bound to the $t$ random Clifford+$T$ layers to bound the expected Pauli moments of the resulting state.
Let $r_\alpha=1/2+2^{-\alpha}$ and $u_\alpha(t)=\mathbb E M_\alpha^\star(\psi_t)$, where the expectation is over the random Clifford gates.
Since $\lambda_\alpha\le r_\alpha$ and $\kappa_\alpha\le2^{\alpha-1}/D_n$ for $D_n\ge2$, Eq.~\eqref{wit:tdoped-higher-recurrence} implies
\begin{equation}
 u_\alpha(t+1)\le r_\alpha u_\alpha(t)+\frac{2^{\alpha-1}}{D_n}\,u_{\alpha-1}(t).
 \label{wit:tdoped-comparison-recurrence}
\end{equation}
We next prove by induction on $\alpha$ that
\begin{equation}
 u_\alpha(t)\le2^{\alpha^2-1}\sum_{j=1}^\alpha D_n^{j-\alpha+1}r_j^t.
 \label{wit:tdoped-higher-sum}
\end{equation}
First, the initial state $|0^n\rangle$ satisfies $u_\alpha(0)=D_n-1$.
Since $\psi_t$ is pure for every $t$, we have
$\sum_Q a_Q^2=D_n$.
Excluding the identity operator, we obtain $M_1^\star(\psi_t)=D_n-1$, and hence $u_1(t)=D_n-1$.
For $\alpha=1$, the right-hand side of Eq.~\eqref{wit:tdoped-higher-sum} equals $D_n$, since $r_1=1$.
Therefore, the bound holds for $\alpha=1$.

Next, suppose Eq.~\eqref{wit:tdoped-higher-sum} holds for $\alpha-1$.
Starting from $u_\alpha(0)=D_n-1$, we repeatedly apply Eq.~\eqref{wit:tdoped-comparison-recurrence} to obtain
\begin{equation*}
 u_\alpha(t)
 \le r_\alpha^tu_\alpha(0)+\frac{2^{\alpha-1}}{D_n}
 \sum_{s=0}^{t-1}r_\alpha^{t-1-s}u_{\alpha-1}(s).
\end{equation*}
Substituting Eq.~\eqref{wit:tdoped-higher-sum} for $u_{\alpha-1}(s)$ gives
\begin{equation*}
 \begin{aligned}
 u_\alpha(t)
 &\le D_nr_\alpha^t
 +2^{\alpha-1}2^{(\alpha-1)^2-1}\\
 &\quad\times\sum_{j=1}^{\alpha-1}
 D_n^{j-\alpha+1}
 \sum_{s=0}^{t-1}r_\alpha^{t-1-s}r_j^s.
 \end{aligned}
\end{equation*}
Since $r_j-r_\alpha=2^{-j}-2^{-\alpha}\ge2^{-\alpha}$ for $j<\alpha$, the inner sum satisfies
\begin{equation*}
 \sum_{s=0}^{t-1}r_\alpha^{t-1-s}r_j^s
 =\frac{r_j^t-r_\alpha^t}{r_j-r_\alpha}\le2^\alpha r_j^t.
\end{equation*}
Combining these inequalities and using
$2^{\alpha-1}2^{(\alpha-1)^2-1}2^\alpha=2^{\alpha^2-1}$, we obtain
\begin{equation*}
 \begin{aligned}
 u_\alpha(t)
 &\le D_nr_\alpha^t+
 2^{\alpha^2-1}
 \sum_{j=1}^{\alpha-1}D_n^{j-\alpha+1}r_j^t\\
 &\le2^{\alpha^2-1}
 \sum_{j=1}^{\alpha}D_n^{j-\alpha+1}r_j^t.
 \end{aligned}
\end{equation*}
This completes the induction.

We can further simplify this bound using the concavity of
$x\mapsto-\log_2(1/2+2^{-x})$.
Since the logarithm of $D_n^{j-\alpha+1}r_j^t$ is convex in $j$, its maximum occurs at one of the endpoints $j=1$ or $j=\alpha$.
The corresponding values are $D_n^{2-\alpha}$ and $D_nr_\alpha^t$.
Consequently, with $A_\alpha=\alpha\,2^{\alpha^2-1}$,
\begin{equation}
 \mathbb E M_\alpha^\star(\psi_t)
 \le A_\alpha\big[2^{-(\alpha-2)n}+2^nr_\alpha^t\big].
 \label{wit:tdoped-higher-bound}
\end{equation}

We now consider $t=\lceil cn\rceil$ for any $c>1$.
Since $a_\alpha=-\log_2r_\alpha$ increases to one as $\alpha\to\infty$, we can choose an integer $\alpha\ge3$ such that $ca_\alpha>1$.
Defining $\beta_\alpha(c)=\min\{\alpha-2,ca_\alpha-1\}=4(\alpha-1)\gamma_\alpha(c)>0$, Eq.~\eqref{wit:tdoped-higher-bound} gives
$\mathbb E M_\alpha^\star(\psi_t)\le2A_\alpha2^{-\beta_\alpha(c)n}$.
Applying Markov's inequality, we conclude that with probability at least $1-2^{-\beta_\alpha(c)n/2}$,
\begin{equation}
 M_\alpha^\star(\psi_t)\le2A_\alpha 2^{-\beta_\alpha(c)n/2}.
 \label{wit:tdoped-higher-event}
\end{equation}

On this event, Eq.~\eqref{wit:sre-rate-proof} gives
\begin{equation}
 R_\alpha(\psi_t)\ge
 \frac{\beta_\alpha(c)n/2-\log_2(2A_\alpha)}{2(\alpha-1)}
 =\gamma_\alpha(c)n-\frac{\log_2(2A_\alpha)}{2(\alpha-1)}.
 \label{wit:sre-scaling-proof}
\end{equation}
Indeed, Eq.~\eqref{wit:tdoped-higher-event} bounds $-\log_2M_\alpha^\star$ from below by $\beta_\alpha(c)n/2-\log_2(2A_\alpha)$, while $\beta_\alpha(c)\le\alpha-2$ and $2A_\alpha>1$ ensure that the right-hand side is below $n/2$ for every $n\ge1$.
Applying Proposition~\ref{wit:cor-sre-scaling}(ii) yields
\begin{equation}
 \begin{aligned}
 \Wbar(\psi_t)&\ge\gamma_\alpha(c)n-O(1),\\
 \chiCAMPS(\psi_t)&\ge(1-\epsilon^2)^2\,2^{\gamma_\alpha(c)n-O(1)}.
 \end{aligned}
 \label{wit:tdoped-width-obstruction-proof}
\end{equation}
These bounds hold simultaneously for all $0\le\epsilon<1$ with probability at least $1-2^{-\beta_\alpha(c)n/2}$, where the $O(1)$ constants depend only on $\alpha$.
This completes the proof of Proposition~\ref{app:prop-tdoped-formal}, and hence establishes Proposition~\ref{app:prop-tdoped}.

\section{Noisy stabilizer qLDPC memories}
\label{app:qldpc-proof}

This appendix supplies the proofs for the noisy qLDPC memories in Sec.~\ref{app:main}.
Appendix~\ref{app:qldpc-noise-proof} proves the upper bound on the CAMPS bond dimension in Eq.~\eqref{app:qldpc-noise-upper}, which holds with probability at least $1-n^{-a}$ under the stated noise and code distance conditions.
Appendix~\ref{app:distance-mps-proof} proves the ordinary MPS lower bound from code distance and check weight.

\subsection{CAMPS bond dimension under local coherent errors}
\label{app:qldpc-noise-proof}

We prove Proposition~\ref{app:prop-qldpc-catn-upper}.
Let $\mathcal E\subseteq\{1,\ldots,n\}$ denote the set of qubits on which local unitary errors $U_j$ are applied.
Each qubit is included in $\mathcal E$ independently with probability $p$.
For a fixed $\mathcal E$, we bound $\Wbar(\psi_{\mathcal E})$ in terms of the size of the largest connected component induced by $\mathcal E$ in the connectivity graph $\Gamma$ (defined below).
We then bound this component size with high probability under the independent error model.

\subsubsection{Product structure of the reduced state}

Let $\mathcal S$ be the stabilizer group of the $[[n,k,d]]$ code, and let $\widetilde{\mathcal S}$ be the full stabilizer group of $|\Omega_n\rangle$.
For any set $A$ of qubits, define
\begin{equation}
 \begin{aligned}
  \mathcal S_A&=\{g\in\mathcal S:\supp(g)\subseteq A\},\\
  \widetilde{\mathcal S}_A&=\{g\in\widetilde{\mathcal S}:\supp(g)\subseteq A\},
 \end{aligned}
 \label{app:qldpc-supported-subgroups}
\end{equation}
where $\supp(g)$ is the set of qubits on which $g$ acts nontrivially.
These sets are subgroups of $\mathcal S$ and $\widetilde{\mathcal S}$, respectively: they contain the identity, and multiplication and inversion preserve support within $A$.

Choose a set of stabilizer checks that generates $\mathcal S$, with each check of weight at most $w$ and each qubit participating in at most $w_{\mathrm{col}}$ checks.
Construct $\Gamma$ by connecting qubits on which the same code check acts; its maximum degree is at most $w_{\mathrm{col}}(w-1)$.
Let $\Gamma[\mathcal E]$ denote the subgraph induced by $\mathcal E$, containing the vertices in $\mathcal E$ and all edges of $\Gamma$ between them.
Let $\{\mathcal E_\ell\}_\ell$ be the connected components of $\Gamma[\mathcal E]$, and write
\begin{equation}
 s(\mathcal E)=\max_\ell |\mathcal E_\ell|,
 \qquad s(\varnothing)=0.
 \label{app:qldpc-cluster-size-proof}
\end{equation}

Assume $s(\mathcal E)<d$ and take $g\in\widetilde{\mathcal S}_{\mathcal E}$.
Up to an overall sign, write $g=\prod_\ell g_\ell$, with each $g_\ell$ a Hermitian Pauli operator supported on $\mathcal E_\ell$.
If a check acted nontrivially on qubits $i\in\mathcal E_\ell$ and $j\in\mathcal E_{\ell'}$ with $\ell\ne\ell'$, then $i$ and $j$ would be adjacent in $\Gamma[\mathcal E]$.
They would therefore belong to the same connected component, contradicting the assumption that $\mathcal E_\ell$ and $\mathcal E_{\ell'}$ are distinct.
Thus, for any check $h$, $\supp(h)\cap\mathcal E_\ell\ne\varnothing$ for at most one index $\ell$.
If $\supp(h)\cap\mathcal E_{\ell_0}\ne\varnothing$, then $h$ commutes with every $g_\ell$ for $\ell\ne\ell_0$ because their supports are disjoint.
Since $h$ also commutes with $g$, it must commute with the remaining factor $g_{\ell_0}$ as well.
If $\supp(h)\cap\mathcal E=\varnothing$, then $h$ commutes with all factors.
Therefore every $g_\ell$ commutes with every check.
Each $g_\ell$ has weight at most $|\mathcal E_\ell|<d$, so it cannot be a nontrivial logical Pauli and must belong to $\mathcal S$ up to a sign.
Choose signs $\eta_\ell\in\{\pm1\}$ so that the adjusted factors satisfy
\begin{equation}
 \widehat g_\ell=\eta_\ell g_\ell\in\mathcal S_{\mathcal E_\ell},
 \qquad \widehat g_\ell|\Omega_n\rangle=|\Omega_n\rangle.
 \label{app:qldpc-adjusted-factors}
\end{equation}
The product $\prod_\ell\widehat g_\ell$ therefore stabilizes $|\Omega_n\rangle$ and differs from $g$ only by an overall sign.
Since $g|\Omega_n\rangle=|\Omega_n\rangle$, this sign must be positive, giving
\begin{equation}
 g=\prod_\ell\widehat g_\ell
 \in\prod_\ell\mathcal S_{\mathcal E_\ell}.
\end{equation}
It follows that
\begin{equation}
 \widetilde{\mathcal S}_{\mathcal E}
 =\prod_\ell\mathcal S_{\mathcal E_\ell}.
 \label{app:qldpc-stabilizer-product-proof}
\end{equation}
For any $q\in\widetilde{\mathcal S}_{\mathcal E_\ell}$, Eq.~\eqref{app:qldpc-adjusted-factors} applied with $g_\ell=q$ gives $\eta_\ell q\in\mathcal S_{\mathcal E_\ell}$.
Because $q$ already stabilizes $|\Omega_n\rangle$, we must have $\eta_\ell=1$.
Together with $\mathcal S\subseteq\widetilde{\mathcal S}$, this yields
\begin{equation}
 \widetilde{\mathcal S}_{\mathcal E_\ell}=\mathcal S_{\mathcal E_\ell}.
 \label{app:qldpc-component-subgroups}
\end{equation}

Write $\rho_A^\Omega=\Tr_{A^c}(|\Omega_n\rangle\langle\Omega_n|)$, and let $g|_A$ denote the restriction of a Pauli operator $g$ to $A$.
The density operator of the pure stabilizer state has the expansion~\cite{fattal_stabilizer_entanglement_2004}
\begin{equation}
 |\Omega_n\rangle\langle\Omega_n|
 =2^{-n}\sum_{g\in\widetilde{\mathcal S}}g.
\end{equation}
Since $X$, $Y$, and $Z$ are traceless, tracing out $A^c$ removes all terms that act nontrivially there.
Each surviving term contributes a factor $2^{|A^c|}$, giving
\begin{equation}
 \rho_A^\Omega
 =2^{-|A|}\sum_{g\in\widetilde{\mathcal S}_A}g|_A.
 \label{app:qldpc-stabilizer-reduced-state}
\end{equation}
The subgroups in Eq.~\eqref{app:qldpc-stabilizer-product-proof} have disjoint supports and contain no $-I$, so each element of $\widetilde{\mathcal S}_{\mathcal E}$ has a unique product decomposition over the components.
Thus the sum over $g$ can be written as a sum over all independent choices $h_\ell\in\mathcal S_{\mathcal E_\ell}$.
Using Eq.~\eqref{app:qldpc-component-subgroups} and $|\mathcal E|=\sum_\ell|\mathcal E_\ell|$, we obtain
\begin{equation}
 \begin{aligned}
  \rho_{\mathcal E}^\Omega
  &=2^{-|\mathcal E|}\sum_{g\in\widetilde{\mathcal S}_{\mathcal E}}g|_{\mathcal E}\\
  &=2^{-|\mathcal E|}
    \sum_{\substack{h_\ell\in\mathcal S_{\mathcal E_\ell}\\\text{for all }\ell}}
    \bigotimes_\ell h_\ell|_{\mathcal E_\ell}\\
  &=\bigotimes_\ell\left(
      2^{-|\mathcal E_\ell|}
      \sum_{h_\ell\in\mathcal S_{\mathcal E_\ell}}h_\ell|_{\mathcal E_\ell}
     \right)\\
  &=\bigotimes_\ell\rho_{\mathcal E_\ell}^\Omega.
 \end{aligned}
 \label{app:qldpc-reduced-product-proof}
\end{equation}
Here $\rho_{\mathcal E_\ell}^\Omega=2^{-|\mathcal E_\ell|}\sum_{h_\ell\in\mathcal S_{\mathcal E_\ell}}h_\ell|_{\mathcal E_\ell}$ is the reduced density operator of $|\Omega_n\rangle$ on the connected component $\mathcal E_\ell$.

\subsubsection{A CAMPS representation}

Assume $s(\mathcal E)<d$, so that Eq.~\eqref{app:qldpc-reduced-product-proof} applies.
We first put each component's reduced state $\rho_{\mathcal E_\ell}^\Omega$ into a standard stabilizer form.
Choose independent generators $g_{\ell,1},\ldots,g_{\ell,q_\ell}$ of $\mathcal S_{\mathcal E_\ell}$, regarded as operators on $\mathcal E_\ell$.
These are commuting Hermitian Pauli operators, and the group they generate has $2^{q_\ell}$ elements and does not contain $-I$.
Each $(I+g_{\ell,j})/2$ projects onto the $+1$ eigenspace of $g_{\ell,j}$.
Their product is therefore the orthogonal projector onto the common $+1$ eigenspace:
\begin{equation}
 \begin{aligned}
 \Pi_\ell
 &=\prod_{j=1}^{q_\ell}\frac{I+g_{\ell,j}}{2}\\
 &=2^{-q_\ell}\sum_{g\in\mathcal S_{\mathcal E_\ell}}g|_{\mathcal E_\ell}.
 \end{aligned}
 \label{app:qldpc-component-projector}
\end{equation}
The second equality follows by expanding the product; independence of the generators ensures that every group element occurs exactly once.
Comparing with the component marginal in Eq.~\eqref{app:qldpc-reduced-product-proof} gives $\rho_{\mathcal E_\ell}^\Omega=2^{q_\ell-|\mathcal E_\ell|}\Pi_\ell$.
Only the identity term in the sum has nonzero trace, so
\begin{equation}
 \begin{aligned}
 \rank\rho_{\mathcal E_\ell}^\Omega
 &=\rank\Pi_\ell=\Tr\Pi_\ell\\
 &=2^{|\mathcal E_\ell|-q_\ell}.
 \end{aligned}
 \label{app:qldpc-component-rank}
\end{equation}
Thus $\rho_{\mathcal E_\ell}^\Omega=\Pi_\ell/\Tr\Pi_\ell$ is the normalized projector onto this stabilizer subspace, and $r_\ell=\log_2\rank\rho_{\mathcal E_\ell}^\Omega=|\mathcal E_\ell|-q_\ell$ is an integer.
Since $\rho_{\mathcal E_\ell}^\Omega$ has trace one and acts on a space of dimension $2^{|\mathcal E_\ell|}$, its rank lies between $1$ and $2^{|\mathcal E_\ell|}$.
Taking logarithms gives $0\le r_\ell\le|\mathcal E_\ell|$.

For each connected component $\mathcal E_\ell$, there is a Clifford unitary $V_\ell$ supported on $\mathcal E_\ell$ that maps the independent generators $g_{\ell,j}$ to the single-qubit operators $Z_j$ on $q_\ell=|\mathcal E_\ell|-r_\ell$ distinct qubits~\cite{aaronson_stabilizer_simulation_2004}.
It therefore transforms the reduced state into
\begin{equation}
 V_\ell\rho_{\mathcal E_\ell}^\Omega V_\ell^\dagger
 =|0\rangle\langle0|^{\otimes(|\mathcal E_\ell|-r_\ell)}
   \otimes\frac{I_{2^{r_\ell}}}{2^{r_\ell}}.
 \label{app:qldpc-local-normal-form-proof}
\end{equation}
For each $\ell$, let $R_\ell\subseteq\mathcal E_\ell$ denote the last $r_\ell$ qubits in the ordering used in Eq.~\eqref{app:qldpc-local-normal-form-proof}.
Set $V_{\mathcal E}=\bigotimes_\ell V_\ell$, $R=\bigcup_\ell R_\ell$, and $r=|R|=\sum_\ell r_\ell$.
The product structure in Eq.~\eqref{app:qldpc-reduced-product-proof} ensures that, after applying $V_{\mathcal E}$, the reduced states on $R$ and $\mathcal E\setminus R$ are $I_{2^r}/2^r$ and $|0\rangle\langle0|^{\otimes(|\mathcal E|-r)}$, respectively.
The transformed state $(V_{\mathcal E}\otimes I_{\mathcal E^c})|\Omega_n\rangle$ is pure because $V_{\mathcal E}$ is unitary.
For a pure bipartite state, the squared Schmidt coefficients are the nonzero eigenvalues of either reduced density operator.
Here the reduced state on $\mathcal E\setminus R$ has a single nonzero eigenvalue, equal to one, with eigenvector $|0\rangle^{\otimes(|\mathcal E|-r)}$.
The Schmidt decomposition across $(\mathcal E\setminus R)|(R\cup\mathcal E^c)$ therefore contains only one term.
Absorbing the phase of its first factor into the second gives
\begin{equation}
 (V_{\mathcal E}\otimes I_{\mathcal E^c})|\Omega_n\rangle=|0\rangle_{\mathcal E\setminus R}^{\otimes(|\mathcal E|-r)}\otimes|\eta\rangle_{R\cup\mathcal E^c},
 \label{app:qldpc-global-factorization}
\end{equation}
where $|\eta\rangle$ is a normalized pure state on $R\cup\mathcal E^c$.

The state $|\eta\rangle$ is a stabilizer state because it is a pure reduced state of a stabilizer state.
We label each Pauli operator on $R$ by $(x,z)\in\mathbb F_2^{2r}$, assigning $(x_j,z_j)=(0,0),(1,0),(1,1),(0,1)$ to $I,X,Y,Z$, respectively, and ignoring overall phases.
Two operators with labels $(x,z)$ and $(x',z')$ commute exactly when $x\cdot z'+z\cdot x'=0$ modulo two.
Let $L_R$ be the set of labels of all stabilizers of $|\eta\rangle$ restricted to $R$.
It is a linear subspace of $\mathbb F_2^{2r}$ because stabilizers are closed under multiplication, which adds their labels modulo two.

We now show that the restrictions to $R$ of the stabilizers of $|\eta\rangle$ generate all Pauli operators on $R$ up to phase.
Equivalently, their binary labels span $\mathbb F_2^{2r}$, that is, $L_R=\mathbb F_2^{2r}$.
Suppose, for contradiction, that $\dim L_R<2r$.
Let $\{(x^{(a)},z^{(a)})\}_{a=1}^{\dim L_R}$ be a basis of $L_R$.
The homogeneous linear system over $\mathbb F_2$,
\begin{equation}
 x\cdot z^{(a)}+z\cdot x^{(a)}=0,
 \qquad a=1,\ldots,\dim L_R,
 \label{app:qldpc-commutation-system}
\end{equation}
has $2r$ unknowns and $\dim L_R<2r$ equations.
By linear algebra, it admits a nonzero solution $(x,z)$ corresponding to a nonidentity Hermitian Pauli operator $P_R$.
Then $P_R\otimes I_{\mathcal E^c}$ commutes with every stabilizer of $|\eta\rangle$ and preserves their one-dimensional common $+1$ eigenspace.
Thus $|\eta\rangle$ is an eigenstate of $P_R\otimes I_{\mathcal E^c}$ with eigenvalue $\pm1$.
However, the reduced state $\rho_R^\eta=\Tr_{\mathcal E^c}(|\eta\rangle\langle\eta|)$ is $I_{2^r}/2^r$, so
\begin{equation}
 \begin{aligned}
 \langle\eta|P_R\otimes I_{\mathcal E^c}|\eta\rangle
 &=\Tr_R(P_R\rho_R^\eta)\\
 &=\Tr_R\!\left(P_R\frac{I_{2^r}}{2^r}\right)\\
 &=2^{-r}\Tr_R P_R=0,
 \end{aligned}
 \label{app:qldpc-pauli-restriction-contradiction}
\end{equation}
since $P_R$ is traceless.
This contradiction proves $L_R=\mathbb F_2^{2r}$.

In particular, for each $i\in R$, the stabilizer group of $|\eta\rangle$ contains operators $X_i\otimes A_i$ and $Z_i\otimes B_i$, where $A_i,B_i$ are Hermitian Pauli operators on $\mathcal E^c$, with any required signs included.
Commutativity of the global stabilizers implies that $A_i$ and $B_i$ anticommute, while operators from different pairs commute.
A Clifford on $\mathcal E^c$ maps these pairs to the standard $X,Z$ operators on $r$ distinct qubits~\cite{fattal_stabilizer_entanglement_2004}.
Let $R'\subseteq\mathcal E^c$ denote these $r$ qubits, each paired with a distinct qubit in $R$.
The resulting $XX$ and $ZZ$ stabilizers fix each matched pair to $|\Phi^+\rangle=(|00\rangle+|11\rangle)/\sqrt2$.
The transformed state on $R\cup\mathcal E^c$ is therefore a tensor product of these Bell pairs and a pure stabilizer state on $\mathcal E^c\setminus R'$.
A further Clifford supported on $\mathcal E^c\setminus R'$ maps this remaining state to $|0\rangle^{\otimes(|\mathcal E^c|-r)}$.
Denote the combined Clifford on $\mathcal E^c$ by $W$.
With $Q=V_{\mathcal E}\otimes W$, this gives
\begin{equation}
 Q|\Omega_n\rangle
 =\bigotimes_\ell
 \left[
 |0\rangle^{\otimes(|\mathcal E_\ell|-r_\ell)}
 \otimes|\Phi^+\rangle^{\otimes r_\ell}
 \right]\otimes|0\rangle_{\rm rest}.
 \label{app:qldpc-bell-form-proof}
\end{equation}
The tensor factor indexed by $\ell$ contains the qubits of $\mathcal E_\ell$ and their $r_\ell$ distinct Bell partners in $R'$; the last factor is the all-zero state on $\mathcal E^c\setminus R'$.

We now apply the same Clifford to the noisy state.
Write $U_{\mathcal E_\ell}=\bigotimes_{j\in\mathcal E_\ell}U_j$.
Because $V_{\mathcal E}$ acts separately on the components and $U_{\mathcal E}$ is the identity on $\mathcal E^c$,
\begin{equation}
 QU_{\mathcal E}Q^\dagger
 =\left[\bigotimes_\ell
 V_\ell U_{\mathcal E_\ell}V_\ell^\dagger\right]\otimes I_{\mathcal E^c}.
 \label{app:qldpc-error-conjugation-proof}
\end{equation}
Each factor on the right acts only on the qubits of the corresponding tensor factor in Eq.~\eqref{app:qldpc-bell-form-proof}, so the product decomposition is preserved.
Explicitly, the transformed noisy state is
\begin{equation}
 \begin{aligned}
 Q|\psi_{\mathcal E}\rangle
 &=(QU_{\mathcal E}Q^\dagger)Q|\Omega_n\rangle\\
 &=\bigotimes_\ell\Bigl[
   \bigl(V_\ell U_{\mathcal E_\ell}V_\ell^\dagger
   \otimes I_{2^{r_\ell}}\bigr)\\
 &\qquad\times\bigl(
   |0\rangle^{\otimes(|\mathcal E_\ell|-r_\ell)}
   \otimes|\Phi^+\rangle^{\otimes r_\ell}
   \bigr)\Bigr]\\
 &\qquad\otimes|0\rangle_{\rm rest},
 \end{aligned}
 \label{app:qldpc-transformed-noisy-state-proof}
\end{equation}
where $I_{2^{r_\ell}}$ acts on the $r_\ell$ Bell partners of $\mathcal E_\ell$ in $R'$.
We reorder the qubits so that each component $\mathcal E_\ell$ and its Bell partners occupy consecutive sites in the MPS.
Let $\Pi_{\mathcal E}$ denote this permutation.
Since permutations are Clifford, $C_{\mathcal E}=\Pi_{\mathcal E}Q$ is a global Clifford satisfying
\begin{equation}
 \begin{aligned}
 C_{\mathcal E}|\psi_{\mathcal E}\rangle
 &=\bigotimes_\ell|\phi_\ell\rangle
   \otimes|0\rangle_{\rm rest},\\
 n_\ell&=|\mathcal E_\ell|+r_\ell
 \le2|\mathcal E_\ell|\le2s(\mathcal E).
 \end{aligned}
 \label{app:qldpc-block-factorization-proof}
\end{equation}
Each $|\phi_\ell\rangle$ is a state on $n_\ell$ qubits, consisting of the qubits in $\mathcal E_\ell$ and their Bell partners.
These qubits occupy consecutive sites after the permutation $\Pi_{\mathcal E}$.

A cut between blocks has Schmidt rank one, while a cut within the $\ell$-th block has Schmidt rank at most $2^{\lfloor n_\ell/2\rfloor}\le2^{s(\mathcal E)}$.
Setting $D=2^{s(\mathcal E)}$, we combine these rank bounds with $0\le P_\chi^2\le1$ to obtain
\begin{equation}
 P_\chi(\psi_{\mathcal E})^2\le\mathbf1_{\{\chi<D\}}.
 \label{app:qldpc-profile-proof}
\end{equation}
Summing with weights $w_\chi$ yields
\begin{equation}
 \begin{aligned}
 \Wbar(\psi_{\mathcal E})
 &\le\sum_{\chi=1}^{D-1}
       \log_2\frac{\chi+1}{\chi}\\
 &=\log_2D=s(\mathcal E).
 \end{aligned}
 \label{app:qldpc-ilbd-proof}
\end{equation}
Applying Theorem~\ref{fnd:thm:fixed-error} to this width bound gives
\begin{equation}
 \log_2\chiCAMPS(\psi_{\mathcal E})
 \le\frac{\Wbar(\psi_{\mathcal E})}{\epsilon^2}
 \le\frac{s(\mathcal E)}{\epsilon^2},
 \qquad 0<\epsilon<1.
 \label{app:qldpc-fixed-error-proof}
\end{equation}
When $\mathcal E=\varnothing$, the state is a stabilizer state, and these bounds hold with $s(\mathcal E)=0$ and $D=1$.

\subsubsection{High-probability upper bounds}

We now use the independent error model to bound $s(\mathcal E)$.
Recall that each qubit $j$ is included in $\mathcal E$ independently with probability $p$.
An arbitrary single-qubit unitary $U_j$ is applied when $j\in\mathcal E$, and the identity is applied otherwise.
Fix a vertex $v$ of $\Gamma$.
Let $N_t(v)$ denote the number of vertex subsets $A$ of $\Gamma$ such that $|A|=t$, $v\in A$, and the induced subgraph $\Gamma[A]$ is connected.
Since the maximum degree is at most $\Delta$,
\begin{equation}
 N_t(v)
 \le\frac{t^{t-2}\Delta^{t-1}}{(t-1)!}
 \le(e\Delta)^{t-1},
 \qquad t\ge2.
 \label{app:qldpc-cluster-count-proof}
\end{equation}
To prove the first inequality, consider all trees with vertex set $\{1,\ldots,t\}$.
By Cayley's formula~\cite{cayley_theorem_trees_1889}, there are $t^{t-2}$ such trees.
Choose vertex $1$ as the root of each tree and fix its image in $\Gamma$ to be $v$.
Then map the remaining vertices one at a time, always mapping a parent before its children.
If a parent vertex is mapped to $u$ in $\Gamma$, each of its children must be mapped to a neighbor of $u$ that has not already been used.
The root is already fixed at $v$, leaving $t-1$ vertices to map.
At each step, there are at most $\Delta$ choices.
Thus, each labeled tree can be mapped into $\Gamma$ in at most $\Delta^{t-1}$ ways.
On the other hand, for each set $A$ counted by $N_t(v)$, the induced subgraph $\Gamma[A]$ is connected and therefore has a spanning tree $T_A$.
This is a connected, acyclic subgraph with vertex set $A$.
Fix such a tree and assign label $1$ to $v$.
The remaining labels $2,\ldots,t$ can be assigned to the other vertices in $(t-1)!$ ways.
Each labeling gives a distinct mapping from a labeled tree to $T_A$, included in the count above.
Thus, each set $A$ is counted at least $(t-1)!$ times, so
$N_t(v)(t-1)!\le t^{t-2}\Delta^{t-1}$.
This proves the first inequality.

For the second inequality, monotonicity of $\ln x$ gives
\begin{equation}
 \begin{aligned}
 \ln(t!)&=\sum_{j=2}^t\ln j\\
 &\ge\int_1^t\ln x\,dx=t\ln t-t+1.
 \end{aligned}
 \label{app:qldpc-factorial-estimate}
\end{equation}
Consequently,
\begin{equation}
 \frac{t^{t-2}}{(t-1)!}
 =\frac{t^{t-1}}{t!}
 \le\frac{e^{t-1}}{t}
 \le e^{t-1},
\end{equation}
and multiplying by $\Delta^{t-1}$ gives the second inequality in Eq.~\eqref{app:qldpc-cluster-count-proof}.
The bound $N_t(v)\le(e\Delta)^{t-1}$ also holds for $t=1$, since the only set counted by $N_1(v)$ is $\{v\}$.

If $s(\mathcal E)\ge t$, some connected component of $\Gamma[\mathcal E]$ has at least $t$ vertices.
Starting from one vertex in this component, repeatedly add a vertex adjacent to the current set until it contains exactly $t$ vertices.
This gives a set $A\subseteq\mathcal E$ with $|A|=t$ and $\Gamma[A]$ connected.
Each fixed connected set of $t$ vertices in $\Gamma$ is contained in $\mathcal E$ with probability $p^t$, so a union bound gives
\begin{equation}
 \Pr[s(\mathcal E)\ge t]
 \le\sum_{v=1}^nN_t(v)p^t
 \le np(e\Delta p)^{t-1}.
 \label{app:qldpc-cluster-tail-proof}
\end{equation}
Now for $0<p<(e\Delta)^{-1}$ and any constant $c>1/\log_2[1/(e\Delta p)]$, set $t=\lfloor c\log_2 n\rfloor+1\ge1$ and $a=c\log_2[1/(e\Delta p)]-1>0$.
Since $t-1=\lfloor c\log_2 n\rfloor>c\log_2 n-1$ and $0<e\Delta p<1$, Eq.~\eqref{app:qldpc-cluster-tail-proof} and $(e\Delta p)^{c\log_2 n}=n^{-c\log_2[1/(e\Delta p)]}$ give
\begin{equation}
 \begin{aligned}
 \Pr[s(\mathcal E)\ge t]
 &\le np(e\Delta p)^{t-1}\\
 &<np(e\Delta p)^{c\log_2 n-1}\\
 &=\frac{1}{e\Delta}\,n^{-a}<n^{-a},
 \end{aligned}
 \label{app:qldpc-log-cluster-proof}
\end{equation}
using $\Delta\ge1$.
On the complementary event $s(\mathcal E)<t$, which holds with probability at least $1-n^{-a}$, integrality of $s(\mathcal E)$ yields $s(\mathcal E)\le t-1=\lfloor c\log_2 n\rfloor\le c\log_2 n$.
Moreover, since $d$ is an integer satisfying $d>c\log_2 n$, we have $d\ge\lfloor c\log_2 n\rfloor+1=t$, and hence $s(\mathcal E)<d$.
The deterministic bounds in Eqs.~\eqref{app:qldpc-ilbd-proof} and~\eqref{app:qldpc-fixed-error-proof} therefore apply on this event, giving, simultaneously for all $0<\epsilon<1$,
\begin{equation}
 \begin{aligned}
 \Wbar(\psi_{\mathcal E})&\le c\log_2 n,\\
 \chiCAMPS(\psi_{\mathcal E})&\le n^{c/\epsilon^2}.
 \end{aligned}
 \label{app:qldpc-noise-upper-proof}
\end{equation}
The probability is over $\mathcal E$, and the bounds hold for every choice of the local unitaries $U_j$.
This completes the proof of Proposition~\ref{app:prop-qldpc-catn-upper}.

For any $0<p<(e\Delta)^{-1}$, if $d/\log n\to\infty$ then the condition $d>c\log_2 n$ holds for all sufficiently large $n$ for every constant $c>1/\log_2[1/(e\Delta p)]$, making $a$ arbitrarily large.
It also holds whenever $d>C\log_2 n$ for a fixed constant $C>0$, provided $p<(e\Delta)^{-1}2^{-1/C}$.
At $p>0$, binomial concentration gives $|\mathcal E|=\Theta(n)$ with probability tending to one, so components of size $O(\log n)$ are compatible with a linear number of affected qubits.

\subsection{A lower bound on MPS bond dimension}
\label{app:distance-mps-proof}

We state and prove the MPS bond-dimension lower bound used in Sec.~\ref{app:main}.
\begin{proposition}[MPS lower bound]
\label{app:prop-distance-mps-lower}
Let $|\Omega_n\rangle$ be any pure state in an $[[n,k,d]]$ stabilizer code with $k\ge1$, $d\ge2$, and stabilizer checks of weight at most $w\ge2$, and let $|\psi\rangle=U|\Omega_n\rangle$, where $U=\bigotimes_{j=1}^n U_j$ is an arbitrary product of single-qubit unitaries.
Then for every $0\le\epsilon<1$,
\begin{equation}
 \chi_{\epsilon}^{\rm MPS}(\psi)
 \ge\left\lceil(1-\epsilon^2)
 2^{(d-1)/[2(w-1)]}\right\rceil,
 \label{app:distance-mps-lower-formal}
\end{equation}
where $\chi_\epsilon^{\rm MPS}$ is the minimum MPS bond dimension over all qubit orderings with approximation error at most $\epsilon$.
\end{proposition}

To prove Proposition~\ref{app:prop-distance-mps-lower}, let $\mathcal S$ be the stabilizer group of the code, of rank $n-k$, and let $\mathcal S_X$ denote its subgroup supported entirely on a set $X$ of qubits, as defined in Eq.~\eqref{app:qldpc-supported-subgroups}.
Let $q_X$ denote the number of independent generators of $\mathcal S_X$, so that $|\mathcal S_X|=2^{q_X}$.

Fix an arbitrary ordering $j_1,\ldots,j_n$ of the qubits.
A set is correctable as an erasure if and only if it supports no nontrivial logical Pauli.
Let $m$ be the smallest index such that $\{j_1,\ldots,j_m\}$ is not correctable as an erasure; such an index exists because $k\ge1$.
Set $A=\{j_1,\ldots,j_{m-1}\}$, $v=j_m$, and $B=A^c$.
By minimality of $m$, $A$ is correctable, whereas $A\cup\{v\}$ is not.
Thus there is a nontrivial logical Pauli $Q$ supported on $A\cup\{v\}$, with $v\in B$.
The assumption $d\ge2$ ensures that $A$ is nonempty.
The bipartition $A|B$ corresponds to the MPS bond between sites $m-1$ and $m$ in the chosen ordering.

\subsubsection{Schmidt spectrum and stabilizer generators}

Every Pauli supported on $A$ either anticommutes with a code stabilizer, and hence has zero expectation in every code state, or commutes with all of $\mathcal S$.
In the latter case, correctability implies that it belongs to $\mathcal S_A$ up to phase.
As in the derivation of Eq.~\eqref{app:qldpc-stabilizer-reduced-state}, the Pauli expansion gives the reduced density operator on $A$:
\begin{equation}
 \rho_A=\Tr_B|\Omega_n\rangle\langle\Omega_n|
 =2^{-|A|}\sum_{g\in\mathcal S_A}g|_A.
 \label{app:distance-correctable-marginal}
\end{equation}
This is a normalized projector, with
\begin{equation}
 R=\rank\rho_A=2^s,\qquad s=|A|-q_A.
 \label{app:distance-flat-rank}
\end{equation}
The nonzero eigenvalues of $\rho_A$ are all equal to $2^{-s}$.

Let $\pi_A$ denote the restriction of a Pauli operator to the qubits in $A$, with overall phases ignored.
Restriction preserves multiplication up to an overall phase.
Therefore, $\pi_A\mathcal S$ is a subgroup of the Pauli group on $A$ modulo phases.
Suppose that a Pauli operator $P_A$ on $A$ commutes with every operator in $\pi_A\mathcal S$.
Then $P_A\otimes I_B$ commutes with every element of $\mathcal S$, because the identity on $B$ does not affect commutation.
If $P_A\otimes I_B$ were not a stabilizer up to phase, it would be a nontrivial logical Pauli supported on $A$.
Correctability of $A$ excludes this possibility, so $P_A\otimes I_B$ must belong to $\mathcal S_A$ up to phase.
Conversely, every $h\in\mathcal S_A$ commutes with all elements of $\mathcal S$ and acts trivially on $B$.
Its restriction $h|_A$ therefore commutes with every operator in $\pi_A\mathcal S$.
Thus, up to an overall phase, a Pauli operator $P_A$ on $A$ commutes with every operator in $\pi_A\mathcal S$ if and only if $P_A\in\pi_A(\mathcal S_A)$.

We now determine the number of independent generators of $\pi_A\mathcal S$.
In the binary Pauli representation introduced above, $\pi_A\mathcal S$ corresponds to a linear subspace of $\mathbb F_2^{2|A|}$ whose dimension equals this number.
All dimensions below are taken over $\mathbb F_2$.
For labels $(x,z)$ and $(x',z')$, the symplectic form is $x\cdot z'+z\cdot x'$ modulo two; it vanishes exactly when the corresponding Pauli operators commute.
The symplectic orthogonal complement $L^{\perp_{\mathrm{sp}}}$ of a subspace $L$ consists of the labels whose symplectic product with every vector in $L$ is zero.
Thus the commutation argument above proves
\begin{equation}
 (\pi_A\mathcal S)^{\perp_{\mathrm{sp}}}
 =\pi_A(\mathcal S_A),
 \label{app:distance-restriction-complement}
\end{equation}
where both sides denote sets of binary Pauli labels on $A$.
Restriction to $A$ preserves the independent generators of $\mathcal S_A$, since these operators act as the identity on $B$.
Hence $\dim\pi_A(\mathcal S_A)=q_A$.
The symplectic form is nondegenerate, so every subspace $L\subseteq\mathbb F_2^{2|A|}$ satisfies $\dim L+\dim L^{\perp_{\mathrm{sp}}}=2|A|$.
Applying this identity to Eq.~\eqref{app:distance-restriction-complement} gives
\begin{equation}
 \dim\pi_A\mathcal S=2|A|-q_A.
 \label{app:distance-restriction-dimension}
\end{equation}

For $g\in\mathcal S$, restricting to $A$ gives the identity up to phase exactly when $g$ is supported entirely on $B$, that is, when $g\in\mathcal S_B$.
In the binary representation, these are precisely the stabilizer labels mapped to zero by $\pi_A$.
By definition, they form the kernel of $\pi_A$ on $\mathcal S$, so this kernel has dimension $q_B$.
Since $\mathcal S$ has $n-k$ independent generators, its binary label space has dimension $n-k$.
The image of this space under $\pi_A$ is $\pi_A\mathcal S$.
For a linear map, the dimension of the domain equals the sum of the dimensions of its image and kernel.
Combining this identity with Eq.~\eqref{app:distance-restriction-dimension} gives
\begin{equation}
 n-k=\dim\pi_A\mathcal S+q_B
 =2|A|-q_A+q_B.
 \label{app:distance-restriction-rank-nullity}
\end{equation}
Since $\mathcal S_A$ and $\mathcal S_B$ have disjoint supports, the subgroup $\mathcal S_A\mathcal S_B$ has $q_A+q_B$ independent generators.
Choose independent generators of $\mathcal S_A$ and $\mathcal S_B$.
Let $t$ be the number of additional independent generators needed to generate $\mathcal S$.
Then
\begin{equation}
 t=(n-k)-q_A-q_B=2(|A|-q_A)=2s.
 \label{app:distance-crossing-rank}
\end{equation}

\subsubsection{Schmidt rank lower bound from code distance}

Fix a generating set $\mathcal G$ of $\mathcal S$ consisting of stabilizer checks of weight at most $w$.
Choose $g_1,\ldots,g_t\in\mathcal G$ so that, together with the chosen generators of $\mathcal S_A$ and $\mathcal S_B$, they form an independent generating set of $\mathcal S$.
To justify this choice, let $H_i=\langle\mathcal S_A,\mathcal S_B,g_1,\ldots,g_i\rangle$ denote the subgroup generated after $i$ additions, with $H_0=\mathcal S_A\mathcal S_B$.
Since $\mathcal G$ generates $\mathcal S$, there exists $g_{i+1}\in\mathcal G\setminus H_i$ whenever $H_i\ne\mathcal S$.
Adding $g_{i+1}$ increases the number of independent generators by one, so exactly $t=(n-k)-q_A-q_B$ additions are needed.
Each $g_i$ crosses the cut and has weight at most $w$, hence acts on at most $w-1$ qubits in $B$.

Recall that $Q$ is a nontrivial logical Pauli supported on $A\cup\{v\}$.
Since $A$ is correctable, the cleaning lemma~\cite{bravyi_terhal_cleaning_2009} guarantees a stabilizer $h\in\mathcal S$ such that $Qh$ acts trivially on $A$ and is therefore supported on $B$.
Using the generating set constructed above, write $h=h_Ah_B\prod_{i=1}^{t}g_i^{b_i}$, where $h_A\in\mathcal S_A$, $h_B\in\mathcal S_B$, and $b_i\in\{0,1\}$.
To obtain an equivalent logical operator whose weight can be bounded using the checks $\{g_1,\ldots,g_t\}$, we remove the factor $h_B$ by defining
\begin{equation}
 Q'=Qhh_B^{-1}=Qh_A\prod_{i=1}^{t}g_i^{b_i}.
 \label{app:distance-cleaning-expansion}
\end{equation}
Both $Qh$ and $h_B^{-1}$ are supported on $B$, so $Q'$ is also supported on $B$.
Moreover, $hh_B^{-1}\in\mathcal S$, so $Q'$ has the same action on the code space as $Q$ and remains a nontrivial logical Pauli.
On $B$, the factor $h_A$ acts as the identity, and $Q$ acts nontrivially only at $v$.
Consequently,
\begin{equation}
 \supp(Q')\subseteq\{v\}\cup
 \bigcup_{i:\,b_i=1}\bigl(\supp(g_i)\cap B\bigr).
 \label{app:distance-cleaned-support}
\end{equation}
By definition of the code distance, $\operatorname{wt}(Q')\ge d$.
Using $|\supp(g_i)\cap B|\le w-1$ and $t=2s$ from Eq.~\eqref{app:distance-crossing-rank}, we obtain
\begin{equation}
 \begin{aligned}
 d&\le\operatorname{wt}(Q')\\
  &\le1+\sum_{i:\,b_i=1}|\supp(g_i)\cap B|\\
  &\le1+(w-1)t=1+2(w-1)s.
 \end{aligned}
 \label{app:distance-entropy-lower}
\end{equation}
It follows that
\begin{equation}
 s\ge\frac{d-1}{2(w-1)}.
 \label{app:distance-s-lower}
\end{equation}

\subsubsection{MPS bond dimension lower bound}

The product unitary $U=U_A\otimes U_B$ preserves the Schmidt spectrum across $A|B$.
Thus, by Eq.~\eqref{app:distance-flat-rank}, the reduced state $\rho_A^\psi=\Tr_B|\psi\rangle\langle\psi|$ has $2^s$ nonzero eigenvalues, each equal to $2^{-s}$.
All remaining eigenvalues are zero, so $\rho_A^\psi\le2^{-s}I_A$, with equality if and only if $s=|A|$.
On the other hand, every normalized bond-$\chi$ MPS $|v_\chi\rangle$ in the chosen ordering has Schmidt rank at most $\chi$ at this cut.
Let $\Pi_A$ be the orthogonal projector onto the support of the reduced state of $|v_\chi\rangle$ on $A$.
Then $\rank\Pi_A\le\chi$ and $(\Pi_A\otimes I_B)|v_\chi\rangle=|v_\chi\rangle$.
The Cauchy--Schwarz inequality, together with $\|v_\chi\|=1$ and $\rho_A^\psi\le2^{-s}I_A$, gives
\begin{equation}
 \begin{aligned}
 |\langle\psi|v_\chi\rangle|^2
 &\le\|(\Pi_A\otimes I_B)|\psi\rangle\|^2\,\|v_\chi\|^2\\
 &=\Tr(\Pi_A\rho_A^\psi)\\
 &\le2^{-s}\rank\Pi_A\le\chi\,2^{-s}.
 \end{aligned}
 \label{app:distance-mps-projection}
\end{equation}
Combining this estimate with the normalization bound $|\langle\psi|v_\chi\rangle|^2\le1$ and Eq.~\eqref{app:distance-s-lower} yields
\begin{equation}
 \begin{aligned}
 |\langle\psi|v_\chi\rangle|^2
 &\le\min\{1,\chi\,2^{-s}\}\\
 &\le\min\{1,\chi\,2^{-(d-1)/[2(w-1)]}\}.
 \end{aligned}
 \label{app:distance-mps-overlap}
\end{equation}
Approximation error at most $\epsilon$ requires squared overlap at least $1-\epsilon^2$.
Since the ordering was arbitrary, optimizing over all qubit orderings gives
\begin{equation}
 \chi_\epsilon^{\rm MPS}(\psi)
 \ge\left\lceil(1-\epsilon^2)
 2^{(d-1)/[2(w-1)]}\right\rceil,
 \qquad 0\le\epsilon<1.
 \label{app:distance-mps-lower-proof}
\end{equation}
This completes the proof of Proposition~\ref{app:prop-distance-mps-lower}; taking $U=U_{\mathcal E}$ yields Eq.~\eqref{app:distance-mps-lower} in Sec.~\ref{app:main}.

\section{Critical transverse Wen-plaquette ground state}
\label{app:wen-proof}

We state and prove a quantitative version of Proposition~\ref{app:thm-wen} (Proposition~\ref{app:thm-wen-formal}) for the critical ground state on an open square with $n=L^2$ sites.
To bound $\Wbar$, we construct a Clifford unitary that maps the ground state to a product of Ising-chain ground states.
R\'enyi entropy bounds for these chains control the discarded Schmidt weights, which we sum with the weights defining $\Wbar$.
We then apply Theorem~\ref{fnd:thm:fixed-error} to obtain the CAMPS bond dimension bound.

For the MPS lower bound, we construct local Bell tests with disjoint supports across an arbitrary balanced cut.
Combining these tests with exact finite-chain correlation bounds gives an exponential lower bound for every site ordering.
On the other hand, an exact MPS representation in diagonal-chain order shows that the lower bound is tight up to constants in the exponent.

\begin{proposition}[Ground state separation]
\label{app:thm-wen-formal}
There are constants $K_0,c>0$, independent of $L$ and $\epsilon$, such that, for every $L\ge2$,
\begin{equation}
 \Wbar(\Omega_L)\le\beta_W\log_2n+K_0,
 \label{app:wen-ilbd-bounds}
\end{equation}
where $\beta_W=1/24+1/\sqrt{12}$.
For any $0<\epsilon<1$ and sufficiently large $L$,
\begin{equation}
 \begin{aligned}
 \chiCAMPS(\Omega_L)&\le
       2^{K_0/\epsilon^2}n^{\beta_W/\epsilon^2},\\
 \frac{1-\epsilon}{2}\,2^{c\sqrt n}\le
 \chi_\epsilon^{\rm MPS}(\Omega_L)&\le 2^{\sqrt n-1}.
 \end{aligned}
 \label{app:wen-width-bounds-formal}
\end{equation}
\end{proposition}

\subsection{Efficient CAMPS approximation}
\label{app:wen-catn-profile}

\subsubsection{Clifford construction}

Recall that the Wen plaquette operator is
\begin{equation}
 F_{x,y}=Z_{x,y}X_{x+1,y}Z_{x+1,y+1}X_{x,y+1},
 \label{app:wen-plaquette-operator}
\end{equation}
where $(x,y)$ is the lower-left corner of the plaquette and $1\le x,y\le L-1$.

\begin{figure}[tbp]
\centering
\begingroup
\begin{tikzpicture}[
  x=1cm,y=1cm,
  font=\fontsize{8}{9.6}\selectfont,
  line cap=round,line join=round,
  panel/.style={font=\fontsize{8}{9.6}\selectfont\bfseries,
    anchor=north west,inner sep=0pt},
  gridbond/.style={draw=black!30,line width=.45pt},
  chain/.style={draw=ilbdblue,line width=.8pt},
  cut/.style={draw=ilbdorange,line width=.9pt,densely dashed},
  small/.style={font=\fontsize{7}{8.4}\selectfont},
  factor/.style={fill=white,inner sep=1.2pt,
    font=\fontsize{8}{9.6}\selectfont},
  spin/.style={circle,fill=ilbdblue,draw=white,line width=.3pt,
    minimum size=1.7mm,inner sep=0pt}]

\node[panel] at (0,5.65) {(a)};
\begin{scope}[shift={(.55,2.5)},x=.9cm,y=.9cm]
  \fill[ilbdblue!12] (1,0) rectangle (2,1);
  \fill[ilbdorange!13] (1,1) rectangle (2,2);
  \foreach \j in {0,...,3}{
    \draw[gridbond] (0,\j) -- (3,\j);
    \draw[gridbond] (\j,0) -- (\j,3);
  }
  \foreach \s in {1,...,5}{
    \pgfmathtruncatemacro{\lo}{max(0,\s-3)}
    \pgfmathtruncatemacro{\hi}{min(3,\s)}
    \draw[chain,dash pattern=on 2pt off 1.5pt]
      (\lo,{\s-\lo}) -- (\hi,{\s-\hi});
  }
  \draw[draw=ilbdblue!75,line width=.65pt] (1,0) rectangle (2,1);
  \draw[draw=ilbdorange!85,line width=.65pt] (1,1) rectangle (2,2);
  \draw[draw=black!85,line width=1.25pt] (1,1) -- (2,1);
  \draw[cut] (1.5,-.25) -- (1.5,3.3);
  \foreach \x in {0,...,3}{
    \foreach \y in {0,...,3}{
      \fill[black!85] (\x,\y) circle[radius=1.4pt];
    }
  }
  \node[small,fill=white,inner sep=.5pt,text=ilbdblue]
    at (1.78,.27) {$p$};
  \node[small,fill=white,inner sep=.5pt,text=ilbdorange]
    at (1.78,1.27) {$q$};
  \node[text=ilbdorange,above,inner sep=0pt] at (.5,3.3) {$A$};
  \node[text=ilbdorange,above,inner sep=0pt] at (2.5,3.3) {$B$};
\end{scope}

\node[panel] at (4.20,5.65) {(b)};
\fill[ilbdblue!7] (4.45,3.60) rectangle (5.45,4.60);
\draw[gridbond] (4.45,3.60) rectangle (5.45,4.60);
\node[factor,text=ilbdblue] at (4.45,4.60) {$X$};
\node[factor] at (5.45,4.60) {$Z$};
\node[factor] at (4.45,3.60) {$Z$};
\node[factor,text=ilbdblue] at (5.45,3.60) {$X$};
\node[small] at (4.95,3.15) {$F_{j,a-j-1}$};

\draw[-{Latex[length=1.6mm,width=1.1mm]},draw=black!65,line width=.7pt]
  (5.70,4.10) -- (6.35,4.10);
\node[small,above,inner sep=3pt] at (6.025,4.10) {$C(\cdot)C$};

\draw[gridbond] (6.65,3.60) rectangle (7.65,4.60);
\draw[chain] (6.65,4.60) -- (7.65,3.60);
\fill[black!30] (6.65,3.60) circle[radius=1pt];
\fill[black!30] (7.65,4.60) circle[radius=1pt];
\node[factor,text=ilbdblue] at (6.65,4.60) {$X$};
\node[factor,text=ilbdblue] at (7.65,3.60) {$X$};
\node[small] at (7.15,3.15) {$X_{a,j}X_{a,j+1}$};

\draw[-{Latex[length=1.6mm,width=1.1mm]},draw=black!65,line width=.7pt]
  (1.90,2.15) -- (1.90,1.85);
\node[anchor=west,inner sep=3pt] at (1.97,2.00) {$U=\Pi C$};
\node[panel] at (0,1.7) {(c)};

\foreach \start/\len in {.35/1,1.00/2,1.95/3,3.20/4,4.75/3,6.00/2,6.95/1}{
  \pgfmathsetmacro{\last}{\start+.30*(\len-1)}
  \fill[ilbdblue!7,rounded corners=1.5pt]
    ({\start-.15},.55) rectangle ({\last+.15},1.05);
  \draw[chain] (\start,.80) -- (\last,.80);
  \foreach \j in {1,...,\len}{
    \node[spin] at ({\start+.30*(\j-1)},.80) {};
  }
}
\foreach \edgeStart/\edgeEnd in {.35/1.00,1.30/1.95,2.55/3.20,4.10/4.75,5.35/6.00,6.30/6.95}{
  \draw[draw=black!40,line width=.55pt] ({\edgeStart+.09},.80) -- ({\edgeEnd-.09},.80);
}
\draw[cut] (3.65,.47) -- (3.65,1.17);
\path[use as bounding box] (-.05,.35) rectangle (8.05,5.67);
\end{tikzpicture}
\endgroup
\caption{Clifford transformation of the critical Wen ground state.
(a)~An open $L=4$ square divided into $A$ and $B$ by the orange dashed line.
The shaded plaquettes $p,q$ share the bold edge crossing the cut.
The sites along each blue dashed line form one chain after the Clifford transformation.
(b)~Conjugation by $C$ maps $F_{j,a-j-1}$ to $X_{a,j}X_{a,j+1}$, an interaction between adjacent sites on the same diagonal chain.
(c)~After applying the Clifford transformation $C$ and the permutation $\Pi$, the state is $U|\Omega_L\rangle=\bigotimes_a|\phi_a^{\rm Ising}\rangle$, where $U=\Pi C$.
Each light-blue block represents one chain.
The orange dashed line marks an MPS cut within a single chain block.
The gray lines between consecutive chain blocks represent MPS bonds of dimension one.}
\label{fig:wen-decoder}
\end{figure}
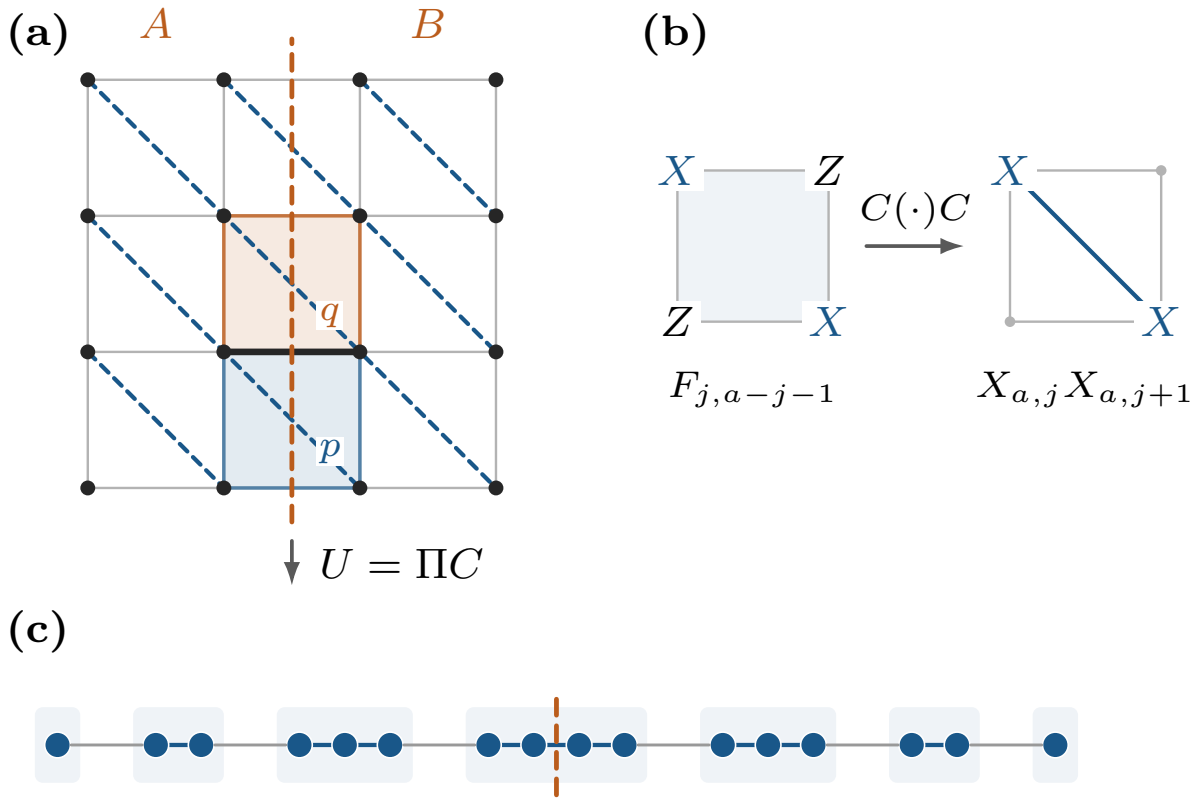

Label each diagonal by $a=x+y$ and its sites by $j=x$.
The site labeled by $(a,j)$ has coordinates $(x,y)=(j,a-j)$.
For each diagonal $2\le a\le2L$, the allowed integer indices satisfy
\begin{equation}
 \max(1,a-L)\le j\le\min(L,a-1).
 \label{app:wen-diagonals}
\end{equation}
We denote this set of indices by $I_a$.
On these qubits, consider independent open Ising chains along the diagonals shown in Fig.~\ref{fig:wen-decoder}(a), with Hamiltonian
\begin{equation}
 H_0(g,h)=\sum_{a=2}^{2L}\left[
 -g\sum_{j,j+1\in I_a}X_{a,j}X_{a,j+1}
 -h\sum_{j\in I_a}Z_{a,j}\right].
 \label{app:wen-decoded-hamiltonian}
\end{equation}
The diagonal chains have lengths $1,2,\ldots,L,\ldots,2,1$.
We relate this Hamiltonian to the Wen Hamiltonian through the Clifford unitary
\begin{equation}
 C=\prod_{a=2}^{2L-1}
   \prod_{\substack{j\in I_a,\ k\in I_{a+1}\\j\ge k}}
   \operatorname{CZ}_{(a,j),(a+1,k)}.
 \label{app:wen-clifford}
\end{equation}
The CZ gates commute and $C=C^\dagger$.
Conjugation by $C$ leaves every $Z$ operator unchanged, including the $Z$ factors in Eq.~\eqref{app:wen-plaquette-operator}.
Conjugating $X_{a,j}$ and $X_{a,j+1}$ by $C$ introduces $Z$ factors on the neighboring diagonals.
All common $Z$ factors cancel, leaving only $Z_{a-1,j}$ and $Z_{a+1,j+1}$, so that
\begin{equation}
 \begin{aligned}
 C(X_{a,j}X_{a,j+1})C
 &=Z_{a-1,j}X_{a,j}X_{a,j+1}Z_{a+1,j+1}\\
 &=F_{j,a-j-1}.
 \end{aligned}
 \label{app:wen-bond-conjugation}
\end{equation}
The two $X$ operators lie at opposite corners of the plaquette with lower-left corner $(j,a-j-1)$, and the two remaining corners carry $Z$ operators.
Since $C^2=I$, conjugation by $C$ also maps each plaquette operator to the corresponding chain bond, as shown in Fig.~\ref{fig:wen-decoder}(b).
The chain bonds are in one-to-one correspondence with the elementary plaquettes of the lattice, so
\begin{equation}
 H_W(g,h)=C H_0(g,h)C.
 \label{app:wen-unitary-identity}
\end{equation}

For $g,h>0$, each chain has a unique even-parity ground state $|\phi_a\rangle$.
Here even parity means $P_a|\phi_a\rangle=|\phi_a\rangle$, where $P_a=\prod_{j\in I_a}Z_{a,j}$~\cite{wild_quantum_sampling_2021}.
Equivalently, in the $Z$ basis, only configurations with an even number of spins in the $Z=-1$ state can have nonzero amplitudes.

Apply a Hadamard gate to each spin of chain $a$ to obtain $\widetilde H=-g\sum_j Z_jZ_{j+1}-h\sum_jX_j$.
In the $Z$ basis, the $ZZ$ terms are diagonal, and the only nonzero off-diagonal entries are $-h<0$, corresponding to single-spin flips.
Any two configurations are connected by flipping the spins on which they differ, so $\widetilde H$ is irreducible: no reordering of the basis separates it into uncoupled blocks.

For sufficiently large $c$, $A=cI-\widetilde H$ has nonnegative entries and remains irreducible, since its off-diagonal entries differ from those of $\widetilde H$ only by a sign.
The Perron--Frobenius theorem for finite nonnegative irreducible square matrices~\cite{seneta_nonnegative_matrices_2006} therefore gives $A$ a largest eigenvalue $\lambda$ and a normalized eigenvector $|\psi\rangle$ with strictly positive coefficients.
Since $\widetilde H|\psi\rangle=(c-\lambda)|\psi\rangle$, the largest $\lambda$ gives the lowest energy $E=c-\lambda$, so $|\psi\rangle$ is the unique ground state of $\widetilde H$.

Global spin flip $\prod_jX_j$ commutes with $\widetilde H$ and permutes the positive coefficients of $|\psi\rangle$, so uniqueness and positivity imply $(\prod_jX_j)|\psi\rangle=|\psi\rangle$.
Undoing the Hadamard gates maps $|\psi\rangle$ to $|\phi_a\rangle$ and $\prod_jX_j$ to $P_a$, giving $P_a|\phi_a\rangle=|\phi_a\rangle$ and hence even parity.

At the critical point $g=h=1$, let $|\phi_a\rangle$ denote the unique ground state of diagonal chain $a$.
Since the chains are independent, their tensor product $|\Phi_L\rangle$ is the unique ground state of $H_0(1,1)$.
The unitary equivalence in Eq.~\eqref{app:wen-unitary-identity} then gives the unique ground state $|\Omega_L\rangle$ of the Wen Hamiltonian $H_W(1,1)$ as
\begin{equation}
 |\Omega_L\rangle=C|\Phi_L\rangle,
 \qquad |\Phi_L\rangle=\bigotimes_{a=2}^{2L}|\phi_a\rangle.
 \label{app:wen-ground-decoder}
\end{equation}
A qubit permutation $\Pi$ arranges the chains in consecutive blocks while preserving the order of sites within each chain, as shown in Fig.~\ref{fig:wen-decoder}(c).
The transformed state $U|\Omega_L\rangle$, with $U=\Pi C$, has Schmidt rank one across cuts between consecutive chain blocks. Each remaining cut lies within a single chain block.

\subsubsection{R\'enyi entropy bounds}

To bound entanglement across all MPS cuts of the transformed state $U|\Omega_L\rangle$, we need an entropy bound that is uniform in chain length and cut position.

We first record a matrix inequality used in the proof.

\begin{lemma}[Trace norm bound for the matrix logarithm]
\label{app:lem-log-trace-bound}
Let $X$ and $Y$ be Hermitian matrices of the same size satisfying $X,Y\ge I$.
Then
\begin{equation}
 \|\ln X-\ln Y\|_1\le\|X-Y\|_1.
 \label{app:wen-log-trace-bound}
\end{equation}
\end{lemma}

\begin{proof}
The integral representation of the logarithm and the identity for the difference of inverses give
\begin{equation}
 \begin{aligned}
 \ln X-\ln Y
 &=\int_0^\infty\!\bigl[(Y+tI)^{-1}-(X+tI)^{-1}\bigr]\,dt\\
 &=\int_0^\infty\!(X+tI)^{-1}(X-Y)(Y+tI)^{-1}\,dt.
 \end{aligned}
 \label{app:wen-log-integral}
\end{equation}
Since $X+tI,Y+tI\ge(1+t)I$, both inverse factors have operator norm at most $(1+t)^{-1}$.
Using $\|UVW\|_1\le\|U\|_{\mathrm{op}}\|V\|_1\|W\|_{\mathrm{op}}$ therefore yields
\begin{equation}
 \begin{aligned}
 \|\ln X-\ln Y\|_1
 &\le\|X-Y\|_1\int_0^\infty\frac{dt}{(1+t)^2}\\
 &=\|X-Y\|_1.
 \end{aligned}
\end{equation}
\end{proof}

\begin{lemma}[Uniform R\'enyi entropy bound]
\label{app:lem-wen-ising-renyi}
For the ground state of an open critical Ising chain of length $r\ge2$, let $S_\alpha^I(k;r)$ denote the R\'enyi entanglement entropy of order $\alpha$ (in natural logarithms) between the first $k$ spins and the rest of the chain, where $1\le k<r$.
For every $0<\alpha<1$, there is a constant $K_\alpha\ge0$, independent of $r$ and $k$, such that
\begin{equation}
 \begin{gathered}
 \bigl|S_\alpha^I(k;r)-a_\alpha^{\mathrm{Wen}}\ln d_{\mathrm{cut}}\bigr|\le K_\alpha,\\
 a_\alpha^{\mathrm{Wen}}=\frac{1+1/\alpha}{24},\qquad d_{\mathrm{cut}}=\min(k,r-k).
 \end{gathered}
 \label{app:wen-ising-renyi}
\end{equation}
\end{lemma}

\begin{proof}
We first compare the correlation matrices of finite and semi-infinite XX chains to bound the difference between their R\'enyi entropies.
We then use the relation between XX and Ising entropies to obtain Eq.~\eqref{app:wen-ising-renyi}.
Consider the ground state of an open XX chain with an even number $N_{\mathrm{XX}}$ of sites.
In the fermion representation, this state contains $N_{\mathrm{XX}}/2$ particles.
Set $M=N_{\mathrm{XX}}+1$.
We compare this finite chain with a semi-infinite XX chain.
For either chain, the correlation matrix is defined by $Q_{ij}=\langle c_i^\dagger c_j\rangle$, where $c_i$ annihilates a fermion at site $i$ and the expectation value is taken in the ground state.
We restrict both matrices to the first $\ell$ sites, where $\ell\le N_{\mathrm{XX}}/2$.
For $1\le i,j\le\ell$, their entries are~\cite{fagotti_open_xx_2011}
\begin{equation}
 \begin{aligned}
 Q^{(N_{\mathrm{XX}})}_{ij}&=\frac1{2M}\left[
 \frac{\sin[\pi(i-j)/2]}{\sin[\pi(i-j)/(2M)]}
 -\frac{\sin[\pi(i+j)/2]}{\sin[\pi(i+j)/(2M)]}
 \right],\\
 Q^{(\infty)}_{ij}&=\frac{\sin[\pi(i-j)/2]}{\pi(i-j)}
 -\frac{\sin[\pi(i+j)/2]}{\pi(i+j)}.
 \end{aligned}
 \label{app:wen-xx-kernels}
\end{equation}
For $i=j$, the expressions are evaluated by taking limits, giving $Q^{(N_{\mathrm{XX}})}_{ii}=Q^{(\infty)}_{ii}=1/2$.
The difference $\delta Q=Q^{(N_{\mathrm{XX}})}-Q^{(\infty)}$ has entries
\begin{equation}
 \begin{aligned}
 (\delta Q)_{ij}=\frac1M\Bigl[&
 \sin\frac{\pi(i-j)}2\,g\!\left(\frac{i-j}{M}\right)\\
 &-\sin\frac{\pi(i+j)}2\,g\!\left(\frac{i+j}{M}\right)
 \Bigr],
 \end{aligned}
 \label{app:wen-kernel-difference}
\end{equation}
where $g(z)=[2\sin(\pi z/2)]^{-1}-(\pi z)^{-1}$, with $g(0)=0$, is analytic for $|z|<2$.

To bound the singular values of $\delta Q$, we approximate it by matrices of low rank.
Since $1\le i,j\le\ell$ and $2\ell<M$, both $(i-j)/M$ and $(i+j)/M$ lie in $[-1,1]$.
Write $g(x)=\sum_{m=0}^{\infty}b_mx^m$ and let $p_s(x)=\sum_{m=0}^{s}b_mx^m$.
By Cauchy's integral formula on the circle $|z|=3/2$, the coefficients satisfy $|b_m|\le B(2/3)^m$, where $B=\max_{|z|=3/2}|g(z)|$.
For $|x|\le1$, the triangle inequality and the sum of a geometric series give
\begin{equation}
 \begin{aligned}
 |g(x)-p_s(x)|
 &=\left|\sum_{m=s+1}^{\infty}b_mx^m\right|\\
 &\le\sum_{m=s+1}^{\infty}|b_m|\,|x|^m\\
 &\le B\sum_{m=s+1}^{\infty}(2/3)^m\\
 &=B\frac{(2/3)^{s+1}}{1-2/3}
 =2B(2/3)^s.
 \end{aligned}
\end{equation}
Taking the maximum over $x\in[-1,1]$ and setting $K=2B$, we obtain
\begin{equation}
 \varepsilon_s:=\max_{x\in[-1,1]}|g(x)-p_s(x)|
 \le K(2/3)^s,\qquad K=2B.
 \label{app:wen-taylor-error}
\end{equation}

Replacing $g$ by $p_s$ in Eq.~\eqref{app:wen-kernel-difference} gives an $\ell\times\ell$ approximation $R_s$ to $\delta Q$, with entries
\begin{equation}
 \begin{aligned}
 (R_s)_{ij}=\frac1M\Bigl[&
 \sin\frac{\pi(i-j)}2\,p_s\!\left(\frac{i-j}{M}\right)\\
 &-\sin\frac{\pi(i+j)}2\,p_s\!\left(\frac{i+j}{M}\right)
 \Bigr],
 \end{aligned}
 \label{app:wen-low-rank-approximation}
\end{equation}
for $1\le i,j\le\ell$.
Expanding $(i\pm j)^m$ by the binomial theorem and collecting powers of $i$ gives
\begin{equation}
 \begin{aligned}
 p_s\!\left(\frac{i\pm j}{M}\right)
 &=\sum_{p=0}^{s}i^p b_p^{\pm}(j),\\
 b_p^{\pm}(j)
 &:=\sum_{m=p}^{s}b_m\binom{m}{p}
 \frac{(\pm j)^{m-p}}{M^m}.
 \end{aligned}
 \label{app:wen-polynomial-rank}
\end{equation}
Thus $b_p^{\pm}(j)$ is the coefficient of $i^p$; for fixed $M,s,p$, it depends only on $j$.

For each $p$, define the column vectors
\begin{equation}
 \begin{aligned}
 u_p&=(1^p,2^p,\ldots,\ell^p)^\top,\\
 v_p^{\pm}&=(b_p^{\pm}(1),b_p^{\pm}(2),\ldots,b_p^{\pm}(\ell))^\top.
 \end{aligned}
 \label{app:wen-rank-one-vectors}
\end{equation}
Their outer product $u_p(v_p^{\pm})^\top$ is an $\ell\times\ell$ matrix whose entry in row $i$ and column $j$ is $i^p b_p^{\pm}(j)$, with $1\le i,j\le\ell$.
This outer product has rank at most one.
Equation~\eqref{app:wen-polynomial-rank} therefore gives the matrix identity
\begin{equation}
 \left[p_s\!\left(\frac{i\pm j}{M}\right)\right]_{i,j=1}^{\ell}
 =\sum_{p=0}^{s}u_p(v_p^{\pm})^\top.
 \label{app:wen-polynomial-matrix-decomposition}
\end{equation}
The rank of a sum is at most the sum of the ranks, so these $s+1$ terms give a matrix of rank at most $s+1$.

The sine addition formula gives
\begin{equation}
 \sin\frac{\pi(i\pm j)}2
 =\sin\frac{\pi i}2\cos\frac{\pi j}2
 \pm\cos\frac{\pi i}2\sin\frac{\pi j}2.
 \label{app:wen-sine-separation}
\end{equation}
Denote the polynomial matrices by $A_s^{\pm}=[p_s((i\pm j)/M)]_{i,j=1}^{\ell}$ and define the $\ell\times\ell$ diagonal matrices
\begin{equation}
 \begin{aligned}
 D_{\sin}&=\operatorname{diag}\!\left(\sin\frac{\pi}{2},\sin\pi,\ldots,\sin\frac{\pi\ell}{2}\right),\\
 D_{\cos}&=\operatorname{diag}\!\left(\cos\frac{\pi}{2},\cos\pi,\ldots,\cos\frac{\pi\ell}{2}\right).
 \end{aligned}
 \label{app:wen-sine-diagonal-matrices}
\end{equation}
Equation~\eqref{app:wen-sine-separation} then gives the matrix identity
\begin{equation}
 \begin{aligned}
 &\left[\sin\frac{\pi(i\pm j)}2\,
 p_s\!\left(\frac{i\pm j}{M}\right)\right]_{i,j=1}^{\ell}\\
 &\qquad=D_{\sin}A_s^{\pm}D_{\cos}
 \pm D_{\cos}A_s^{\pm}D_{\sin}.
 \end{aligned}
 \label{app:wen-diagonal-scaling}
\end{equation}
Left multiplication by a diagonal matrix scales the rows, and right multiplication scales the columns.
The matrix rank inequality therefore gives
\begin{equation}
 \begin{aligned}
 \operatorname{rank}(D_{\sin}A_s^{\pm}D_{\cos})
 &\le\operatorname{rank}A_s^{\pm}\le s+1,\\
 \operatorname{rank}(D_{\cos}A_s^{\pm}D_{\sin})
 &\le\operatorname{rank}A_s^{\pm}\le s+1.
 \end{aligned}
 \label{app:wen-diagonal-scaling-rank}
\end{equation}
Thus each of the two matrices on the left of Eq.~\eqref{app:wen-diagonal-scaling}, corresponding to the two signs, has rank at most $2(s+1)$.
Subtracting the $+$ matrix from the $-$ matrix and dividing by $M$ gives $R_s$, so $\operatorname{rank}R_s\le4(s+1)$.

Subtracting Eq.~\eqref{app:wen-low-rank-approximation} from Eq.~\eqref{app:wen-kernel-difference} replaces each occurrence of $g$ by $g-p_s$.
Both arguments lie in $[-1,1]$, so each of these differences has absolute value at most $\varepsilon_s$ by Eq.~\eqref{app:wen-taylor-error}.
The triangle inequality and the bound $|\sin\theta|\le1$ therefore give
\begin{equation}
 \begin{aligned}
 |(\delta Q-R_s)_{ij}|
 &\le\frac{\varepsilon_s}{M}\left(
 \left|\sin\frac{\pi(i-j)}2\right|
 +\left|\sin\frac{\pi(i+j)}2\right|
 \right)\\
 &\le\frac{2\varepsilon_s}{M}.
 \end{aligned}
 \label{app:wen-entrywise-error}
\end{equation}
The operator norm is bounded by the Frobenius norm.
Since an $\ell\times\ell$ matrix has $\ell^2$ entries, Eq.~\eqref{app:wen-entrywise-error} and $2\ell/M\le1$ give
\begin{equation}
 \begin{aligned}
 \|\delta Q-R_s\|_{\mathrm{op}}
 &\le\|\delta Q-R_s\|_{\mathrm F}\\
 &=\left(\sum_{i,j=1}^{\ell}|(\delta Q-R_s)_{ij}|^2\right)^{1/2}\\
 &\le\ell\max_{i,j}|(\delta Q-R_s)_{ij}|\\
 &\le\frac{2\ell}{M}\varepsilon_s
 \le\varepsilon_s\le K(2/3)^s.
 \end{aligned}
 \label{app:wen-low-rank-error}
\end{equation}
Let $s_1(\delta Q)\ge\cdots\ge s_\ell(\delta Q)\ge0$ denote the singular values of $\delta Q$ in nonincreasing order.
For $4(s+1)<\ell$, the singular value $s_{4(s+1)+1}(\delta Q)$ is bounded by the error of any approximation of rank at most $4(s+1)$, and hence by $K(2/3)^s$.
Since $p_0=0$, the same estimate also bounds $\|\delta Q\|_{\mathrm{op}}$ by $K$.
Together, these estimates give constants $K_1,c_1>0$, independent of $N_{\mathrm{XX}}$ and $\ell$, such that, for every $\eta>0$,
\begin{equation}
 \begin{aligned}
 s_j(\delta Q)&\le K_1e^{-c_1j},\\
 \Tr|\delta Q|^\eta
 &=\sum_{j=1}^{\ell}s_j(\delta Q)^\eta\\
 &\le K_1^\eta\sum_{j=1}^{\infty}e^{-c_1\eta j}\\
 &=\frac{K_1^\eta}{e^{c_1\eta}-1}.
 \end{aligned}
 \label{app:wen-kernel-schatten}
\end{equation}

Let $\rho_A$ denote the reduced density matrix of the first $\ell$ spins in the ground state of either the finite or the semi-infinite XX chain.
Let $q_1,\ldots,q_\ell\in[0,1]$ be the eigenvalues of its correlation matrix $Q$.
For these free-fermion ground states, $\rho_A$ factorizes in the occupation basis of the fermion modes that diagonalize $Q$~\cite{fagotti_open_xx_2011}:
\begin{equation}
 \begin{aligned}
 \rho_A&=\bigotimes_{j=1}^{\ell}
 \begin{pmatrix}1-q_j&0\\0&q_j\end{pmatrix},\\
 \Tr\rho_A^\alpha
 &=\prod_{j=1}^{\ell}\bigl[(1-q_j)^\alpha+q_j^\alpha\bigr].
 \end{aligned}
 \label{app:wen-reduced-state-modes}
\end{equation}
The R\'enyi entropy is therefore
\begin{equation}
 \begin{aligned}
 S_\alpha(Q)&:=\frac{\ln\Tr\rho_A^\alpha}{1-\alpha}\\
 &=\sum_{j=1}^{\ell}h_\alpha(q_j)=\Tr h_\alpha(Q),
 \end{aligned}
 \label{app:wen-correlation-entropy}
\end{equation}
where $h_\alpha(x)=\ln[x^\alpha+(1-x)^\alpha]/(1-\alpha)$.

For positive semidefinite matrices $A,B$ of the same size and $0<\alpha<1$, Ando's inequality in the trace norm~\cite{ricard_holder_2018} gives
\begin{equation}
 \|A^\alpha-B^\alpha\|_1
 \le\bigl\||A-B|^\alpha\bigr\|_1
 =\Tr|A-B|^\alpha.
 \label{app:wen-ando-trace-norm}
\end{equation}
Here $\|X\|_1=\Tr|X|$, and the equality uses the fact that $|A-B|^\alpha$ is positive semidefinite.
For $0\le A\le I$, set $X_\alpha(A)=A^\alpha+(I-A)^\alpha$.
Since $x^\alpha+(1-x)^\alpha\ge x+(1-x)=1$ for $0\le x\le1$, applying this inequality to the eigenvalues of $A$ gives $X_\alpha(A)\ge I$.

Set $A=Q^{(N_{\mathrm{XX}})}$ and $B=Q^{(\infty)}$, so that $0\le A,B\le I$ and $A-B=\delta Q$.
Applying Eq.~\eqref{app:wen-ando-trace-norm} to the pairs $(A,B)$ and $(I-A,I-B)$, and using the triangle inequality, gives
\begin{equation}
 \begin{aligned}
 \|X_\alpha(A)-X_\alpha(B)\|_1
 &\le\|A^\alpha-B^\alpha\|_1\\
 &\quad+\|(I-A)^\alpha-(I-B)^\alpha\|_1\\
 &\le2\Tr|\delta Q|^\alpha.
 \end{aligned}
 \label{app:wen-entropy-power-difference}
\end{equation}
Since $(I-A)-(I-B)=-\delta Q$, both terms are bounded by $\Tr|\delta Q|^\alpha$.
By Eq.~\eqref{app:wen-correlation-entropy}, $S_\alpha(A)=\Tr\ln X_\alpha(A)/(1-\alpha)$, and similarly for $B$.
Since $X_\alpha(A),X_\alpha(B)\ge I$, the estimate $|\Tr Z|\le\|Z\|_1$ and Lemma~\ref{app:lem-log-trace-bound} imply
\begin{equation}
 \begin{aligned}
 &|S_\alpha(Q^{(N_{\mathrm{XX}})})-S_\alpha(Q^{(\infty)})|\\
 &\quad=\frac{|\Tr[\ln X_\alpha(A)-\ln X_\alpha(B)]|}{1-\alpha}\\
 &\quad\le\frac{\|\ln X_\alpha(A)-\ln X_\alpha(B)\|_1}{1-\alpha}\\
 &\quad\le\frac{\|X_\alpha(A)-X_\alpha(B)\|_1}{1-\alpha}\\
 &\quad\le\frac{2}{1-\alpha}\Tr|\delta Q|^\alpha\\
 &\quad\le\frac{2K_1^\alpha}{(1-\alpha)(e^{c_1\alpha}-1)}=O(1).
 \end{aligned}
 \label{app:wen-renyi-comparison}
\end{equation}
The last inequality uses Eq.~\eqref{app:wen-kernel-schatten} with $\eta=\alpha$.
For the semi-infinite XX chain, the entropy has the asymptotic form~\cite{fagotti_open_xx_2011,deift_toeplitz_hankel_2011}
\begin{equation}
 S_\alpha(Q^{(\infty)})
 =\frac{1+1/\alpha}{12}\ln\ell+O(1).
 \label{app:wen-semi-infinite-entropy}
\end{equation}
Together with Eq.~\eqref{app:wen-renyi-comparison}, this leading asymptotic gives a uniform entropy estimate for the finite XX chain.

Set $N_{\mathrm{XX}}=2r$ and $\ell=2k$, so that $Q^{(2r)}$ is the correlation matrix restricted to the first $2k$ spins of the XX chain.
The entropy of these spins is twice that of the first $k$ spins of an open critical Ising chain of length $r$~\cite{igloi_xy_ising_entropy_2008}:
\begin{equation}
 S_\alpha(Q^{(2r)})=2S_\alpha^I(k;r).
 \label{app:wen-xx-ising-entropy}
\end{equation}
This relation follows because the Majorana representation separates the XX chain into two independent copies of the critical Ising chain.
The first $2k$ XX spins correspond to the first $k$ spins in each copy, so the two entropy contributions are equal and add.
Combining this identity with Eqs.~\eqref{app:wen-renyi-comparison} and~\eqref{app:wen-semi-infinite-entropy} gives, for $k\le r/2$,
\begin{equation}
 \begin{aligned}
 S_\alpha^I(k;r)
 &=\frac{1+1/\alpha}{24}\ln(2k)+O(1)\\
 &=\frac{1+1/\alpha}{24}\ln k+O(1).
 \end{aligned}
 \label{app:wen-ising-entropy-from-xx}
\end{equation}
For $k>r/2$, purity and reflection symmetry give $S_\alpha^I(k;r)=S_\alpha^I(r-k;r)$.
Thus the same estimate holds with $k$ replaced by $d_{\mathrm{cut}}=\min(k,r-k)$, proving Eq.~\eqref{app:wen-ising-renyi}.
\end{proof}

\subsubsection{NsEW and CAMPS bond dimension bounds}

Let $|u\rangle=U|\Omega_L\rangle$ be the transformed state in chain order, and fix an integer $D\ge1$.
Let $t_j(D)$ be the sum of the squared Schmidt coefficients discarded when only the largest $D$ coefficients of $|u\rangle$ are retained at cut $j$.
The standard MPS truncation bound~\cite{oseledets_tensor_train_2011,verstraete_mps_approximation_2006} gives an unnormalized bond-$D$ MPS $|v\rangle$ with $\|u-v\|_2^2\le\sum_{j=1}^{n-1}t_j(D)$.
If this sum is less than one, then $v\ne0$, and $|\widehat v\rangle=|v\rangle/\|v\|_2$ is a normalized bond-$D$ MPS.
Since both $|u\rangle$ and $|\widehat v\rangle$ are normalized, completing the square gives
\begin{equation}
 \begin{aligned}
 \|u-z\widehat v\|_2^2
 &=1+|z|^2-2\operatorname{Re}\!\left[z^*\langle\widehat v|u\rangle\right]\\
 &=1-|\langle\widehat v|u\rangle|^2
   +|z-\langle\widehat v|u\rangle|^2.
 \end{aligned}
\end{equation}
The minimum is therefore attained at $z=\langle\widehat v|u\rangle$, yielding
\begin{equation}
 \begin{aligned}
 1-|\langle u|\widehat v\rangle|^2
 &=\min_{z\in\mathbb C}\|u-z\widehat v\|_2^2\\
 &\le\|u-v\|_2^2\le\sum_{j=1}^{n-1}t_j(D).
 \end{aligned}
\end{equation}
Applying $U^\dagger$ to the normalized bond-$D$ MPS $|\widehat v\rangle$ gives the CAMPS approximation $U^\dagger|\widehat v\rangle$ to $|\Omega_L\rangle$.
Since $P_D(\Omega_L)^2\le1$, we obtain
\begin{equation}
 P_D(\Omega_L)^2
 \le\min\!\left\{1,\sum_{j=1}^{n-1}t_j(D)\right\}.
 \label{fnd:eq:tails}
\end{equation}

Fix $0<\alpha<1$ and set $p_{\mathrm{tail}}=(1-\alpha)/\alpha$.
We use $a_\alpha^{\mathrm{Wen}}=(1+1/\alpha)/24$, as defined in Lemma~\ref{app:lem-wen-ising-renyi}.
To bound the discarded weights using the R\'enyi entropy, arrange the Schmidt probabilities $\lambda_i$ in nonincreasing order.
Since $\lambda_k\ge\lambda_i$ for $k\le i$ and $\sum_k\lambda_k^\alpha=e^{(1-\alpha)S_\alpha}$ by the definition of the R\'enyi entropy, we have
\begin{equation}
 \begin{aligned}
 i\lambda_i^\alpha
 &\le\sum_{k=1}^{i}\lambda_k^\alpha
 \le e^{(1-\alpha)S_\alpha},\\
 \lambda_i&\le e^{p_{\mathrm{tail}}S_\alpha}i^{-1/\alpha}.
 \end{aligned}
\end{equation}
The function $x^{-1/\alpha}$ is decreasing, so summing this bound and comparing the series with an integral gives
\begin{equation}
 \begin{aligned}
 t(D)=\sum_{i>D}\lambda_i
 &\le e^{p_{\mathrm{tail}}S_\alpha}
 \sum_{i=D+1}^{\infty}i^{-1/\alpha}\\
 &\le e^{p_{\mathrm{tail}}S_\alpha}
 \int_D^\infty x^{-1/\alpha}\,dx\\
 &=\frac1{p_{\mathrm{tail}}}
 e^{p_{\mathrm{tail}}S_\alpha}D^{-p_{\mathrm{tail}}}.
 \end{aligned}
 \label{app:wen-schmidt-tail}
\end{equation}
Since each chain has length at most $L$, Lemma~\ref{app:lem-wen-ising-renyi} bounds the entropy of $U|\Omega_L\rangle$ at every MPS cut by $a_\alpha^{\mathrm{Wen}}\ln L+K_\alpha$.
Substituting this entropy bound into Eq.~\eqref{app:wen-schmidt-tail} gives, for each cut $j$ within a chain block,
\begin{equation*}
 t_j(D)\le\frac{e^{p_{\mathrm{tail}}K_\alpha}}{p_{\mathrm{tail}}}
 L^{p_{\mathrm{tail}}a_\alpha^{\mathrm{Wen}}}D^{-p_{\mathrm{tail}}}.
\end{equation*}
The $2L-1$ chain blocks contain $n-(2L-1)=(L-1)^2<n$ internal cuts, while cuts between consecutive blocks have zero discarded weight.
To collect the constants and choose where to split the sum defining $\Wbar(\Omega_L)$, set
\begin{equation}
 \begin{aligned}
 A_\alpha^{\mathrm{Wen}}&=\max\{1,p_{\mathrm{tail}}^{-1}e^{p_{\mathrm{tail}}K_\alpha}\},\\
 D_*&=\bigl(A_\alpha^{\mathrm{Wen}}n\bigr)^{1/p_{\mathrm{tail}}}L^{a_\alpha^{\mathrm{Wen}}}\ge1.
 \end{aligned}
 \label{app:wen-threshold}
\end{equation}
Here $A_\alpha^{\mathrm{Wen}}$ depends only on $\alpha$ and is chosen to be at least one, ensuring $D_*\ge1$.
Summing the discarded weights over all cuts and using the definition of $D_*$ gives
\begin{equation*}
 \begin{aligned}
 \sum_{j=1}^{n-1}t_j(D)
 &\le A_\alpha^{\mathrm{Wen}}n
 L^{p_{\mathrm{tail}}a_\alpha^{\mathrm{Wen}}}D^{-p_{\mathrm{tail}}}\\
 &=D_*^{p_{\mathrm{tail}}}D^{-p_{\mathrm{tail}}}.
 \end{aligned}
\end{equation*}
The last expression equals one at $D=D_*$ and decreases with $D$, since $p_{\mathrm{tail}}>0$.
We therefore split the NsEW sum at the integer $m=\lceil D_*\rceil$.
For $D\le m$, we use $P_D(\Omega_L)^2\le1$.
For $D>m$, the summed tail estimate is less than one, and Eq.~\eqref{fnd:eq:tails} bounds the contribution $w_D P_D(\Omega_L)^2$ by $w_D D_*^{p_{\mathrm{tail}}}D^{-p_{\mathrm{tail}}}$.
Recall that $w_D=\log_2[(D+1)/D]$.
Since $P_D(\Omega_L)=0$ for $D\ge2^{\lfloor n/2\rfloor}$, we may extend the upper limit of the sum to infinity without changing its value.
Combining these observations gives
\begin{equation}
 \begin{aligned}
 \Wbar(\Omega_L)&=\sum_{D=1}^{m}w_D P_D(\Omega_L)^2+\sum_{D=m+1}^{\infty}w_D P_D(\Omega_L)^2\\
 &\le\sum_{D=1}^{m}w_D
       +D_*^{p_{\mathrm{tail}}}\sum_{D=m+1}^{\infty}w_D D^{-p_{\mathrm{tail}}}\\
 &\le\log_2(m+1)
       +\frac{D_*^{p_{\mathrm{tail}}}}{\ln2}\sum_{D=m+1}^{\infty}D^{-p_{\mathrm{tail}}-1}\\
 &\le\log_2D_*+\log_2 3+\frac1{p_{\mathrm{tail}}\ln2}.
 \end{aligned}
 \label{app:wen-ilbd-sum}
\end{equation}
The weights telescope to give $\sum_{D=1}^{m}w_D=\log_2(m+1)$, while $\ln(1+1/D)\le1/D$ gives $w_D\le1/(D\ln2)$.
For the last inequality, the decreasing function $x^{-p_{\mathrm{tail}}-1}$ gives
\begin{equation*}
 \sum_{D=m+1}^{\infty}D^{-p_{\mathrm{tail}}-1}
 \le\int_m^\infty x^{-p_{\mathrm{tail}}-1}\,dx
 =\frac{m^{-p_{\mathrm{tail}}}}{p_{\mathrm{tail}}}.
\end{equation*}
Since $m\ge D_*$, the resulting tail contribution is at most $1/(p_{\mathrm{tail}}\ln2)$.
Moreover, $m+1\le D_*+2\le3D_*$, which bounds the first contribution by $\log_2D_*+\log_2 3$.
Substituting $L=\sqrt n$ into Eq.~\eqref{app:wen-threshold} gives
\begin{equation}
 \log_2D_* =\left(\frac1{p_{\mathrm{tail}}}
       +\frac{a_\alpha^{\mathrm{Wen}}}{2}\right)\log_2n +\frac{\log_2 A_\alpha^{\mathrm{Wen}}}{p_{\mathrm{tail}}}.
\end{equation}
Inserting this expression into Eq.~\eqref{app:wen-ilbd-sum} and using $1/p_{\mathrm{tail}}=\alpha/(1-\alpha)$ and $a_\alpha^{\mathrm{Wen}}/2=(1+1/\alpha)/48$, we obtain
\begin{equation}
 \Wbar(\Omega_L)\le
 \left[\frac{1+1/\alpha}{48}+\frac{\alpha}{1-\alpha}\right]
 \log_2n+O(1).
 \label{app:wen-ilbd-alpha}
\end{equation}
The $O(1)$ term collects the remaining terms, which depend only on $\alpha$.
The coefficient of $\log_2n$ is minimized at $\alpha_*=(1+\sqrt{48})^{-1}$.
Thus, for every $L\ge2$,
\begin{equation}
 \Wbar(\Omega_L)\le\beta_W\log_2n+K_0,
 \label{app:wen-ilbd-bounds-proof}
\end{equation}
where $\beta_W=1/24+1/\sqrt{12}$ and $K_0$ is independent of system size.
For $0<\epsilon<1$, Theorem~\ref{fnd:thm:fixed-error} then gives
\begin{equation}
 \chiCAMPS(\Omega_L)\le
 2^{K_0/\epsilon^2}n^{\beta_W/\epsilon^2}.
 \label{app:wen-catn-bound-proof}
\end{equation}

\subsection{MPS lower bound and matching upper bound}

\subsubsection{MPS lower bound}
\label{app:wen-allorder-width}

The MPS lower bound uses Bell tests built from local plaquette operators.
Their expectations and covariances in the Wen ground state can be evaluated in the product state $|\Phi_L\rangle=\bigotimes_a|\phi_a\rangle$ using Eqs.~\eqref{app:wen-bond-conjugation} and \eqref{app:wen-ground-decoder}.
We first bound the corresponding bond correlations in chain length and bond position.

\begin{lemma}[Bounds on Ising bond correlations]
\label{app:lem-wen-bond-correlations}
Consider the ground state of the open critical Ising chain of length $r\ge2$,
\begin{equation}
 H_r^I=-\sum_{j=1}^{r-1}B_j-\sum_{j=1}^{r}Z_j,
 \qquad B_j=X_jX_{j+1},
 \label{app:wen-allorder-ising-chain}
\end{equation}
with all expectations and covariances evaluated in the ground state of $H_r^I$.
For every $1\le j<r$,
\begin{equation}
 \langle B_j\rangle\ge\frac2\pi-\frac15.
 \label{app:wen-allorder-bond-mean}
\end{equation}
For every $1\le j<r$, the covariances between $B_j$ and $B_\ell$
with $1\le\ell<r$ and $\ell\ne j$ satisfy
\begin{equation}
 \begin{aligned}
 |\operatorname{Cov}(B_j,B_\ell)|&\le\frac4{4|j-\ell|^2-1},\\
 \sum_{\substack{1\le\ell<r\\\ell\ne j}}
 |\operatorname{Cov}(B_j,B_\ell)|&\le4.
 \end{aligned}
 \label{app:wen-allorder-bond-covariance}
\end{equation}
\end{lemma}

\begin{proof}
Define the Majorana operators
\begin{equation}
 \gamma_{2j-1}=\left(\prod_{\ell<j}Z_\ell\right)X_j,
 \qquad
 \gamma_{2j}=\left(\prod_{\ell<j}Z_\ell\right)Y_j.
 \label{app:wen-allorder-majoranas}
\end{equation}
Then $Z_j=-i\gamma_{2j-1}\gamma_{2j}$, $B_j=-i\gamma_{2j}\gamma_{2j+1}$, and $H_r^I=i\sum_{u=1}^{2r-1}\gamma_u\gamma_{u+1}$.
Writing $\gamma=(\gamma_1,\ldots,\gamma_{2r})^\top$, we have $H_r^I=(i/4)\gamma^\top\mathsf A\gamma$, where $\mathsf A$ is the real antisymmetric matrix with $\mathsf A_{u,u+1}=2$, $\mathsf A_{u+1,u}=-2$, and all other entries zero.
Define the Majorana covariance matrix of the ground state by
\begin{equation}
 \Gamma_{uv}=\frac{i}{2}\langle\gamma_u\gamma_v-\gamma_v\gamma_u\rangle.
\end{equation}
The Majorana operators anticommute for $u\ne v$, so $\Gamma_{uv}=i\langle\gamma_u\gamma_v\rangle$ for distinct indices, while $\Gamma_{uu}=0$.
To express $\Gamma$ in terms of $\mathsf A$, diagonalize the Hermitian matrix $i\mathsf A$:
\begin{equation}
 i\mathsf A=W\operatorname{diag}(\lambda_1,\ldots,\lambda_{2r})W^\dagger,
\end{equation}
where the columns of the unitary matrix $W$ are orthonormal eigenvectors and the $\lambda_\nu$ are the corresponding real eigenvalues.
The covariance matrix $\Gamma$ of the ground state of $H_r^I$
can be expressed in terms of the eigenvalues and eigenvectors
of $i\mathsf A$ as follows~\cite{igloi_finite_ising_2008}:
\begin{equation}
 \begin{aligned}
 \Gamma&=iW\operatorname{diag}(s_1,\ldots,s_{2r})W^\dagger,\\
 s_\nu&=\begin{cases}
  +1,&\lambda_\nu>0,\\
  -1,&\lambda_\nu<0.
 \end{cases}
 \end{aligned}
\end{equation}
There are no zero eigenvalues for this chain of $2r$ Majorana operators.
Thus we keep the eigenvectors of $i\mathsf A$, replace each positive eigenvalue by $+1$ and each negative eigenvalue by $-1$, and multiply the resulting matrix by $i$ to obtain $\Gamma$.
The eigenvalue replacement defines the matrix sign function $\operatorname{sgn}(i\mathsf A)$, so the same formula can be written as $\Gamma=i\operatorname{sgn}(i\mathsf A)$.
We next express $\Gamma$ in terms of the correlation matrix
$Q^{(2r)}$ of the finite open XX chain, given in
Eq.~\eqref{app:wen-xx-kernels}.
We then use its explicit entries to bound $\langle B_j\rangle$
and $\operatorname{Cov}(B_j,B_\ell)$.

Set $M=2r+1$ and let $V$ be diagonal with $V_{uu}=i^{u-1}$.
Let $T$ be the $2r\times2r$ matrix with $T_{uv}=1$ when
$|u-v|=1$ and $T_{uv}=0$ otherwise.
A direct calculation gives $V^\dagger(i\mathsf A)V=-2T$.
To relate $T$ to $Q^{(2r)}$, introduce the real vectors $v_m$ with entries
\begin{equation}
 \begin{aligned}
 (v_m)_u&=\sqrt{\frac2M}\sin\frac{\pi m u}{M},
 \qquad 1\le m,u\le2r,\\
 Tv_m&=\tau_m v_m,
 \qquad \tau_m=2\cos\frac{\pi m}{M}.
 \end{aligned}
\end{equation}
These vectors form an orthonormal eigenbasis of $T$.
Since $M=2r+1$, the eigenvalues $\tau_m$ are positive for $1\le m\le r$ and negative for $r+1\le m\le2r$; none is zero.

Here $Q^{(2r)}=[\langle c_u^\dagger c_v\rangle]_{u,v=1}^{2r}$ denotes the full $2r\times2r$ correlation matrix of the open XX chain, whose entries are given by Eq.~\eqref{app:wen-xx-kernels} with $N_{\mathrm{XX}}=2r$.
To express this matrix in terms of the eigenvectors $v_m$, use
$2\sin x\sin y=\cos(x-y)-\cos(x+y)$ and the identity
\begin{equation}
 \sum_{m=1}^{r}\cos(m\theta)
 =\frac{\sin(M\theta/2)}{2\sin(\theta/2)}-\frac12.
\end{equation}
Applying these identities with $\theta=\pi(u-v)/M$ and $\theta=\pi(u+v)/M$ shows that $\sum_{m=1}^{r}(v_m)_u(v_m)_v$ equals the expression in Eq.~\eqref{app:wen-xx-kernels} for every $1\le u,v\le2r$, with the value at $u=v$ obtained by taking the limit.
We therefore obtain
\begin{equation}
 \begin{aligned}
 Q^{(2r)}&=\sum_{m=1}^{r}v_m v_m^\top,\\
 Q^{(2r)}_{uv}&=\frac2M\sum_{m=1}^{r}
 \sin\frac{\pi m u}{M}\sin\frac{\pi m v}{M}.
 \end{aligned}
\end{equation}

Since the vectors $v_m$ are orthonormal, $v_m^\top v_k=1$ when $m=k$ and $v_m^\top v_k=0$ otherwise.
Thus, for every $1\le k\le2r$,
\begin{equation}
 \begin{aligned}
 Q^{(2r)}v_k
 &=\sum_{m=1}^{r}v_m\bigl(v_m^\top v_k\bigr)\\
 &=\begin{cases}
 v_k,&1\le k\le r,\\
 0,&r+1\le k\le2r.
 \end{cases}
 \end{aligned}
\end{equation}
For $k\le r$, only the term $m=k$ remains in the sum; for $k>r$, every inner product in the sum is zero.
The first case corresponds to $\tau_k>0$ and the second to $\tau_k<0$.
Consequently, $(2Q^{(2r)}-I)v_k=\operatorname{sgn}(\tau_k)v_k$ for every $k$.
Since the $v_k$ form a complete eigenbasis of $T$, this is exactly the defining action of the matrix sign function, and hence
\begin{equation}
 \operatorname{sgn}(T)=2Q^{(2r)}-I.
\end{equation}
Since $i\mathsf A=V(-2T)V^\dagger$, its eigenvectors are $Vv_m$ with eigenvalues $-2\tau_m$.
Multiplication by $-2$ reverses each eigenvalue's sign, so
\begin{equation}
 \begin{aligned}
 \Gamma&=i\operatorname{sgn}(i\mathsf A)\\
 &=iV\operatorname{sgn}(-2T)V^\dagger\\
 &=-iV\bigl(2Q^{(2r)}-I\bigr)V^\dagger.
 \end{aligned}
 \label{app:wen-allorder-majorana-kernel}
\end{equation}

Since $V$ is diagonal with $V_{uu}=i^{u-1}$, Eq.~\eqref{app:wen-allorder-majorana-kernel} gives each matrix entry as
\begin{equation}
 \Gamma_{uv}=-i\,i^{u-v}\bigl(2Q^{(2r)}_{uv}-\delta_{uv}\bigr),
\end{equation}
where $\delta_{uv}=1$ for $u=v$ and $\delta_{uv}=0$ otherwise.
For $u\ne v$, the factor $-i\,i^{u-v}$ has absolute value one, so
\begin{equation}
 |\Gamma_{uv}|=2|Q^{(2r)}_{uv}|.
\end{equation}
If the distinct indices $u,v$ are both even or both odd, the numerators $\sin[\pi(u-v)/2]$ and $\sin[\pi(u+v)/2]$ in Eq.~\eqref{app:wen-xx-kernels} both vanish.
Thus $Q^{(2r)}_{uv}=0$ and hence $\Gamma_{uv}=0$.
On the diagonal, $Q^{(2r)}_{uu}=1/2$ gives $\Gamma_{uu}=0$ as well.
Therefore
\begin{equation}
 \Gamma_{uv}=0\qquad\text{if $u$ and $v$ have the same parity}.
 \label{app:wen-allorder-parity-zero}
\end{equation}

The Majorana definitions in Eq.~\eqref{app:wen-allorder-majoranas} give $B_j=-i\gamma_{2j}\gamma_{2j+1}$, so the definition of $\Gamma$ implies $\langle B_j\rangle=-\Gamma_{2j,2j+1}$.
For $u=2j$ and $v=2j+1$, Eq.~\eqref{app:wen-allorder-majorana-kernel} gives $\Gamma_{2j,2j+1}=-2Q^{(2r)}_{2j,2j+1}$, since the phase factor is $-i\,i^{u-v}=-i\,i^{-1}=-1$.
Set $t=\pi/(2M)$ and substitute these indices into Eq.~\eqref{app:wen-xx-kernels}.
Since $u-v=-1$ and $u+v=4j+1$, we obtain
\begin{equation}
 \begin{aligned}
 f_{r,j}:=\langle B_j\rangle
 &=2Q^{(2r)}_{2j,2j+1}\\
 &=\frac1M\left[
 \frac{\sin(-\pi/2)}{\sin(-t)}
 -\frac{\sin[(4j+1)\pi/2]}{\sin[(4j+1)t]}
 \right]\\
 &=\frac{\csc t-\csc[(4j+1)t]}{M}.
 \end{aligned}
 \label{app:wen-allorder-bond-exact}
\end{equation}
In the last line, we used $\sin(-\pi/2)=-1$, $\sin[(4j+1)\pi/2]=1$, and $\csc x=1/\sin x$.
For every bond, $r\ge2$ and $0<t\le\pi/10$.
Since $(4j+1)t\in[5t,\pi-5t]$, we have $\csc[(4j+1)t]\le\csc(5t)$.
Using $\sin t\le t$ and $\sin(5t)\ge10t/\pi$ therefore gives
\begin{equation}
 \begin{aligned}
 \langle B_j\rangle
 &\ge\frac{\csc t-\csc(5t)}{M}\\
 &\ge\frac2\pi-\frac15.
 \end{aligned}
\end{equation}
This proves Eq.~\eqref{app:wen-allorder-bond-mean}.

To bound the covariances between $B_j$ and $B_\ell$ with $1\le j,\ell<r$ and $j\ne\ell$, first consider the matrix entries $\Gamma_{uv}$ with $1\le u,v\le2r$ and $u\ne v$.
Set $d_{uv}=|u-v|$ and $w=\min(u+v,2M-u-v)$.
Both terms in this minimum are at least $|u-v|$, since $u,v\ge1$ and $\max(u,v)\le2r=M-1<M$; hence $w\ge d_{uv}$.
Applying $\sin[\pi x/(2M)]\ge x/M$ for $0\le x\le M$ to Eq.~\eqref{app:wen-xx-kernels} gives
\begin{equation}
 \begin{aligned}
 |Q^{(2r)}_{uv}|&\le\frac1{2d_{uv}}+\frac1{2w}\le\frac1{d_{uv}},\\
 |\Gamma_{uv}|&\le\frac2{|u-v|}.
 \end{aligned}
 \label{app:wen-allorder-kernel-decay}
\end{equation}

Because $H_r^I$ contains only products of two Majorana operators, its unique ground state obeys Wick's theorem, which expresses a four-Majorana expectation as a sum of three products of two-point expectations~\cite{bravyi_fermionic_linear_optics_2005}.
For $j\ne\ell$, using $B_j=-i\gamma_{2j}\gamma_{2j+1}$ and $\Gamma_{uv}=i\langle\gamma_u\gamma_v\rangle$ for $u\ne v$, this expansion gives
\begin{equation}
 \begin{aligned}
 \langle B_jB_\ell\rangle
 &=\Gamma_{2j,2j+1}\Gamma_{2\ell,2\ell+1}\\
 &\quad-\Gamma_{2j,2\ell}\Gamma_{2j+1,2\ell+1}\\
 &\quad+\Gamma_{2j,2\ell+1}\Gamma_{2j+1,2\ell}.
 \end{aligned}
\end{equation}
Since $\langle B_j\rangle=-\Gamma_{2j,2j+1}$ and $\langle B_\ell\rangle=-\Gamma_{2\ell,2\ell+1}$, the first term is exactly $\langle B_j\rangle\langle B_\ell\rangle$.
Subtracting this term yields
\begin{equation}
 \begin{aligned}
 \operatorname{Cov}(B_j,B_\ell)
 &=\Gamma_{2j,2\ell+1}\Gamma_{2j+1,2\ell}\\
 &\quad-\Gamma_{2j,2\ell}\Gamma_{2j+1,2\ell+1}.
 \end{aligned}
\end{equation}
The indices $2j,2\ell$ are both even and $2j+1,2\ell+1$ are both odd, so Eq.~\eqref{app:wen-allorder-parity-zero} gives $\Gamma_{2j,2\ell}=\Gamma_{2j+1,2\ell+1}=0$.
The second term therefore vanishes.
Taking absolute values and applying Eq.~\eqref{app:wen-allorder-kernel-decay} to the remaining two factors gives
\begin{equation}
 \begin{aligned}
 |\operatorname{Cov}(B_j,B_\ell)|
 &=|\Gamma_{2j,2\ell+1}\Gamma_{2j+1,2\ell}|\\
 &\le\frac4{|2(j-\ell)-1|\,|2(j-\ell)+1|}\\
 &=\frac4{4|j-\ell|^2-1}.
 \end{aligned}
\end{equation}
Summing over bonds on either side and using $\sum_{\ell\ge1}4/(4\ell^2-1)=2$ proves the summed bound in Eq.~\eqref{app:wen-allorder-bond-covariance}.
\end{proof}

\begin{lemma}[Bell tests across balanced cuts]
\label{app:lem-wen-bell-packing}
Let $L\ge16$, let $A$ be any set of $\lfloor L^2/2\rfloor$ physical sites, and let $B=A^c$.
There exist $k$ pairs $(p_i,q_i)$ of adjacent plaquettes, indexed by $1\le i\le k$, with the following properties.
In each pair, the two plaquettes share an edge with one endpoint in $A$ and the other in $B$, as illustrated in Fig.~\ref{fig:wen-decoder}(a).
Each pair is supported on six sites, and the supports of different pairs are disjoint.
The number of pairs satisfies
\begin{equation}
 k\ge\frac{L-2}{384}\ge\frac L{768}.
 \label{app:wen-allorder-packing}
\end{equation}
For each pair, define the projector
\begin{equation}
 \mathcal B_i=\frac{(I+F_{p_i})(I+F_{q_i})}{4}.
 \label{app:wen-bell-projector}
\end{equation}
There exist Clifford unitaries $U_A$ on $A$ and $U_B$ on $B$ such that, for every $1\le i\le k$,
\begin{equation}
 \begin{aligned}
 &(U_A\otimes U_B)\mathcal B_i(U_A\otimes U_B)^\dagger\\
 &\qquad=|\Phi^+\rangle\langle\Phi^+|_{A_iB_i}\otimes I_{\rm rest}.
 \end{aligned}
 \label{app:wen-bell-canonical}
\end{equation}
Here $|\Phi^+\rangle=(|00\rangle+|11\rangle)/\sqrt2$, and $I_{\rm rest}$ is the identity on the remaining qubits.
The encoded qubits $A_i$ in $A$ and $B_i$ in $B$ are distinct for different $i$.
Since the two unitaries act separately on $A$ and $B$, they preserve Schmidt rank across $A|B$.
\end{lemma}

\begin{proof}
We first show that the inner $(L-2)\times(L-2)$ square contains at least $(L-2)/4$ edges with one endpoint in $A$ and the other in $B$.
Let $S$ be the set of sites in this inner square and write $m=L-2$.
The outer boundary contains $4L-4$ sites, while both $A$ and $B$ contain at least $\lfloor L^2/2\rfloor$ sites.
Thus
\begin{equation}
 \begin{aligned}
 |X\cap S|&\ge\left\lfloor\frac{L^2}{2}\right\rfloor-(4L-4)\\
 &\ge\frac{m^2}{4},\qquad X\in\{A,B\},
 \end{aligned}
\end{equation}
where the last inequality uses $L\ge16$.
Call an inner row mixed if it contains sites from both $A$ and $B$, and let $s$ be the number of mixed rows.

If $s\ge m/4$, each mixed row contains two adjacent sites belonging to different sets, and hence a horizontal edge crossing $A|B$.
Different rows give different edges, so there are at least $m/4$ horizontal crossing edges.

If $s<m/4$, the mixed rows contain only $sm<m^2/4$ sites in total.
Since $|A\cap S|\ge m^2/4$, at least one site of $A$ lies in a row that is not mixed; that row must lie entirely in $A$.
The same argument gives a row lying entirely in $B$.
In each of the $m$ columns, the vertical path between these two rows starts in $A$ and ends in $B$, so it contains at least one edge crossing $A|B$.
These edges lie in different columns and are therefore distinct, giving at least $m$ vertical crossing edges.
In either case, the inner square contains at least $m/4$ crossing edges.

We next show that these crossing edges yield at least $m/384$ plaquette pairs with mutually disjoint supports.
Each crossing edge $e$ in the inner square is shared by two plaquettes $p(e),q(e)$, which form a candidate pair supported on six sites.
Let $N\ge m/4$ be the number of candidate pairs.
Repeatedly select any remaining candidate and remove it, together with all candidates whose supports intersect its support.
Continue until no candidates remain.
The $k$ selected pairs then have mutually disjoint supports.

To bound $k$, fix a site $x$.
If a candidate support contains $x$, its shared edge must be an edge of a plaquette containing $x$.
There are at most four such plaquettes, each with four edges, so $x$ belongs to at most $4\times4=16$ candidate supports.
Each selected support contains six sites, so each selection removes at most $6\times16=96$ candidates, including the selected candidate itself.
Since all $N$ candidates have been removed after $k$ selections, $N\le96k$, and hence
\begin{equation}
 k\ge\frac{N}{96}\ge\frac{m}{384}
 =\frac{L-2}{384}\ge\frac{L}{768}.
\end{equation}
This proves Eq.~\eqref{app:wen-allorder-packing}.

It remains to prove the Bell-projector form in Eq.~\eqref{app:wen-bell-canonical} using unitaries acting separately on $A$ and $B$.
For each selected pair, write
\begin{equation}
 F_{p_i}=F_{p_i}^{A}\otimes F_{p_i}^{B},
 \qquad
 F_{q_i}=F_{q_i}^{A}\otimes F_{q_i}^{B},
\end{equation}
where $F_{p_i}^{A}$ is the product of the Pauli factors of $F_{p_i}$ on sites in $A$, and the other factors are defined similarly.
The two plaquettes overlap only at the endpoints of their shared edge.
By Eq.~\eqref{app:wen-plaquette-operator}, one plaquette operator acts as $X$ and the other as $Z$ at each endpoint.
Since $XZ=-ZX$, exchanging the order of the two plaquette operators produces one minus sign at each endpoint.
These signs cancel on the full Hilbert space, so $F_{p_i}$ and $F_{q_i}$ commute.
However, each side of the cut contains exactly one shared endpoint and therefore contributes exactly one minus sign.
Thus the operators restricted to each side anticommute:
\begin{equation}
 \{F_{p_i}^{A},F_{q_i}^{A}\}=0,
 \qquad
 \{F_{p_i}^{B},F_{q_i}^{B}\}=0.
 \label{app:wen-bell-local-anticommutation}
\end{equation}

A Clifford unitary can simultaneously map any two anticommuting Hermitian Pauli operators to $X$ and $Z$ on a single qubit, with identity on the remaining qubits.
Apply this fact separately to the two operators on $A$ and to the two operators on $B$, denoting the resulting qubits by $A_i$ and $B_i$.
Each Clifford can be chosen to act only on the sites of the selected pair in its respective side.
Since different pairs have disjoint supports, their Clifford transformations act on disjoint sets of sites and can be combined into unitaries $U_A$ and $U_B$.
Under conjugation by $U_A\otimes U_B$, all pairs therefore satisfy
\begin{equation}
 \begin{aligned}
 F_{p_i}&\longmapsto X_{A_i}X_{B_i}\otimes I_{\rm rest},\\
 F_{q_i}&\longmapsto Z_{A_i}Z_{B_i}\otimes I_{\rm rest}.
 \end{aligned}
\end{equation}
Substituting these expressions into Eq.~\eqref{app:wen-bell-projector} gives
\begin{equation}
 \begin{aligned}
 \mathcal B_i
 &\longmapsto\frac{(I+X_{A_i}X_{B_i})(I+Z_{A_i}Z_{B_i})}{4}
   \otimes I_{\rm rest}\\
 &=|\Phi^+\rangle\langle\Phi^+|_{A_iB_i}\otimes I_{\rm rest}.
 \end{aligned}
\end{equation}
The last equality follows because $|\Phi^+\rangle$ spans the common $+1$ eigenspace of $X_{A_i}X_{B_i}$ and $Z_{A_i}Z_{B_i}$.
This proves Eq.~\eqref{app:wen-bell-canonical}.
The unitary $U_A\otimes U_B$ changes the basis separately on each side, preserving the Schmidt coefficients and hence the Schmidt rank across $A|B$.
\end{proof}

For each plaquette pair $(p_i,q_i)$ in Lemma~\ref{app:lem-wen-bell-packing}, jointly measure the commuting plaquette operators $F_{p_i}$ and $F_{q_i}$, each with outcomes $\pm1$.
The test succeeds if both outcomes are $+1$ and fails otherwise.
The projector onto this joint $+1$ eigenspace is $\mathcal B_i$ in Eq.~\eqref{app:wen-bell-projector}; measuring $\mathcal B_i$ therefore returns $1$ for success and $0$ for failure.
We call this a Bell test because Eq.~\eqref{app:wen-bell-canonical} maps its success projector, by Clifford transformations acting separately on $A$ and $B$, to the Bell-state projector $|\Phi^+\rangle\langle\Phi^+|_{A_iB_i}\otimes I_{\rm rest}$.

\begin{lemma}[Bell-test probability bounds]
\label{app:lem-wen-bell-probabilities}
Let $\mathcal B_1,\ldots,\mathcal B_k$ be the plaquette-pair projectors of Lemma~\ref{app:lem-wen-bell-packing} for a cut $A|B$.
Since the projectors commute, the tests can be measured jointly, and the measurement outcome of
\begin{equation}
 \mathcal Q=\sum_{i=1}^k\mathcal B_i
\end{equation}
is the total number of successful tests.

In the Wen ground state, each individual test succeeds with probability at least $p_0=(2/5+1/\pi)^2>1/2$.
Fix a threshold fraction $p_{\mathrm B}$ with $1/2<p_{\mathrm B}<p_0$ and define
\begin{equation}
 R_{p_{\mathrm B}}=\mathbf1_{\{\mathcal Q\ge p_{\mathrm B}k\}}.
\end{equation}
This projector selects the subspace in which at least $\lceil p_{\mathrm B}k\rceil$ tests succeed.
For any normalized pure state $|\psi\rangle$, the expectation $\langle R_{p_{\mathrm B}}\rangle_\psi=\langle\psi|R_{p_{\mathrm B}}|\psi\rangle$ is the probability that at least $\lceil p_{\mathrm B}k\rceil$ of the $k$ Bell tests succeed.

For the Wen ground state $|\Omega_L\rangle$, this probability satisfies
\begin{equation}
 \begin{aligned}
 \langle R_{p_{\mathrm B}}\rangle_{\Omega_L}&\ge1-\delta_k,\\
 \delta_k&=\frac9{4k(p_0-p_{\mathrm B})^2}.
 \end{aligned}
 \label{app:wen-bell-concentration}
\end{equation}
For every normalized pure state $|\psi\rangle$ of Schmidt rank at most $D$ across the same cut $A|B$, the probability of reaching the same threshold satisfies
\begin{equation}
 \langle R_{p_{\mathrm B}}\rangle_\psi\le D e^{-k\gamma_{p_{\mathrm B}}},
 \label{app:wen-bell-rank-bound}
\end{equation}
where
\begin{equation}
 \begin{aligned}
 \gamma_{p_{\mathrm B}}&=p_{\mathrm B}\ln(2p_{\mathrm B})\\
 &\quad+(1-p_{\mathrm B})\ln[2(1-p_{\mathrm B})]>0.
 \end{aligned}
\end{equation}
\end{lemma}

\begin{proof}
We first estimate the success probability of the Bell tests in the Wen ground state using Eq.~\eqref{app:wen-ground-decoder}.
Let $B_{p_i}=C^\dagger F_{p_i}C$ and $B_{q_i}=C^\dagger F_{q_i}C$ be the corresponding Ising bond operators.
By Eq.~\eqref{app:wen-bond-conjugation}, these operators act on two distinct neighboring chains.
Write $f_{p_i}=\langle B_{p_i}\rangle_{\Phi_L}$ and $f_{q_i}=\langle B_{q_i}\rangle_{\Phi_L}$.
Using the product form of $|\Phi_L\rangle$ in Eq.~\eqref{app:wen-ground-decoder} and the bond expectation bound in Eq.~\eqref{app:wen-allorder-bond-mean}, we obtain
\begin{equation}
 \begin{aligned}
 \langle \mathcal B_i\rangle_{\Omega_L}
 &=\frac14\langle(I+F_{p_i})(I+F_{q_i})\rangle_{\Omega_L}\\
 &=\frac14\langle(I+B_{p_i})(I+B_{q_i})\rangle_{\Phi_L}\\
 &=\frac14\langle I+B_{p_i}\rangle_{\Phi_L}
   \langle I+B_{q_i}\rangle_{\Phi_L}\\
 &=\frac{(1+f_{p_i})(1+f_{q_i})}{4}\\
 &\ge\frac14\left(1+\frac2\pi-\frac15\right)^2\\
 &=\left(\frac25+\frac1\pi\right)^2\\
 &=p_0>\frac12.
 \end{aligned}
 \label{app:wen-bell-mean}
\end{equation}

Disjoint supports do not imply independent outcomes in the target state: two tests can involve bonds in the same chain.
Thus, for distinct tests $i\ne s$, we may have
\begin{equation}
 \langle\mathcal B_i\mathcal B_s\rangle_{\Omega_L}
 \ne
 \langle\mathcal B_i\rangle_{\Omega_L}
 \langle\mathcal B_s\rangle_{\Omega_L}.
\end{equation}
To bound these correlations, let $S_i$ be the set of labels of the two Ising chains involved in test $i$.
For each $a\in S_i$, let $B_{i,a}$ denote the bond operator from test $i$ acting on chain $a$, and set $Y_{i,a}=I+B_{i,a}$.
Thus $B_{p_i}$ and $B_{q_i}$ are now indexed by the chains on which they act.
The transformed projector is
\begin{equation}
 \begin{aligned}
 \widetilde{\mathcal B}_i&:=C^\dagger\mathcal B_iC\\
 &=\frac14\prod_{a\in S_i}(I+B_{i,a})
 =\frac14\prod_{a\in S_i}Y_{i,a}.
 \end{aligned}
\end{equation}
If $S_i\cap S_s=\varnothing$, the two transformed projectors act on disjoint sets of chains.
Since $|\Phi_L\rangle=\bigotimes_{a=2}^{2L}|\phi_a\rangle$ is the tensor product of the ground states of all Ising chains, as given in Eq.~\eqref{app:wen-ground-decoder}, their joint expectation factorizes.
Using $|\Omega_L\rangle=C|\Phi_L\rangle$, we obtain
\begin{equation}
 \begin{aligned}
 \langle\mathcal B_i\mathcal B_s\rangle_{\Omega_L}
 &=\langle\widetilde{\mathcal B}_i\widetilde{\mathcal B}_s\rangle_{\Phi_L}\\
 &=\langle\widetilde{\mathcal B}_i\rangle_{\Phi_L}
   \langle\widetilde{\mathcal B}_s\rangle_{\Phi_L}\\
 &=\langle\mathcal B_i\rangle_{\Omega_L}
   \langle\mathcal B_s\rangle_{\Omega_L}.
 \end{aligned}
\end{equation}
Hence $\operatorname{Cov}_{\Omega_L}(\mathcal B_i,\mathcal B_s)=0$ whenever $S_i\cap S_s=\varnothing$.

When $S_i\cap S_s\ne\varnothing$, we will show that
\begin{equation}
  |\operatorname{Cov}_{\Omega_L}(\mathcal B_i,\mathcal B_s)| 
  \le\frac14\sum_{a\in S_i\cap S_s}|\operatorname{Cov}_{\phi_a}(B_{i,a},B_{s,a})|.
 \label{app:wen-bell-covariance}
\end{equation}
Each $B_{i,a}$ has eigenvalues $\pm1$, so $0\le Y_{i,a}\le2I$ and $0\le\langle Y_{i,a}\rangle_{\phi_a}\le2$.
Adding the identity does not change the covariance, hence
\begin{equation}
 \operatorname{Cov}_{\phi_a}(Y_{i,a},Y_{s,a})
 =\operatorname{Cov}_{\phi_a}(B_{i,a},B_{s,a}).
\end{equation}
Since each test involves exactly two chains, there are two cases to consider.

First suppose $S_i\cap S_s=\{a\}$.
Write $S_i=\{a,b\}$ and $S_s=\{a,c\}$, where $a,b,c$ are distinct.
Then $\widetilde{\mathcal B}_i=Y_{i,a}Y_{i,b}/4$ and $\widetilde{\mathcal B}_s=Y_{s,a}Y_{s,c}/4$.
Using $|\Omega_L\rangle=C|\Phi_L\rangle$, the joint expectation is
\begin{equation}
 \begin{aligned}
 &\langle\mathcal B_i\mathcal B_s\rangle_{\Omega_L}\\
 &\quad=\langle\widetilde{\mathcal B}_i\widetilde{\mathcal B}_s\rangle_{\Phi_L}\\
 &\quad=\frac1{16}\langle Y_{i,a}Y_{i,b}Y_{s,a}Y_{s,c}\rangle_{\Phi_L}\\
 &\quad=\frac1{16}\langle Y_{i,a}Y_{s,a}\rangle_{\phi_a}
   \langle Y_{i,b}\rangle_{\phi_b}
   \langle Y_{s,c}\rangle_{\phi_c}.
 \end{aligned}
\end{equation}
The last equality groups operators by chain and uses that $|\Phi_L\rangle$ is the tensor product of the ground states of all Ising chains.
The individual expectations factor in the same way:
\begin{equation}
 \begin{aligned}
 \langle\mathcal B_i\rangle_{\Omega_L}
 &=\frac14\langle Y_{i,a}\rangle_{\phi_a}
   \langle Y_{i,b}\rangle_{\phi_b},\\
 \langle\mathcal B_s\rangle_{\Omega_L}
 &=\frac14\langle Y_{s,a}\rangle_{\phi_a}
   \langle Y_{s,c}\rangle_{\phi_c}.
 \end{aligned}
\end{equation}
Subtracting the product of these two means from the joint expectation gives
\begin{equation}
 \begin{aligned}
 &\operatorname{Cov}_{\Omega_L}(\mathcal B_i,\mathcal B_s)\\
 &\quad=\langle\mathcal B_i\mathcal B_s\rangle_{\Omega_L}
   -\langle\mathcal B_i\rangle_{\Omega_L}
    \langle\mathcal B_s\rangle_{\Omega_L}\\
 &\quad=\frac1{16}\Bigl[\langle Y_{i,a}Y_{s,a}\rangle_{\phi_a}
   -\langle Y_{i,a}\rangle_{\phi_a}
    \langle Y_{s,a}\rangle_{\phi_a}\Bigr]\\
 &\qquad\quad\times\langle Y_{i,b}\rangle_{\phi_b}
   \langle Y_{s,c}\rangle_{\phi_c}\\
 &\quad=\frac1{16}\operatorname{Cov}_{\phi_a}(B_{i,a},B_{s,a})\\
 &\qquad\quad\times\langle Y_{i,b}\rangle_{\phi_b}
   \langle Y_{s,c}\rangle_{\phi_c}.
 \end{aligned}
\end{equation}
Here the last equality again uses $Y_{i,a}=I+B_{i,a}$ and the invariance of covariance under adding the identity.
Since $0\le\langle Y_{i,b}\rangle_{\phi_b}\le2$ and $0\le\langle Y_{s,c}\rangle_{\phi_c}\le2$, we obtain
\begin{equation}
 \begin{aligned}
 &|\operatorname{Cov}_{\Omega_L}(\mathcal B_i,\mathcal B_s)|\\
 &\quad\le\frac{2\times2}{16}
   |\operatorname{Cov}_{\phi_a}(B_{i,a},B_{s,a})|\\
 &\quad=\frac14|\operatorname{Cov}_{\phi_a}(B_{i,a},B_{s,a})|.
 \end{aligned}
\end{equation}

Next suppose $S_i\cap S_s=\{a,b\}$, so $S_i=S_s=\{a,b\}$.
Then $\widetilde{\mathcal B}_i=Y_{i,a}Y_{i,b}/4$ and $\widetilde{\mathcal B}_s=Y_{s,a}Y_{s,b}/4$.
Using $|\Omega_L\rangle=C|\Phi_L\rangle$, the joint expectation is
\begin{equation}
 \begin{aligned}
 &\langle\mathcal B_i\mathcal B_s\rangle_{\Omega_L}\\
 &\quad=\langle\widetilde{\mathcal B}_i\widetilde{\mathcal B}_s\rangle_{\Phi_L}\\
 &\quad=\frac1{16}\langle Y_{i,a}Y_{i,b}Y_{s,a}Y_{s,b}\rangle_{\Phi_L}\\
 &\quad=\frac1{16}\langle Y_{i,a}Y_{s,a}\rangle_{\phi_a}
   \langle Y_{i,b}Y_{s,b}\rangle_{\phi_b}.
 \end{aligned}
\end{equation}
The individual expectations are
\begin{equation}
 \begin{aligned}
 \langle\mathcal B_i\rangle_{\Omega_L}
 &=\frac14\langle Y_{i,a}\rangle_{\phi_a}
   \langle Y_{i,b}\rangle_{\phi_b},\\
 \langle\mathcal B_s\rangle_{\Omega_L}
 &=\frac14\langle Y_{s,a}\rangle_{\phi_a}
   \langle Y_{s,b}\rangle_{\phi_b}.
 \end{aligned}
\end{equation}
For each $t\in\{a,b\}$, define
\begin{equation}
 \begin{aligned}
 u_t&=\langle Y_{i,t}Y_{s,t}\rangle_{\phi_t},\\
 v_t&=\langle Y_{i,t}\rangle_{\phi_t}
       \langle Y_{s,t}\rangle_{\phi_t}.
 \end{aligned}
\end{equation}
Subtracting the product of the individual expectations from the joint expectation therefore gives
\begin{equation}
 \begin{aligned}
 &\operatorname{Cov}_{\Omega_L}(\mathcal B_i,\mathcal B_s)\\
 &\quad=\langle\mathcal B_i\mathcal B_s\rangle_{\Omega_L}
   -\langle\mathcal B_i\rangle_{\Omega_L}
    \langle\mathcal B_s\rangle_{\Omega_L}\\
 &\quad=\frac{u_a u_b}{16}-\frac{v_a v_b}{16}\\
 &\quad=\frac1{16}(u_a u_b-v_a v_b).
 \end{aligned}
\end{equation}

For each $t\in\{a,b\}$, the bond operators from tests $i$ and $s$ have the form
\begin{equation}
 \begin{aligned}
 B_{i,t}&=X_{t,j}X_{t,j+1},\\
 B_{s,t}&=X_{t,\ell}X_{t,\ell+1},
 \end{aligned}
\end{equation}
where $j,j+1$ and $\ell,\ell+1$ are the respective pairs of neighboring sites on chain $t$, as in Eq.~\eqref{app:wen-decoded-hamiltonian}.
The two bond operators commute: $[B_{i,t},B_{s,t}]=0$.
Thus $Y_{i,t}$ and $Y_{s,t}$ can be diagonalized simultaneously.
Since each has eigenvalues $0$ or $2$, their product satisfies $0\le Y_{i,t}Y_{s,t}\le4I$.
Consequently,
\begin{equation}
 \begin{aligned}
 0\le u_t
 &=\langle Y_{i,t}Y_{s,t}\rangle_{\phi_t}\le4,\\
 0\le v_t
 &=\langle Y_{i,t}\rangle_{\phi_t}
   \langle Y_{s,t}\rangle_{\phi_t}
 \le2\times2=4.
 \end{aligned}
\end{equation}
For each chain, the difference $u_t-v_t$ is the covariance of the two $Y$ operators.
Adding the identity does not change this covariance, so
\begin{equation}
 \begin{aligned}
 u_t-v_t
 &=\langle Y_{i,t}Y_{s,t}\rangle_{\phi_t}
   -\langle Y_{i,t}\rangle_{\phi_t}
    \langle Y_{s,t}\rangle_{\phi_t}\\
 &=\operatorname{Cov}_{\phi_t}(Y_{i,t},Y_{s,t})\\
 &=\operatorname{Cov}_{\phi_t}(B_{i,t},B_{s,t}).
 \end{aligned}
\end{equation}
Expanding the difference of products, applying the triangle inequality, and using $0\le u_b\le4$ and $0\le v_a\le4$, we obtain
\begin{equation}
 \begin{aligned}
 &|\operatorname{Cov}_{\Omega_L}(\mathcal B_i,\mathcal B_s)|\\
 &\quad=\frac1{16}|u_a u_b-v_a v_b|\\
 &\quad=\frac1{16}|(u_a-v_a)u_b+v_a(u_b-v_b)|\\
 &\quad\le\frac1{16}\bigl(|u_a-v_a|\,|u_b|
   +|v_a|\,|u_b-v_b|\bigr)\\
 &\quad\le\frac4{16}\bigl(|u_a-v_a|+|u_b-v_b|\bigr)\\
 &\quad=\frac14\sum_{t\in\{a,b\}}
   |\operatorname{Cov}_{\phi_t}(B_{i,t},B_{s,t})|.
 \end{aligned}
\end{equation}
These two cases prove Eq.~\eqref{app:wen-bell-covariance}.

The disjoint physical supports ensure that no plaquette occurs in two tests.
By Eq.~\eqref{app:wen-bond-conjugation}, conjugation by $C$ maps distinct plaquettes to distinct Ising bond operators $X_{a,j}X_{a,j+1}$.
Thus, on each chain $a$, each such bond operator can occur as $B_{i,a}$ in at most one test $i$.
Fix a test $i$ and a chain $a\in S_i$.
The operators $B_{s,a}$ with $s\ne i$ and $a\in S_s$ are distinct from one another and from $B_{i,a}$.
They therefore form a subset of the other bonds on chain $a$, so Eq.~\eqref{app:wen-allorder-bond-covariance} gives
\begin{equation}
 \sum_{\substack{s\ne i\\a\in S_s}}
 |\operatorname{Cov}_{\phi_a}(B_{i,a},B_{s,a})|\le4.
\end{equation}
Combining Eq.~\eqref{app:wen-bell-covariance} with the vanishing covariance when $S_i\cap S_s=\varnothing$, we can sum over all $s\ne i$.
Rearranging the sum by chain and using $|S_i|=2$, we obtain
\begin{equation}
 \begin{aligned}
 &\sum_{s\ne i}|\operatorname{Cov}_{\Omega_L}(\mathcal B_i,\mathcal B_s)|\\
 &\quad\le\frac14\sum_{s\ne i}\sum_{a\in S_i\cap S_s}
   |\operatorname{Cov}_{\phi_a}(B_{i,a},B_{s,a})|\\
 &\quad=\frac14\sum_{a\in S_i}\sum_{\substack{s\ne i\\a\in S_s}}
   |\operatorname{Cov}_{\phi_a}(B_{i,a},B_{s,a})|\\
 &\quad\le\frac14\sum_{a\in S_i}4\\
 &\quad=\frac14\times2\times4=2.
 \end{aligned}
\end{equation}
Since each $\mathcal B_i$ is a projector, $\mathcal B_i^2=\mathcal B_i$ and $\mu_i:=\langle\mathcal B_i\rangle_{\Omega_L}\in[0,1]$.
Its variance therefore satisfies
\begin{equation}
 \begin{aligned}
 \operatorname{Var}_{\Omega_L}\mathcal B_i
 &=\langle\mathcal B_i^2\rangle_{\Omega_L}
   -\langle\mathcal B_i\rangle_{\Omega_L}^2\\
 &=\mu_i-\mu_i^2\\
 &=\frac14-\left(\mu_i-\frac12\right)^2
 \le\frac14.
 \end{aligned}
\end{equation}
Expanding the variance of $\mathcal Q=\sum_{i=1}^k\mathcal B_i$ and using the preceding bound on the sum of absolute covariances gives
\begin{equation}
 \begin{aligned}
 \operatorname{Var}_{\Omega_L}\mathcal Q&=\sum_{i=1}^k\operatorname{Var}_{\Omega_L}\mathcal B_i+\sum_{i=1}^k\sum_{s\ne i}
   \operatorname{Cov}_{\Omega_L}(\mathcal B_i,\mathcal B_s)\\
 &\quad\le\sum_{i=1}^k\Bigl[\frac14+\sum_{s\ne i}
   |\operatorname{Cov}_{\Omega_L}(\mathcal B_i,\mathcal B_s)|\Bigr]\\
 &\quad\le\sum_{i=1}^k\left(\frac14+2\right)
 =\frac94 k.
 \end{aligned}
 \label{app:wen-bell-variance}
\end{equation}
Let $Q\in\{0,1,\ldots,k\}$ denote the outcome of measuring $\mathcal Q$ in the Wen ground state $|\Omega_L\rangle$.
By Eq.~\eqref{app:wen-bell-mean}, its mean satisfies
\begin{equation}
 \mu:=\langle\mathcal Q\rangle_{\Omega_L}
 =\sum_{i=1}^k\langle\mathcal B_i\rangle_{\Omega_L}
 \ge p_0k.
\end{equation}
Its variance is $\operatorname{Var}_{\Omega_L}\mathcal Q$.
The threshold test fails precisely when $Q<p_{\mathrm B}k$.
On this event,
\begin{equation}
 \mu-Q>\mu-p_{\mathrm B}k
 \ge(p_0-p_{\mathrm B})k>0.
\end{equation}
Thus failure implies a deviation from the mean of at least $(p_0-p_{\mathrm B})k$.
Applying Chebyshev's inequality to the measurement outcomes and then using Eq.~\eqref{app:wen-bell-variance}, we obtain
\begin{equation}
 \begin{aligned}
 1-\langle R_{p_{\mathrm B}}\rangle_{\Omega_L}
 &=\Pr_{\Omega_L}(Q<p_{\mathrm B}k)\\
 &\le\Pr_{\Omega_L}\bigl(|Q-\mu|\ge(p_0-p_{\mathrm B})k\bigr)\\
 &\le\frac{\operatorname{Var}_{\Omega_L}\mathcal Q}
              {(p_0-p_{\mathrm B})^2k^2}\\
 &\le\frac{9k/4}{(p_0-p_{\mathrm B})^2k^2}\\
 &=\frac9{4k(p_0-p_{\mathrm B})^2}
 =\delta_k.
 \end{aligned}
\end{equation}
Consequently,
\begin{equation}
 \langle R_{p_{\mathrm B}}\rangle_{\Omega_L}
 \ge1-\delta_k
 =1-\frac9{4k(p_0-p_{\mathrm B})^2},
\end{equation}
which proves Eq.~\eqref{app:wen-bell-concentration}.

Finally, we compare this probability with the probability for a state of Schmidt rank at most $D$ across the same physical cut.
First consider a normalized product state $|u\rangle_A|v\rangle_B$.
Let $U_A,U_B$ be the Clifford unitaries in Eq.~\eqref{app:wen-bell-canonical}.
They map the test projectors to Bell projectors and the state to $(U_A|u\rangle)\otimes(U_B|v\rangle)$.
For a subset $S\subseteq\{1,\ldots,k\}$, write $m=|S|$ and let $A_S=\{A_i:i\in S\}$ and $B_S=\{B_i:i\in S\}$ be the corresponding sets of encoded qubits.
Define their reduced density matrices by
\begin{equation}
 \begin{aligned}
 \rho_{A,S}
 &=\Tr_{A\setminus A_S}\bigl(U_A|u\rangle\langle u|U_A^\dagger\bigr),\\
 \rho_{B,S}
 &=\Tr_{B\setminus B_S}\bigl(U_B|v\rangle\langle v|U_B^\dagger\bigr).
 \end{aligned}
\end{equation}
Because the transformed state is a product across $A|B$, its reduced state on $A_S\cup B_S$ is $\rho_{A,S}\otimes\rho_{B,S}$.

The product of the Bell projectors for $i\in S$ projects onto
\begin{equation}
 \begin{aligned}
 |\Phi_S\rangle
 &:=\bigotimes_{i\in S}|\Phi^+\rangle_{A_iB_i}\\
 &=2^{-m/2}\sum_{x\in\{0,1\}^m}|x\rangle_{A_S}|x\rangle_{B_S},
 \end{aligned}
\end{equation}
where both computational bases use the same ordering of the indices in $S$.
Thus Eq.~\eqref{app:wen-bell-canonical} gives
\begin{equation}
 \begin{aligned}
 &\left\langle\prod_{i\in S}\mathcal B_i\right\rangle_{u\otimes v}\\
 &\quad=\langle\Phi_S|\rho_{A,S}\otimes\rho_{B,S}|\Phi_S\rangle\\
 &\quad=2^{-m}\sum_{x,y\in\{0,1\}^m}
   \langle x|\rho_{A,S}|y\rangle
   \langle x|\rho_{B,S}|y\rangle\\
 &\quad=2^{-m}\Tr(\rho_{A,S}^{\top}\rho_{B,S}).
 \end{aligned}
\end{equation}
Since $\rho_{A,S}^{\top}$ is a density matrix, its eigenvalues lie in $[0,1]$, so $0\le\rho_{A,S}^{\top}\le I$.
Together with $\rho_{B,S}\ge0$ and $\Tr\rho_{B,S}=1$, this gives
\begin{equation}
 0\le\Tr(\rho_{A,S}^{\top}\rho_{B,S})
 \le\Tr(I\rho_{B,S})=1.
\end{equation}
Substituting this bound and $m=|S|$ yields
\begin{equation}
 \left\langle\prod_{i\in S}\mathcal B_i\right\rangle_{u\otimes v}
 =2^{-|S|}\Tr(\rho_{A,S}^{\top}\rho_{B,S})
 \le2^{-|S|}.
 \label{app:wen-bell-product-moments}
\end{equation}
For a real parameter $s>0$, the commutation relations $[\mathcal B_i,\mathcal B_j]=0$ imply
\begin{equation}
 e^{s\mathcal Q}
 =e^{s\sum_{i=1}^k\mathcal B_i}
 =\prod_{i=1}^k e^{s\mathcal B_i}.
\end{equation}
Since each $\mathcal B_i$ is a projector, $\mathcal B_i^\ell=\mathcal B_i$ for every integer $\ell\ge1$.
Thus each exponential factor simplifies to
\begin{equation}
 \begin{aligned}
 e^{s\mathcal B_i}
 &=I+\sum_{\ell=1}^{\infty}\frac{s^\ell}{\ell!}\mathcal B_i^\ell\\
 &=I+\left(\sum_{\ell=1}^{\infty}\frac{s^\ell}{\ell!}\right)\mathcal B_i\\
 &=I+(e^s-1)\mathcal B_i.
 \end{aligned}
\end{equation}
Substituting this identity into the product gives
\begin{equation}
 e^{s\mathcal Q}
 =\prod_{i=1}^k[I+(e^s-1)\mathcal B_i].
\end{equation}
All coefficients in the expansion of this product are positive because $s>0$, so applying Eq.~\eqref{app:wen-bell-product-moments} to each subset of projectors gives
\begin{equation}
 \begin{aligned}
 \langle e^{s\mathcal Q}\rangle_{u\otimes v}
 &=\left\langle\prod_{i=1}^k[I+(e^s-1)\mathcal B_i]\right\rangle_{u\otimes v}\\
 &\le\left(\frac{1+e^s}{2}\right)^k.
 \end{aligned}
 \label{app:wen-bell-mgf}
\end{equation}
On an eigenstate of $\mathcal Q$ with eigenvalue $q$, the threshold projector $R_{p_{\mathrm B}}$ has eigenvalue $\mathbf1_{\{q\ge p_{\mathrm B}k\}}$.
For $s>0$, this is bounded by $e^{s(q-p_{\mathrm B}k)}$, which is at least $1$ when $q\ge p_{\mathrm B}k$ and positive otherwise.
Comparing the eigenvalues therefore gives
\begin{equation}
 R_{p_{\mathrm B}}\le e^{-sp_{\mathrm B}k}e^{s\mathcal Q}.
\end{equation}
Taking the expectation in $|u\rangle_A|v\rangle_B$ and applying Eq.~\eqref{app:wen-bell-mgf}, we obtain
\begin{equation}
 \begin{aligned}
 \langle R_{p_{\mathrm B}}\rangle_{u\otimes v}
 &\le e^{-sp_{\mathrm B}k}\langle e^{s\mathcal Q}\rangle_{u\otimes v}\\
 &\le e^{-sp_{\mathrm B}k}\left(\frac{1+e^s}{2}\right)^k.
 \end{aligned}
\end{equation}
Choosing $s=\ln[p_{\mathrm B}/(1-p_{\mathrm B})]$ gives
\begin{equation}
 \langle R_{p_{\mathrm B}}\rangle_{u\otimes v}\le e^{-k\gamma_{p_{\mathrm B}}}.
 \label{app:wen-bell-product-threshold}
\end{equation}

To extend this bound to a normalized state $|\psi\rangle$ of Schmidt rank at most $D$, write its Schmidt decomposition as
\begin{equation}
 |\psi\rangle=\sum_a\sqrt{\lambda_a}|u_a\rangle_A|v_a\rangle_B,
 \qquad \lambda_a\ge0,\quad\sum_a\lambda_a=1.
\end{equation}
The sum contains at most $D$ terms, and each $|u_av_a\rangle:=|u_a\rangle_A|v_a\rangle_B$ is a normalized product vector.
Since $R_{p_{\mathrm B}}^\dagger R_{p_{\mathrm B}}=R_{p_{\mathrm B}}$, we have $\|R_{p_{\mathrm B}}|\xi\rangle\|^2=\langle R_{p_{\mathrm B}}\rangle_\xi$ for any normalized vector $|\xi\rangle$.
Using this identity, the triangle inequality, the product-state bound in Eq.~\eqref{app:wen-bell-product-threshold}, and then the Cauchy--Schwarz inequality, we obtain
\begin{equation}
 \begin{aligned}
 \sqrt{\langle R_{p_{\mathrm B}}\rangle_\psi}
 &=\|R_{p_{\mathrm B}}|\psi\rangle\|\\
 &=\left\|\sum_a\sqrt{\lambda_a}R_{p_{\mathrm B}}|u_av_a\rangle\right\|\\
 &\le\sum_a\sqrt{\lambda_a}\|R_{p_{\mathrm B}}|u_av_a\rangle\|\\
 &=\sum_a\sqrt{\lambda_a}
   \sqrt{\langle R_{p_{\mathrm B}}\rangle_{u_a\otimes v_a}}\\
 &\le e^{-k\gamma_{p_{\mathrm B}}/2}\sum_a\sqrt{\lambda_a}\\
 &\le e^{-k\gamma_{p_{\mathrm B}}/2}
   \sqrt{\left(\sum_a1\right)\left(\sum_a\lambda_a\right)}\\
 &\le\sqrt{D e^{-k\gamma_{p_{\mathrm B}}}}.
 \end{aligned}
\end{equation}
Squaring proves Eq.~\eqref{app:wen-bell-rank-bound}.
\end{proof}

Let $|\psi\rangle$ be a normalized state of Schmidt rank at most $D$ across $A|B$, with $P(\psi,\Omega_L)\le\epsilon$.
The trace distance between the two pure states is at most $\epsilon$, so their success probabilities for the threshold test satisfy
\begin{equation}
 \left|\langle R_{p_{\mathrm B}}\rangle_\psi
 -\langle R_{p_{\mathrm B}}\rangle_{\Omega_L}\right|
 \le\epsilon.
\end{equation}
Combining this with the two probability bounds in Lemma~\ref{app:lem-wen-bell-probabilities}, we obtain
\begin{equation}
 \begin{aligned}
 1-\epsilon-\delta_k
 &\le\langle R_{p_{\mathrm B}}\rangle_{\Omega_L}-\epsilon\\
 &\le\langle R_{p_{\mathrm B}}\rangle_\psi\\
 &\le D e^{-k\gamma_{p_{\mathrm B}}}.
 \end{aligned}
\end{equation}
Multiplying by $e^{k\gamma_{p_{\mathrm B}}}>0$ gives $D\ge(1-\epsilon-\delta_k)e^{k\gamma_{p_{\mathrm B}}}$.
Combining this with $D\ge0$ yields
\begin{equation}
 D\ge[1-\epsilon-\delta_k]_+e^{k\gamma_{p_{\mathrm B}}},
 \label{app:wen-allorder-rank-error}
\end{equation}
where $[x]_+=\max\{x,0\}$.

For any site ordering $\pi$, we can choose a balanced cut to which Lemma~\ref{app:lem-wen-bell-packing} applies.
Take $A$ to be the first $\lfloor n/2\rfloor$ sites in this ordering and $B=A^c$.
The Schmidt rank across this cut is at most the dimension of the corresponding MPS bond.
Thus Eq.~\eqref{app:wen-allorder-rank-error} gives, for every ordering $\pi$,
\begin{equation}
 \chi_\epsilon^{\mathrm{MPS},\pi}(\Omega_L)
 \ge[1-\epsilon-\delta_k]_+e^{k\gamma_{p_{\mathrm B}}},
\end{equation}
where $k$ is the number of Bell tests supplied for this cut.
For $L\ge16$, Lemma~\ref{app:lem-wen-bell-packing} gives $k\ge L/768$.
Substituting this bound and $\delta_k=9/[4k(p_0-p_{\mathrm B})^2]$, we obtain
\begin{equation}
 \begin{aligned}
 \chi_\epsilon^{\mathrm{MPS},\pi}(\Omega_L)
 &\ge\left[1-\epsilon-\frac{1728}{(p_0-p_{\mathrm B})^2L}\right]_+\\
 &\hspace{2em}\times e^{\gamma_{p_{\mathrm B}} L/768}.
 \end{aligned}
 \label{app:wen-allorder-explicit}
\end{equation}
For example, choose $p_{\mathrm B}=(p_0+1/2)/2$, $c=\gamma_{p_{\mathrm B}}/(768\ln 2)$, and
\begin{equation}
 L_0(\epsilon)=\max\!\left\{16,
 \left\lceil\frac{3456}{(p_0-p_{\mathrm B})^2(1-\epsilon)}\right\rceil\right\}.
 \label{app:wen-allorder-threshold}
\end{equation}
Then, for $L\ge L_0(\epsilon)$,
\begin{equation}
 \min_\pi\chi_\epsilon^{\mathrm{MPS},\pi}(\Omega_L)
 \ge\frac{1-\epsilon}{2}\,2^{cL}.
 \label{app:wen-allorder-lower}
\end{equation}

\subsubsection{Matching MPS upper bound}

For the upper bound, it suffices to construct an exact MPS in one ordering.
Using the labels $(a,j)=(x+y,x)$ introduced before Eq.~\eqref{app:wen-diagonals}, order the diagonal chains by increasing $a$ and the sites within each chain by increasing $j$.
An MPS cut within the block corresponding to chain $a$ splits only that chain.
The circuit in Eq.~\eqref{app:wen-clifford} couples only neighboring chains, with no gates directly connecting an earlier complete chain to a later complete chain.
Every CZ gate crossing the cut therefore has an endpoint on chain $a$.
Recall that $|\phi_a\rangle$ is the unique ground state of diagonal chain $a$ at $g=h=1$, as defined before Eq.~\eqref{app:wen-ground-decoder}.
Since $P_a=\prod_{j\in I_a}Z_{a,j}$ satisfies $P_a|\phi_a\rangle=|\phi_a\rangle$ and $P_a|z\rangle=(-1)^{|z|}|z\rangle$, the $Z$-basis expansion of $|\phi_a\rangle$ contains only even-parity configurations:
\begin{equation}
 |\phi_a\rangle=\sum_{z:\,|z|\ \mathrm{even}}c_a(z)|z\rangle,
 \qquad c_a(z)=\langle z|\phi_a\rangle.
\end{equation}
Here $z\in\{0,1\}^{|I_a|}$ and $|z|=\sum_{j\in I_a}z_j$ is the number of entries equal to $1$.
For a fixed $z$, let $z_A$ and $z_B$ denote its restrictions to the sites of chain $a$ in $A$ and $B$, respectively, so that $|z\rangle=|z_A\rangle\otimes|z_B\rangle$.
All chains with $b<a$ lie entirely in $A$, and all chains with $b>a$ lie entirely in $B$.
Thus the corresponding term in $|\Phi_L\rangle$ is the product state $|\eta_{A,z}\rangle\otimes|\eta_{B,z}\rangle$, where
\begin{equation}
 \begin{aligned}
 |\eta_{A,z}\rangle
 &=\left(\bigotimes_{b<a}|\phi_b\rangle\right)\otimes|z_A\rangle,\\
 |\eta_{B,z}\rangle
 &=|z_B\rangle\otimes\left(\bigotimes_{b>a}|\phi_b\rangle\right).
 \end{aligned}
\end{equation}
If the endpoint on chain $a$ has value $z_j\in\{0,1\}$, then
\begin{equation}
 \operatorname{CZ}\bigl(|z_j\rangle\otimes|\eta\rangle\bigr)
 =|z_j\rangle\otimes Z^{z_j}|\eta\rangle
\end{equation}
where $|\eta\rangle$ is any state of the remaining qubits and $Z$ acts only on the other endpoint.
Thus each crossing CZ acts on its other endpoint as $I$ if $z_j=0$ or $Z$ if $z_j=1$.
All other CZ gates act entirely within $A$ or $B$.
Consequently, for this fixed $z$, applying $C$ preserves the product structure across the cut; denote the resulting states on the two sides by $|u_z\rangle_A$ and $|v_z\rangle_B$:
\begin{equation}
 C\bigl(|\eta_{A,z}\rangle\otimes|\eta_{B,z}\rangle\bigr)
 =|u_z\rangle_A\otimes|v_z\rangle_B.
\end{equation}
Using $|\Omega_L\rangle=C|\Phi_L\rangle$ from Eq.~\eqref{app:wen-ground-decoder} and the linearity of $C$, we obtain
\begin{equation}
 \begin{aligned}
 |\Omega_L\rangle
 &=C|\Phi_L\rangle\\
 &=\sum_{z:\,|z|\ \mathrm{even}}c_a(z)
   C\bigl(|\eta_{A,z}\rangle\otimes|\eta_{B,z}\rangle\bigr)\\
 &=\sum_{z:\,|z|\ \mathrm{even}}
   c_a(z)|u_z\rangle_A|v_z\rangle_B.
 \end{aligned}
 \label{app:wen-allorder-product-expansion}
\end{equation}
Exactly half of the $2^{|I_a|}$ binary configurations have even parity, so this expansion contains at most $2^{|I_a|-1}\le2^{L-1}$ product terms.
For an MPS cut between consecutive chain blocks, expanding either adjacent chain gives the same bound.
The Schmidt rank is thus bounded at every cut in this ordering.
Successive Schmidt decompositions give an exact MPS and hence
\begin{equation}
 \min_\pi\chi_\epsilon^{\mathrm{MPS},\pi}(\Omega_L)
 \le\min_\pi\chi_0^{\mathrm{MPS},\pi}(\Omega_L)
 \le2^{L-1}.
 \label{app:wen-allorder-upper}
\end{equation}
Together, Eqs.~\eqref{app:wen-allorder-lower} and \eqref{app:wen-allorder-upper} establish $2^{\Theta(L)}=2^{\Theta(\sqrt n)}$ for the minimum MPS bond dimension over all orderings at every $0\le\epsilon<1$. This completes the proof of Proposition~\ref{app:thm-wen-formal}, and hence establishes Proposition~\ref{app:thm-wen}.

\section{Randomly driven Ising chains}
\label{app:ising-drive-proof}

We state and prove a quantitative version of Proposition~\ref{app:thm-ising-drive} (Proposition~\ref{app:thm-ising-drive-formal}) by first specifying a random pulse protocol for the Ising Hamiltonian in Eq.~\eqref{app:ising-drive-hamiltonian}.
We then use a finite-gate unitary 6-design theorem to bound the third Pauli moment $M_3^\star$ of the resulting state and apply the results of Appendix~\ref{wit:appendix} to derive the lower bounds on $\Wbar$ and the CAMPS bond dimension.

\begin{proposition}[Exponential bond dimension in a randomly driven Ising chain]
\label{app:thm-ising-drive-formal}
There is a constant $c>0$, depending only on the pulse protocol, such that at $T=\lceil cn\rceil$, for every sufficiently large even $n$, with probability at least $1-16\,2^{-n/4}$ over the sampled pulse sequence, the bounds
\begin{equation}
 \begin{aligned}
 M_3^\star(\Psi_T)&\le2^{-3n/4},\\
 \Wbar(\Psi_T)&\ge 3n/16-C_0,\\
 \chiCAMPS(\Psi_T)&\ge
 \left\lceil(1-\epsilon^2)^2\,2^{3n/16-2}\right\rceil
 \end{aligned}
 \label{app:ising-drive-bounds-formal}
\end{equation}
hold simultaneously for all $0\le\epsilon<1$.
\end{proposition}

\subsection{Random pulse protocol for the Ising dynamics}

The random Ising drive in Sec.~\ref{app:main} is constructed using the fixed gate set
\begin{equation}
 \begin{aligned}
 \mathcal G=\{I,&\ e^{\pm i\pi XI/8},e^{\pm i\pi ZI/8},
                    e^{\pm i\pi IX/8},\\
                 &\ e^{\pm i\pi IZ/8},e^{\pm i\pi ZZ/4}\}.
 \end{aligned}
 \label{app:ising-drive-gates}
\end{equation}
Here we write $XI=X\otimes I$ for simplicity, and similarly for the other two-qubit Pauli operators.

At each time step, we randomly choose one of the two matchings, $(1,2),(3,4),\ldots$ or $(2,3),(4,5),\ldots$, with equal probability.
Then for each qubit pair in the chosen matching, we independently apply a gate chosen uniformly at random from $\mathcal G$.

Note that, since each gate in $\mathcal G$ is generated by a term in Eq.~\eqref{app:ising-drive-hamiltonian} and gates on disjoint qubit pairs commute, the random gate protocol exactly implements the Ising evolution $U_s=e^{-iH_s}$.

\subsection{Approximate unitary 6-design from random Ising pulses}

We now use Corollary~7(2) and Lemma~3 of Ref.~\cite{brandao_local_designs_2016}
to show that the random Ising pulse protocol constructed in the previous subsection generates an approximate unitary 6-design after $T=O(n)$ steps.
This allows us to bound the sixth moments of Pauli expectation values of the resulting state, and hence $M_3^\star$.
For completeness, we restate the result in the form needed here.

\begin{lemma}[Approximate unitary designs from finite gate sets]
\label{app:lem-finite-gate-design}
Let $\mathcal G\subset SU(4)$ be a finite gate set satisfying
the following conditions:
\begin{enumerate}
    \item $\mathcal G$ is closed under inverses;
    \item every gate in $\mathcal G$ has algebraic matrix entries;
    \item $\mathcal G$ generates a dense subgroup of $SU(4)$.
\end{enumerate}

Consider a random circuit on an open chain of $n$ qubits. At each step, one of the two nearest-neighbor matchings is
chosen with equal probability, and an independent gate sampled uniformly from $\mathcal G$ is applied to each selected pair.
Let $\nu_T$ denote the distribution of unitaries generated after $T$ steps.
For any positive integer $k$, there exists a constant $C_{\mathcal G,k}>0$ such that, whenever
\begin{equation}
 T\ge C_{\mathcal G,k}
 [n+\ln(1/\varepsilon_{\rm des})],
 \label{app:ising-design-general}
\end{equation}
the distribution $\nu_T$ satisfies
\begin{equation}
 \|\Phi_{\nu_T}^{(k)}-\Phi_{\rm Haar}^{(k)}\|_\diamond
 \le\varepsilon_{\rm des},
 \label{app:ising-design-general-bound}
\end{equation}
where $0<\varepsilon_{\rm des}<1$,
\begin{equation*}
 \Phi_\nu^{(k)}(X)
 =\mathbb E_{U\sim\nu}
 U^{\otimes k}X(U^\dagger)^{\otimes k},
\end{equation*}
and the diamond norm is defined as
\begin{equation*}
 \|\Phi\|_\diamond
 =\sup_{\mathcal R}\sup_{\|X\|_1=1}
 \|(\Phi\otimes\mathcal I_{\mathcal R})(X)\|_1,
\end{equation*}
with $\mathcal R$ denoting an ancillary system and $\|\cdot\|_1$ the trace norm.
\end{lemma}

We now verify that the random Ising pulse protocol in the previous subsection satisfies the conditions of Lemma~\ref{app:lem-finite-gate-design}.
It is closed under inverses, since every gate $e^{i\theta P}$ is accompanied by its inverse $e^{-i\theta P}$;
its matrix entries are algebraic, since they are combinations of roots of unity.
To verify the third condition, note that the single-qubit gates $e^{i\pi X/8}$ and $e^{i\pi Z/8}$ generate Clifford+$T$ up to global phases: their squares generate the single-qubit Clifford group, while $e^{-i\pi Z/8}$ implements a $T$ gate up to a global phase.
Moreover, $e^{i\pi ZZ/4}$ is equivalent to controlled-$Z$ up to local single-qubit gates and a global phase.
Together, these gates generate a dense subgroup of $SU(4)$.

We next use this result to compare the sixth moments of the resulting quantum states with those of Haar random states.
Choosing $D_n=2^n$ and $\varepsilon_{\rm des}=D_n^{-3}$, we have $\ln(1/\varepsilon_{\rm des})=3n\ln2$.
Thus, the condition in Eq.~\eqref{app:ising-design-general}
is satisfied by $T=\lceil cn\rceil$ for a sufficiently large constant $c>0$.

Applying the diamond-norm bound in
Eq.~\eqref{app:ising-design-general-bound}
to the initial state $(|0^n\rangle\langle0^n|)^{\otimes6}$,
we obtain
\begin{equation}
 \left\|\mathbb E_{\nu_T}\Psi_T^{\otimes6}
       -\mathbb E_{\rm Haar}\Psi^{\otimes6}\right\|_1
 \le D_n^{-3}.
 \label{app:ising-sixth-trace}
\end{equation}
Here $\Psi_T=|\Psi_T\rangle\langle\Psi_T|$, and $\Psi=|\psi\rangle\langle\psi|$ denotes the density matrix of a Haar random pure state.

\subsection{Sixth-moment bounds and CAMPS lower bounds}

We now complete the proof of Proposition~\ref{app:thm-ising-drive-formal}, which establishes Proposition~\ref{app:thm-ising-drive}.
Specifically, we show that after $T=O(n)$ random Ising pulses, the resulting state has a linear lower bound on $\Wbar$ and an exponential lower bound on the CAMPS bond dimension with high probability.
To prove this, we first compute the Haar expectation of the sixth Pauli moment $M_3^\star$ and transfer this bound
to the random Ising dynamics using the approximate unitary $6$-design established in the previous subsection.
We then apply Markov's inequality to obtain a high-probability bound on $M_3^\star$, from which the desired complexity lower bounds follow.

For a Haar random pure state $\Psi$ and any nonidentity Hermitian Pauli operator $P$, the random variable
\begin{equation*}
 u_P=\frac{1+\operatorname{Tr}(P\Psi)}{2}
\end{equation*}
follows the beta distribution
$\operatorname{Beta}(D_n/2,D_n/2)$~\cite{zyczkowski_induced_measures_2001}. 
Using the standard moment formula for the beta distribution, we obtain
\begin{equation*}
\begin{aligned}
 \mathbb E_{\rm Haar}
 \left[\operatorname{Tr}(P\Psi)^6\right]
 &=\mathbb E_{u\sim\operatorname{Beta}(D_n/2,D_n/2)}
 [(2u-1)^6]\\
 &=\frac{15}{(D_n+1)(D_n+3)(D_n+5)}.      
\end{aligned}
\end{equation*}
Summing over the $D_n^2-1$ nonidentity Pauli operators, we obtain
\begin{equation}
 \mathbb E_{\rm Haar}M_3^\star
 =\frac{15(D_n-1)}{(D_n+3)(D_n+5)}
 \le15D_n^{-1}.
 \label{app:ising-haar-sixth}
\end{equation}

We next use Eq.~\eqref{app:ising-sixth-trace}
to establish a corresponding moment bound for the states generated by the random Ising dynamics.
For each nonidentity Pauli operator $P$, we have
\begin{equation*}
 \operatorname{Tr}(P\Psi)^6
 =\operatorname{Tr}(P^{\otimes6}\Psi^{\otimes6}).
\end{equation*}
Since $\|P^{\otimes6}\|_\infty=1$,
the trace-norm bound in Eq.~\eqref{app:ising-sixth-trace} implies that the difference between the corresponding sixth moments is at most $D_n^{-3}$.
Summing this error over all nonidentity Pauli operators and applying Eq.~\eqref{app:ising-haar-sixth}, we obtain
\begin{equation}
 \begin{aligned}
 \mathbb E_{\nu_T}M_3^\star
 &\le
 \frac{15(D_n-1)}{(D_n+3)(D_n+5)}
 +(D_n^2-1)D_n^{-3}\\
 &\le16D_n^{-1}.
 \end{aligned}
 \label{app:ising-sixth-transfer}
\end{equation}
Markov's inequality therefore gives
\begin{equation}
 \Pr\{M_3^\star(\Psi_T)>2^{-3n/4}\}
 \le16\,2^{-n/4}.
 \label{app:ising-markov}
\end{equation}
Thus, with probability at least $1-16\,2^{-n/4}$, we have $M_3^\star(\Psi_T)\le2^{-3n/4}$.
On this event, Eq.~\eqref{wit:sre-rate-proof} gives
\begin{equation}
 R_3(\Psi_T)
 =\min\!\left\{\frac n2,-\frac14\log_2M_3^\star(\Psi_T)\right\}
 \ge\frac{3n}{16}.
 \label{app:ising-sre-rate}
\end{equation}
Proposition~\ref{wit:cor-sre-scaling}(ii) therefore gives the following bounds simultaneously for all $0\le\epsilon<1$ on the same event:
\begin{equation}
 \begin{aligned}
 M_3^\star(\Psi_T)
 &\le2^{-3n/4},\\
 \Wbar(\Psi_T)
 &\ge 3n/16-C_0,\\
 \chiCAMPS(\Psi_T)
 &\ge
 \left\lceil
 (1-\epsilon^2)^2\,2^{3n/16-2}
 \right\rceil.
 \end{aligned}
 \label{app:ising-drive-bounds-proof}
\end{equation}
This completes the proof of Proposition~\ref{app:thm-ising-drive-formal}, and hence establishes Proposition~\ref{app:thm-ising-drive}.

\section{Hypergraph states}
\label{app:hypergraph-proof}

In this appendix, we establish a linear lower bound on the NsEW of the hypergraph states constructed in Sec.~\ref{app:main}.
We bound their Pauli spectrum moments and apply the SRE bounds in Proposition~\ref{wit:cor-sre-scaling}(ii) to obtain lower bounds on $\Wbar$ and the CAMPS bond dimension.
In Appendix~\ref{wit:app-cubic}, we introduce the necessary mathematical tools for analyzing the Pauli spectrum of hypergraph states.
In Appendix~\ref{app:trace-proof}, we apply these tools to our explicit construction and complete the proof.

\subsection{Pauli moments of cubic-phase states}\label{wit:app-cubic}

We first establish a relation between the Pauli spectrum moments of hypergraph states and the ranks of certain binary matrices.
To analyze their Pauli spectrum, we first consider the more general family of cubic-phase states
\begin{equation*}
 |\psi_f\rangle=2^{-n/2}\sum_{x\in\mathbb F_2^n}(-1)^{f(x)}|x\rangle,
\end{equation*}
where $f:\mathbb F_2^n\to\mathbb F_2$ is any Boolean function of degree at most three.
This relation will be used to analyze our explicit construction in the next subsection.

We first express the Pauli expectation values in terms of $f$.
For $a,b\in\mathbb F_2^n$, define the Pauli operators $X_a$ and $Z_b$ by $X_a|x\rangle=|x+a\rangle$ and $Z_b|x\rangle=(-1)^{b\cdot x}|x\rangle$, where addition and the inner product are taken over $\mathbb F_2$.
These operators label all $n$-qubit Pauli operators up to phases.
Their expectation values satisfy
\begin{equation}
 \langle\psi_f|X_aZ_b|\psi_f\rangle
 =2^{-n}\sum_x(-1)^{f(x+a)+f(x)+b\cdot x}.
\end{equation}
Since we only use the magnitudes of these expectation values, the phase convention for the Pauli operators does not affect the following analysis.

For each $a\in\mathbb F_2^n$, define the Boolean derivative $g_a(x)=f(x+a)+f(x)$, where addition is over $\mathbb F_2$.
Because $f$ has degree at most three, $g_a$ has degree at most two.
Thus, the Pauli expectation value above is the normalized Walsh coefficient of the quadratic function $g_a$:
\begin{equation}\label{wit:walsh-coefficient}
 \widehat{(-1)^{g_a}}(b)
 =2^{-n}\sum_x(-1)^{g_a(x)+b\cdot x}.
\end{equation}
The key observation is that the magnitudes of these coefficients are determined by the rank of the quadratic part of $g_a$.
To make this precise, consider a quadratic Boolean function $g$ and define its polar bilinear form by
\begin{equation*}
 B(u,v)=g(u+v)+g(u)+g(v)+g(0).
\end{equation*}
This bilinear form can be represented by a matrix over $\mathbb F_2$, whose rank we denote by $\operatorname{rank}B$.
Its kernel is $K:=\ker B=\{h\in\mathbb F_2^n:B(x,h)=0\text{ for all }x\in\mathbb F_2^n\}$.
Let $d=\dim K=n-\operatorname{rank}B$.
For the derivative $g_a$, we similarly denote its polar bilinear form by $B_a$ and set $d_a=n-\operatorname{rank}B_a$.

We will show that the Pauli spectrum moment
\begin{equation*}
 M_\alpha^\star(\psi_f)=\sum_{P\ne I}|\langle\psi_f|P|\psi_f\rangle|^{2\alpha}
\end{equation*}
satisfies
\begin{equation}
 M_\alpha^\star(\psi_f)
 =\sum_{a\ne0}2^{-(\alpha-1)(n-d_a)},
 \qquad \alpha>1.
 \label{wit:cubic-identity}
\end{equation}
This identity shows that higher ranks of the quadratic derivatives lead to smaller Pauli spectrum moments.
A related identity for three-uniform hypergraph states was established in Theorem~1 of Ref.~\cite{kagamihara_hypergraph_sre_2026}.
For self-containment, we give a direct derivation that also covers cubic-phase states containing lower-degree terms.

We now determine the magnitudes of the Walsh coefficients defined in Eq.~\eqref{wit:walsh-coefficient} for a quadratic Boolean function $g$.
Squaring the coefficient and introducing the variable $h=x+y$, we use the identity $g(x+h)+g(x)=g(h)+g(0)+B(x,h)$ to obtain
\begin{equation}
 \begin{aligned}
 |\widehat{(-1)^g}(b)|^2
 &=2^{-2n}\sum_h(-1)^{g(h)+g(0)+b\cdot h}
   \sum_x(-1)^{B(x,h)}\\
 &=2^{-n}\sum_{h\in\ker B}
   (-1)^{g(h)+g(0)+b\cdot h}.
 \end{aligned}
 \label{wit:walsh-square}
\end{equation}
The second equality follows because the sum over $x$ equals $2^n$ when $h\in\ker B$ and vanishes otherwise.

By the definition of $B$ and the fact that $B(h_1,h_2)=0$ for all $h_1,h_2\in K$, the function $h\mapsto g(h)+g(0)$ is linear on $K$.
Define $\ell_b(h)=g(h)+g(0)+b\cdot h$ for $h\in K$.
Since both terms are linear on $K$, $\ell_b$ is also linear.
The sum over $h\in K$ in Eq.~\eqref{wit:walsh-square} is therefore either zero or $2^d$.
To see this, if $\ell_b$ vanishes identically on $K$, every term equals one and the sum is $2^d$.
Otherwise, there exists $h_0\in K$ with $\ell_b(h_0)=1$.
By linearity, $\ell_b(h+h_0)=\ell_b(h)+1$ for every $h\in K$, so the terms indexed by $h$ and $h+h_0$ have opposite signs and cancel.

To determine when the squared Walsh coefficient in Eq.~\eqref{wit:walsh-square} equals $2^{d-n}$, we choose a basis $h_1,\ldots,h_d$ of $K$.
The condition $\ell_b(h)=0$ for all $h\in K$ is equivalent to the $d$ independent linear equations
\[
b\cdot h_i=g(h_i)+g(0),\qquad i=1,\ldots,d.
\]
These equations have exactly $2^{n-d}$ solutions $b\in\mathbb F_2^n$.
Therefore, the squared Walsh coefficients take only the values $0$ and $2^{d-n}$, with exactly $2^{n-d}$ nonzero coefficients.

Applying this result to $g_a$, we obtain, for each nonzero $a$,
\begin{equation*}
 \begin{aligned}
 \sum_b|\langle\psi_f|X_aZ_b|\psi_f\rangle|^{2\alpha}
 &=2^{n-d_a}(2^{d_a-n})^\alpha\\
 &=2^{-(\alpha-1)(n-d_a)}.
 \end{aligned}
\end{equation*}
For $a=0$, the derivative $g_0$ vanishes identically, so all coefficients with $b\ne0$ vanish, while the coefficient with $b=0$ corresponds to the identity Pauli and is excluded from $M_\alpha^\star$.
Summing over all nonzero $a$ proves Eq.~\eqref{wit:cubic-identity}.

Therefore, to obtain small Pauli spectrum moments, it suffices to construct a cubic Boolean function whose nonzero derivatives have high-rank polar forms.

\subsection{Finite-field states with nearly maximal width}
\label{app:trace-proof}

We first recall the hypergraph states constructed in Sec.~\ref{app:main}:
\begin{equation}
 |\Psi_n^{\rm tr}\rangle=2^{-n/2}\sum_{x\in\mathbb F_{2^n}}(-1)^{\operatorname{tr}(x^7)}|x\rangle,
 \label{app:trace-state-appendix}
\end{equation}
where $\mathbb F_{2^n}$ is the finite field with $2^n$ elements (writing $D_n=2^n$).
Fixing a binary basis identifies each field element with an $n$-bit string, and field addition corresponds to bitwise XOR.
The power $x^7$ is computed using multiplication in $\mathbb F_{2^n}$.
The absolute field trace $\operatorname{tr}:\mathbb F_{2^n}\to\mathbb F_2$ is defined by
\begin{equation*}
 \operatorname{tr}(x)=\sum_{j=0}^{n-1}x^{2^j}.
\end{equation*}
All finite-field facts used in this subsection can be found in Ref.~\cite[Chap.~2, Sec.~3]{lidl_niederreiter_finite_fields_1996}.
We collect the facts below and refer to them by number throughout.
\begin{enumerate}
\renewcommand{\labelenumi}{(\roman{enumi})}
\item \emph{Linearity.} The trace is linear over $\mathbb F_2$ and takes values in $\{0,1\}$.
\item \emph{Frobenius linearity.} For every $j\ge0$, the map $z\mapsto z^{2^j}$ is linear over $\mathbb F_2$.
\item \emph{Field closure.} Every $z\in\mathbb F_{2^n}$ satisfies $z^{D_n}=z$.
\item \emph{Trace identities.} For every $z\in\mathbb F_{2^n}$ and $j\ge0$,
\begin{equation*}
 \operatorname{tr}\!\left(z^{2^j}\right)=\operatorname{tr}(z),
\end{equation*}
and, more generally, for $0\le j<n$ and all $c,z\in\mathbb F_{2^n}$,
\begin{equation*}
 \operatorname{tr}\!\left(c\,z^{2^j}\right)
 =\operatorname{tr}\!\left(c^{2^{n-j}}z\right).
\end{equation*}
\item \emph{Nondegeneracy of the trace pairing.} If $\operatorname{tr}(cz)=0$ for every $z\in\mathbb F_{2^n}$, then $c=0$.
\end{enumerate}

We first use items (i) and (ii) to bound the Boolean degree of the phase.
Since $7=1+2+4$, characteristic two gives $x^7=x\cdot x^2\cdot x^4$.
By item (ii), the three factors $x$, $x^2$, and $x^4$ are each linear in the $n$ binary coordinates of $x$, so every coordinate of $x^7$ is a Boolean function of degree at most three.
The trace in item (i) is a linear combination of these coordinates, so $f(x)=\operatorname{tr}(x^7)$ also has Boolean degree at most three.
Consequently, the state in Eq.~\eqref{app:trace-state-appendix} can be prepared from $|+\rangle^{\otimes n}$ using $Z$, controlled-$Z$ (CZ), and controlled-controlled-$Z$ (CCZ) gates.

We now bound the ranks of the quadratic derivatives of $f$.
Identify the computational basis with the elements of $\mathbb F_{2^n}$ through the binary basis fixed above.
Under this identification, a Pauli operator labeled by $a,b\in\mathbb F_{2^n}$ acts on basis states as
\begin{equation*}
 X_aZ_b|x\rangle=(-1)^{\operatorname{tr}(bx)}|x+a\rangle,
 \qquad a,b,x\in\mathbb F_{2^n},
\end{equation*}
so that the Pauli phases are expressed through the field trace.

Fix a nonzero $a$ and substitute $x=ay$, so that $y$ ranges over $\mathbb F_{2^n}$.
Set
\begin{equation*}
 A=a^7\ne0,
 \qquad
 C=A+A^{D_n/2}.
\end{equation*}
The Boolean derivative of $f$ in the direction $a$ is $\operatorname{tr}[(x+a)^7+x^7]$.
Since $7=1+2+4$, expanding $(x+a)^7+x^7$ in characteristic two and using $x=ay$ gives
\begin{equation*}
 (x+a)^7+x^7=A\left(y^6+y^5+y^4+y^3+y^2+y+1\right).
\end{equation*}
By item (iv) with $j=1$ and $j=2$, the even powers can be moved onto the coefficient,
\begin{equation*}
 \begin{aligned}
  \operatorname{tr}(Ay^6)&=\operatorname{tr}\!\left(A^{D_n/2}y^3\right),\\
  \operatorname{tr}(Ay^4)&=\operatorname{tr}\!\left(A^{D_n/4}y\right),\\
  \operatorname{tr}(Ay^2)&=\operatorname{tr}\!\left(A^{D_n/2}y\right).
 \end{aligned}
\end{equation*}
Combining these identities with the term $\operatorname{tr}(bx)=\operatorname{tr}(aby)$, we obtain, for $n\ge2$,
\begin{equation}
 \begin{aligned}
 \operatorname{tr}((x+a)^7+x^7+bx)
 &=\operatorname{tr}(Ay^5+Cy^3+Ly+A),\\
 L&=A+A^{D_n/2}+A^{D_n/4}+ab.
 \end{aligned}
 \label{app:trace-derivative}
\end{equation}
The linear term and the constant do not enter the polar bilinear form, so only the degree-two part
\begin{equation*}
 q_a(y)=\operatorname{tr}(Ay^5+Cy^3)
\end{equation*}
matters for its rank.
Here $y^3=y\cdot y^2$ and $y^5=y\cdot y^4$ are products of two $\mathbb F_2$-linear forms by item (ii), so $q_a$ is indeed a quadratic Boolean function.

Following the definition in Appendix~\ref{wit:app-cubic}, the polar bilinear form of $q_a$ is
\begin{equation*}
 B_a(u,v)
 =q_a(u+v)+q_a(u)+q_a(v)+q_a(0).
\end{equation*}
By item (ii), $(u+v)^2=u^2+v^2$ and $(u+v)^4=u^4+v^4$ over $\mathbb F_2$.
Expanding in characteristic two then gives
$(u+v)^3+u^3+v^3=u^2v+uv^2$ and
$(u+v)^5+u^5+v^5=u^4v+uv^4$, so
\begin{equation*}
 B_a(u,v)
 =\operatorname{tr}\!\left[A(u^4v+uv^4)+C(u^2v+uv^2)\right].
\end{equation*}

We next bound the dimension of $\ker B_a$.
A field element $z$ belongs to $\ker B_a$ exactly when $B_a(z,v)=0$ for every $v\in\mathbb F_{2^n}$.
Using item (iv) with $j=1$ and $j=2$,
\begin{equation*}
 \operatorname{tr}(c\,v^2)=\operatorname{tr}\!\left(c^{D_n/2}v\right),
 \qquad
 \operatorname{tr}(c\,v^4)=\operatorname{tr}\!\left(c^{D_n/4}v\right),
\end{equation*}
the powers of $v$ can be absorbed into the coefficient:
\begin{equation*}
 \begin{aligned}
  B_a(z,v)&=\operatorname{tr}\!\Bigl[\bigl(Az^4+Cz^2\\
  &\qquad+C^{D_n/2}z^{D_n/2}+A^{D_n/4}z^{D_n/4}\bigr)v\Bigr].
 \end{aligned}
\end{equation*}
By item (v), $\operatorname{tr}(cv)=0$ for all $v$ holds only when $c=0$.
Therefore $z\in\ker B_a$ if and only if
\begin{equation}
 Az^4+Cz^2+C^{D_n/2}z^{D_n/2}
 +A^{D_n/4}z^{D_n/4}=0.
 \label{app:trace-radical}
\end{equation}

To bound the number of solutions of this equation, raise both sides to the fourth power.
By item (iii), $z^{D_n}=z$ for the variable and $c^{D_n}=c$ for every coefficient, so powers reduce modulo $D_n-1$; in particular, $4\cdot(D_n/2)\equiv2$ and $4\cdot(D_n/4)\equiv1$.
This gives
\begin{equation}
 A^4z^{16}+C^4z^8+C^2z^2+Az=0.
 \label{app:trace-degree16}
\end{equation}
For $n\ge5$, the exponent $16$ is smaller than $D_n$, and the left-hand side is a nonzero polynomial of degree 16, because $A\ne0$ and the four exponents are distinct.
It therefore has at most 16 roots in $\mathbb F_{2^n}$.
Since $\ker B_a$ is an $\mathbb F_2$-linear subspace, it contains exactly $2^{d_a}$ elements, where $d_a=\dim\ker B_a$.
Therefore we have $\operatorname{rank}B_a=n-d_a\ge n-4$.
For $n\le4$, the bound $d_a\le4$ holds trivially since $d_a\le n$.
Using $d_a\le4$ in Eq.~\eqref{wit:cubic-identity}, we obtain, for every $n$ and $\alpha>1$,
\begin{equation}
 M_\alpha^\star(\Psi_n^{\rm tr})\le(2^n-1)\,2^{-(\alpha-1)(n-4)}.
 \label{app:trace-moment-proof}
\end{equation}
For $\alpha>2$, Eqs.~\eqref{app:trace-moment-proof} and \eqref{wit:sre-rate-proof} give
\begin{equation}
 \begin{aligned}
 R_\alpha(\Psi_n^{\rm tr})
 &=\min\!\left\{\frac n2,
 -\frac{\log_2 M_\alpha^\star(\Psi_n^{\rm tr})}{2(\alpha-1)}\right\}\\
 &\ge\frac n2-2-\frac{\log_2(2^n-1)}{2(\alpha-1)}.
 \end{aligned}
 \label{app:trace-sre-rate}
\end{equation}
Here the right-hand side is below $n/2$, so the minimum does not weaken the estimate.
Applying Proposition~\ref{wit:cor-sre-scaling}(ii) to this lower bound and taking $\alpha\to\infty$ yields
\begin{equation}
 \begin{aligned}
 \Wbar(\Psi_n^{\rm tr})
 &\ge\left[\frac n2-2-C_0\right]_+\\
 &=\left[\frac n2-4-\frac2{\ln2}\right]_+,
 \end{aligned}
 \label{app:trace-ilbd-proof}
\end{equation}
where $C_0=2+2/\ln2$.
This gives the width bound in Eq.~\eqref{app:trace-strong}, so these states attain $\Wbar=n/2-O(1)$, within $O(1)$ of the maximum $\lfloor n/2\rfloor$.

The same limit in the bond estimate of Proposition~\ref{wit:cor-sre-scaling}(ii), together with the integrality of the bond dimension, establishes the bond-dimension bound in Eq.~\eqref{app:trace-strong}:
\begin{equation}
 \chiCAMPS(\Psi_n^{\rm tr})
 \ge\left\lceil(1-\epsilon^2)^2\,2^{n/2-4}\right\rceil,
 \qquad0\le\epsilon<1.
 \label{app:trace-bond-proof}
\end{equation}

\section{Extension to STNs with general graph structures}
\label{app:catn-general}

In this appendix, we first briefly explain the equivalence between stabilizer tensor networks (STNs) and Clifford-augmented tensor networks.
We then establish the general bond dimension bound in Eq.~\eqref{catn:cutwidth-tradeoff} in terms of the cutwidth of the coefficient network.
To illustrate its applications, we show that states requiring an exponential bond dimension in MPS-based STNs, including the examples studied in this work, also require superpolynomial bond dimensions in two important tensor network structures: fixed-dimensional projected entangled-pair states (PEPS) and bounded-degree tree tensor networks (TTNs).

\subsection{General STNs and a cutwidth bound}
\label{app:catn-graphs}

We first recall the stabilizer basis representation of
STNs~\cite{masotllima_stabilizer_tn_2024}.
Let $|S\rangle$ be an $n$-qubit stabilizer state, and let $d_1,\ldots,d_n$ be the destabilizer generators of a complete stabilizer tableau associated with $|S\rangle$.
These operators generate an orthonormal basis $\{d_1^{x_1}\cdots d_n^{x_n}|S\rangle\}_{x\in\{0,1\}^n}$.
An arbitrary state can therefore be written as
\begin{equation}
 |\psi\rangle
 =\sum_{x\in\{0,1\}^n}
 a_x d_1^{x_1}\cdots d_n^{x_n}|S\rangle,
 \label{app:stn-tableau-form}
\end{equation}
where the coefficients $a_x$ are represented by a tensor network.
The original STN construction uses an MPS to represent these coefficients.

To see the equivalence with Clifford-augmented tensor networks, recall that any complete stabilizer tableau can be obtained from the standard tableau by a Clifford transformation~\cite{aaronson_stabilizer_simulation_2004}.
Thus, there exists a Clifford unitary $C$ such that $|S\rangle=C^\dagger|0^n\rangle$ and $d_j=C^\dagger X_j C$.
It follows that
\begin{equation}
 d_1^{x_1}\cdots d_n^{x_n}|S\rangle
 =C^\dagger|x\rangle.
\end{equation}
Substituting this relation into Eq.~\eqref{app:stn-tableau-form} gives
\begin{equation}
 |\psi\rangle
 =C^\dagger\sum_x a_x|x\rangle
 =C^\dagger|\phi_G\rangle,
 \label{app:stn-clifford-form}
\end{equation}
where $|\phi_G\rangle$ is the state represented by the coefficient tensor network on a graph $G$.

Conversely, any Clifford unitary $C$ defines a complete stabilizer tableau with reference state $|S\rangle=C^\dagger|0^n\rangle$ and destabilizer generators $d_j=C^\dagger X_j C$.
Hence, the two representations are equivalent and preserve the coefficient tensor network, its bond dimensions, and the approximation error.

The equivalence established above allows us to extend the STN representation to coefficient tensor networks with general graph structures.
Specifically, let $G=(V,E)$ be an undirected graph with $N=|V|$ tensor vertices, of which exactly $n$ carry one physical qubit index each, while the remaining vertices, if any, are internal tensors.
Each edge $e\in E$ carries a virtual index $\alpha_e\in[D_e]$.
The coefficients of the quantum state are obtained by contracting all virtual indices,
\begin{equation}
 a_x=\sum_{(\alpha_e)_{e\in E}} \prod_{v\in V}A^{[v]}_{x(v),(\alpha_e)_{e\ni v}},
 \label{app:stn-graph-amplitudes}
\end{equation}
where $x(v)$ denotes the physical index at vertex $v$ and is omitted for internal vertices.

These coefficients define a normalized state $|\phi_G\rangle=\sum_x a_x|x\rangle$.
Let $\mathcal T_{G,D}$ denote the set of such states admitting a tensor network representation on $G$ with maximum bond dimension at most $D$, allowing any assignment of the physical indices to distinct vertices.
Since the stabilizer basis can be chosen through an arbitrary global Clifford transformation, the minimum bond dimension required to approximate a state $|\psi\rangle$ within error $\epsilon$ is
\begin{equation}
 \begin{aligned}
 \chi_\epsilon^{\mathrm{STN}}(\psi;G) =\min\bigl\{D:\;& C\in\Cliff_n,\quad |\phi_G\rangle\in\mathcal T_{G,D},\\
 &|\langle\psi|C^\dagger|\phi_G\rangle|^2 \ge1-\epsilon^2\bigr\}.
 \end{aligned}
 \label{app:catn-definition}
\end{equation}
Here $0\le\epsilon<1$, and we set $D=1$ for an edgeless graph.
When $G$ is a path with one physical qubit at each vertex, this definition reduces to the CAMPS bond dimension $\chiCAMPS(\psi)$.

We next relate the STN bond dimension to the structure of its coefficient network through the graph cutwidth.
For a subset $A\subseteq V$, let $\delta_G(A)=\{\{u,v\}\in E:u\in A,\ v\notin A\}$ denote the set of edges connecting $A$ to its complement.
Given a vertex ordering $\pi=(v_1,\ldots,v_N)$, define $A_j^\pi=\{v_1,\ldots,v_j\}$ as the set of the first $j$ vertices.
The cutwidth of $G$ is then defined as
\begin{equation}
 \operatorname{cw}(G)=\min_\pi\max_{1\le j<N} |\delta_G(A_j^\pi)|.
 \label{app:catn-cutwidth}
\end{equation}
It measures the minimum possible maximum number of edges crossing a cut when the vertices are arranged in a linear order.
As we show below, this quantity controls the bond dimension required to convert a general STN into an MPS-based STN.

\begin{theorem}[STN bond dimension lower bound via cutwidth]
\label{app:thm-catn-general}
For any $n$-qubit pure state $|\psi\rangle$, coefficient network graph $G$, and $0\le\epsilon<1$, the minimum STN and CAMPS bond dimensions satisfy
\begin{equation}
 \chiCAMPS(\psi) \le \bigl[\chi_\epsilon^{\mathrm{STN}}(\psi;G)\bigr]^{\operatorname{cw}(G)}.
 \label{app:catn-main-bound}
\end{equation}
Consequently, any STN approximation to $|\psi\rangle$ on $G$ with maximum bond dimension $D$ and fidelity at least $1-\epsilon^2$ must satisfy
\begin{equation}
 \operatorname{cw}(G)\log_2D \ge \log_2\chiCAMPS(\psi).
 \label{app:catn-width-tradeoff}
\end{equation}
\end{theorem}

\begin{proof}
Consider an STN approximation $C^\dagger|\phi_G\rangle$ with maximum virtual bond dimension $D$.
We first show that the Schmidt rank of $|\phi_G\rangle$ across any bipartition is bounded by the number of virtual edges crossing the corresponding cut of $G$.

For any subset $A\subseteq V$, we contract all virtual edges entirely within $A$ and all those entirely within $A^c$.
The remaining virtual indices correspond precisely to the edges in $\delta_G(A)$.
Writing their joint configuration as $\boldsymbol{\alpha}$, we can express the coefficient state as
\begin{equation}
 |\phi_G\rangle
 =\sum_{\boldsymbol{\alpha}}
 |L_{\boldsymbol{\alpha}}\rangle_A
 \otimes |R_{\boldsymbol{\alpha}}\rangle_{A^c},
\end{equation}
where the two vectors are defined on the physical qubits associated with the vertices in $A$ and $A^c$, respectively.
Since there are at most $\prod_{e\in\delta_G(A)}D_e$ configurations of the crossing indices, the Schmidt rank satisfies
\begin{equation}
 \operatorname{rank}\rho_A^{\phi_G}
 \le \prod_{e\in\delta_G(A)}D_e
 \le D^{|\delta_G(A)|}.
 \label{app:catn-cut-rank}
\end{equation}

We next use this bound to construct an MPS representation of $|\phi_G\rangle$.
Choose a vertex ordering $\pi$ that attains $\operatorname{cw}(G)$, and arrange the physical qubits according to the order of their corresponding vertices.
For any cut between two consecutive physical qubits, the qubits on the left belong to a prefix of the vertex ordering.
By Eq.~\eqref{app:catn-cut-rank}, the Schmidt rank across every such cut is at most $D^{\operatorname{cw}(G)}$.
Since the minimum exact MPS bond dimension for a fixed qubit ordering equals the maximum Schmidt rank across its consecutive cuts, $|\phi_G\rangle$ admits an exact MPS representation with bond dimension at most $D^{\operatorname{cw}(G)}$.

Finally, any permutation of the physical qubits is a Clifford transformation and can therefore be absorbed into $C$.
The resulting CAMPS represents the same state $C^\dagger|\phi_G\rangle$ and preserves its approximation fidelity with $|\psi\rangle$.
It follows that
\begin{equation}
 \chiCAMPS(\psi)\le D^{\operatorname{cw}(G)}.
\end{equation}

\end{proof}

This theorem applies to arbitrary global Clifford transformations and does not impose any restrictions on the tensor entries.
It provides a lower bound on the bond dimension required for an STN representation, rather than a lower bound on the computational cost of all possible tensor network contraction algorithms.

\subsection{Bond dimension lower bounds for PEPS and TTNs}
\label{app:catn-structures}

We now apply the general cutwidth bound to two important classes of tensor networks: $d$-dimensional projected entangled-pair states (PEPS) and tensor networks with low treewidth.
PEPS are widely used to represent quantum many-body states in higher spatial dimensions, while low-treewidth networks, including tree tensor networks (TTNs), are particularly useful because their structure allows efficient contraction when the bond dimension and treewidth are sufficiently small.
We show that states requiring an exponential CAMPS bond dimension, including the examples established in this work, also require superpolynomial bond dimensions in these STN representations.

Specifically, consider a family of $n$-qubit states satisfying
\begin{equation}
 \chiCAMPS(\psi_n)\ge2^{cn}
 \label{app:catn-hard-state-assumption}
\end{equation}
for some constants $c>0$ and $0\le\epsilon<1$.
By Theorem~\ref{app:thm-catn-general}, the bond dimension required for an STN representation is determined by the cutwidth of its coefficient network.
We next derive the corresponding lower bounds for $d$-dimensional PEPS and bounded-degree TTNs.

\subsubsection{$d$-dimensional PEPS}
\label{app:catn-dimension}

Consider an open $d$-dimensional cubic lattice $\Lambda_L=[L]^d$ with $n=L^d$ physical qubits and nearest-neighbor virtual edges.
We can arrange the lattice sites in a linear order by scanning them one coordinate slice at a time.
For this ordering, any cut crosses at most $L^{d-1}$ edges in the first coordinate direction, at most $L^{d-2}$ additional edges in the second direction, and so on.
Therefore, the cutwidth of the lattice satisfies
\begin{equation}
 \operatorname{cw}(\Lambda_L) \le w_d(L):=\sum_{j=0}^{d-1}L^j \le dL^{d-1}.
 \label{app:catn-lattice-cutwidth}
\end{equation}

Let $\chi_\epsilon^{\mathrm{CA\text{-}PEPS}\,(d\mathrm D)}(\psi_n)$ denote the minimum STN bond dimension on this lattice.
Since the lattice has cutwidth at most $w_d(L)$, Theorem~\ref{app:thm-catn-general} and Eq.~\eqref{app:catn-hard-state-assumption} imply
\begin{equation}
 \chi_\epsilon^{\mathrm{CA\text{-}PEPS}\,(d\mathrm D)}(\psi_n) \ge 2^{cn/w_d(L)} \ge 2^{(c/d)n^{1/d}}.
 \label{app:catn-peps-exp-bound}
\end{equation}
Thus, for any spatial dimension $d$, states requiring an exponential CAMPS bond dimension also require a superpolynomial bond dimension in Clifford-augmented PEPS.
In particular, for $d=2$, the required bond dimension grows at least as $2^{\Omega(\sqrt n)}$.

\subsubsection{Tensor networks with low treewidth}
\label{app:catn-treewidth}

We next consider tensor networks whose graphs have low treewidth, a structural property that allows the network to be decomposed into small, overlapping groups of vertices arranged as a tree.
Tree tensor networks (TTNs) are a special case, since their underlying graphs are trees and therefore have treewidth one.

Let $G_n$ be a tensor network graph with $N_n=O(n)$ vertices, maximum degree $\Delta_n=O(1)$, and treewidth $k_n=\operatorname{tw}(G_n)$.
A standard property of tree decompositions is that a graph of treewidth $k_n$ admits a balanced vertex separator containing at most $k_n+1$ vertices.
By recursively applying such separators, one can arrange the vertices in a linear order so that each cut crosses at most $O(\Delta_n(k_n+1)\log N_n)$ edges.
More precisely, there exists a universal constant $C>0$ such that
\begin{equation}
 \operatorname{cw}(G_n)
 \le C\Delta_n(k_n+1)\log_2(2N_n).
 \label{app:catn-treewidth-cutwidth}
\end{equation}

Combining this bound with Theorem~\ref{app:thm-catn-general} and Eq.~\eqref{app:catn-hard-state-assumption}, we obtain
\begin{equation}
 \log_2\chi_\epsilon^{\mathrm{STN}}(\psi_n;G_n)
 \ge \frac{cn}{C\Delta_n(k_n+1)\log_2(2N_n)}.
 \label{app:catn-treewidth-bond}
\end{equation}
Consequently, for bounded-degree networks with $O(n)$ tensor vertices,
\begin{equation}
 \chi_\epsilon^{\mathrm{STN}}(\psi_n;G_n)
 \ge 2^{\Omega(n/((k_n+1)\log n))}.
\end{equation}

In particular, when $k_n=O(1)$, the required bond dimension satisfies
\begin{equation}
 \chi_\epsilon^{\mathrm{STN}}(\psi_n;G_n)
 \ge 2^{\Omega(n/\log n)}.
\end{equation}
This includes bounded-degree TTNs as a special case, giving
\begin{equation}
 \chi_\epsilon^{\mathrm{CA\text{-}TTN}}(\psi_n;G_n)
 \ge 2^{\Omega(n/\log n)}.
 \label{app:catn-ttn}
\end{equation}
More generally, even when $k_n=O(\log n)$, the STN bond dimension must grow at least as $2^{\Omega(n/\log^2n)}$.

These results show that the exponential CAMPS bond lower bounds established in this work also rule out polynomial-bond STN representations on general bounded-degree networks with logarithmic or smaller treewidth.


\end{document}